\documentclass{article}

\usepackage{impeccable_arxiv}

\usepackage{url}
\usepackage{bm}
\usepackage{multirow}
\usepackage{array}
\usepackage{placeins}
\usepackage{graphicx}
\usepackage{tikz}
\usetikzlibrary{arrows.meta,positioning,calc,fit,backgrounds,decorations.pathreplacing}
\usepackage{algorithm}
\usepackage{algpseudocode}
\usepackage{enumitem}
\usepackage[unicode=true,
            colorlinks=true,
            linkcolor=ImpPetrol,
            citecolor=ImpTeal,
            urlcolor=ImpRose]{hyperref}
\hypersetup{
  pdftitle={ZK-Bind: Stealing-Resistant Zero-Knowledge Watermarking for Large Language Models},
  pdfauthor={Xiaoyu Li, Zongzheng Zheng, Zheng Gao, Penghao Jiang, Jiaojiao Jiang, Yulei Sui, Jiankun Hu},
  pdfsubject={Cryptography, AI Security, Large Language Model Watermarking, Zero-Knowledge Proofs},
  pdfkeywords={Large language models, Watermarking and content provenance, Zero-knowledge proofs (zk-SNARKs), Watermark stealing and spoofing defense, Poseidon2 arithmetization, Post-training alignment (DPO, RLHF)}
}

\theoremstyle{impthmstyle}
\newtheorem{theorem}{Theorem}[section]

\theoremstyle{implemstyle}

\newtheorem{proposition}[theorem]{Proposition}

\theoremstyle{impdefstyle}
\newtheorem{definition}[theorem]{Definition}

\theoremstyle{impremstyle}
\newtheorem{remark}[theorem]{Remark}

\theoremstyle{impprobstyle}
\newtheorem{openproblem}{Open Problem}

\wrapimpeccablebox{theorem}{ImpThmBg}{ImpThmBorder}{ImpPetrol}
\wrapimpeccablebox{lemma}{ImpLemBg}{ImpLemBorder}{ImpTeal}
\wrapimpeccablebox{proposition}{ImpLemBg}{ImpLemBorder}{ImpTeal}
\wrapimpeccablebox{corollary}{ImpLemBg}{ImpLemBorder}{ImpTeal}
\wrapimpeccablebox{definition}{ImpDefBg}{ImpDefBorder}{ImpIndigo}
\wrapimpeccablebox{remark}{ImpRemBg}{ImpRemBorder}{ImpAmber}
\wrapimpeccablebox{example}{ImpRemBg}{ImpRemBorder}{ImpAmber}
\wrapimpeccablebox{openproblem}{ImpProbBg}{ImpProbBorder}{ImpRose}

\newcommand{\R}{\mathbb{R}}
\newcommand{\Z}{\mathbb{Z}}
\newcommand{\N}{\mathbb{N}}
\newcommand{\Fp}{\mathbb{F}_p}
\newcommand{\E}{\mathbb{E}}
\newcommand{\Prob}{\mathbb{P}}
\newcommand{\Var}{\mathrm{Var}}
\newcommand{\Cov}{\mathrm{Cov}}
\newcommand{\KL}[2]{D_{\mathrm{KL}}\left(#1 \,\middle\|\, #2\right)}
\newcommand{\TV}{\mathrm{TV}}
\newcommand{\FPR}{\mathrm{FPR}}
\newcommand{\TPR}{\mathrm{TPR}}
\newcommand{\Vocab}{\mathcal{V}}
\newcommand{\Uset}{\mathcal{U}}
\newcommand{\Tuniq}{T_{\mathrm{uniq}}}
\newcommand{\sk}{\mathsf{sk}}
\newcommand{\vk}{\mathsf{vk}}
\newcommand{\rcom}{r_{\mathrm{com}}}
\newcommand{\csk}{c_{\mathsf{sk}}}
\newcommand{\Com}{\mathsf{Com}}
\newcommand{\PRF}{\mathsf{PRF}}
\newcommand{\PosTwo}{\mathsf{Poseidon2}}
\newcommand{\ccap}{c_{\mathrm{cap}}}
\newcommand{\sigtau}{\sigma_{\tau}}
\newcommand{\Uvrf}{U_{\mathrm{vrf}}}
\newcommand{\Sstar}{S^{\star}}
\newcommand{\zkbind}{\textsc{ZK-Bind}}

\paperdate{December 2026}
\runningtitle{ZK-Bind: Stealing-Resistant Zero-Knowledge Watermarking for Large Language Models}
\newcommand{\kwsep}{\nobreak\hspace{0.45em}$\cdot$\hspace{0.45em}\allowbreak}
\keywords{\mbox{Large language models}\kwsep\mbox{Watermarking \& content provenance}\kwsep\mbox{Zero-knowledge proofs (zk-SNARKs)}\kwsep\mbox{Watermark stealing \& spoofing defense}\kwsep\mbox{Poseidon2 circuit arithmetization}\kwsep\mbox{Post-training alignment (DPO, RLHF)}}

\coverhighlights{%
  \noindent
  \begin{tcbraster}[raster columns=3, raster equal height=rows, raster column skip=9pt]
  \begin{tcolorbox}[enhanced, frame hidden, colback=ImpThmBg, boxrule=0pt, arc=4.8pt, left=9.5pt, right=9.5pt, top=8.5pt, bottom=8.5pt]
    {\sffamily\fontsize{8.35}{10.4}\selectfont\bfseries\color{ImpPetrol}1.\enspace The Provenance Trilemma}\par\vspace{3.5pt}%
    {\fontsize{8.65}{11.75}\selectfont\color{ImpInk}Static-key ZKP watermarks (\texttt{PVMark}) suffer \textbf{100.0\%} black-box API spoofing, while unbound ephemeral nonces let a dishonest provider frame human text at \textbf{99.995\%} in $<2$\,ms.}
  \end{tcolorbox}
  \begin{tcolorbox}[enhanced, frame hidden, colback=ImpLemBg, boxrule=0pt, arc=4.8pt, left=9.5pt, right=9.5pt, top=8.5pt, bottom=8.5pt]
    {\sffamily\fontsize{8.35}{10.4}\selectfont\bfseries\color{ImpTeal}2.\enspace Hardened Antithetic BN254 Circuit}\par\vspace{3.5pt}%
    {\fontsize{8.65}{11.75}\selectfont\color{ImpInk}One width-4 BN254 \texttt{Poseidon2} squeeze packs $64$ antithetic keys with \textbf{0} grinding freedom, \textbf{0.0\%} API spoofing, \textbf{0.25\,s} pure-R1CS GPU (\textbf{0.13\,s} +Lookup) proving, and \textbf{1.82\,ms} $O(1)$ verify.}
  \end{tcolorbox}
  \begin{tcolorbox}[enhanced, frame hidden, colback=ImpRemBg, boxrule=0pt, arc=4.8pt, left=9.5pt, right=9.5pt, top=8.5pt, bottom=8.5pt]
    {\sffamily\fontsize{8.35}{10.4}\selectfont\bfseries\color{ImpAmber}3.\enspace 0.49B--32.8B \& Native Speed}\par\vspace{3.5pt}%
    {\fontsize{8.65}{11.75}\selectfont\color{ImpInk}Generation runs at \textbf{99.6\%--99.9\%} native \texttt{tok/s} with zero ZKP on the decode path; paired with single-checkpoint \emph{Frontier-DPO}, $32.8\text{B}$ detection jumps \textbf{30.0\% $\to$ 89.7\%} at \textbf{95.0\%} \texttt{GSM8K}.}
  \end{tcolorbox}
  \end{tcbraster}%
}

\title{%
  \begin{tabular}{@{}c@{\hspace{0.52em}}l@{}}
    \raisebox{\dimexpr-0.5\height+0.72ex\relax}{\includegraphics[height=1.58cm]{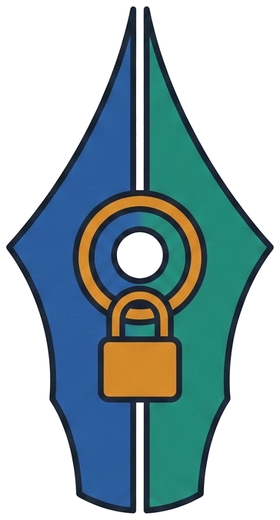}} &
    \begin{tabular}{@{}l@{}}
      ZK-Bind: Stealing-Resistant Zero-Knowledge\\
      Watermarking for Large Language Models
    \end{tabular}
  \end{tabular}%
}

\author{%
  \textbf{Xiaoyu~Li}\hspace{1.45em}%
  \textbf{Zongzheng~Zheng}\hspace{1.45em}%
  \textbf{Zheng~Gao}\hspace{1.45em}%
  \textbf{Penghao~Jiang}\\[2.5pt]%
  \textbf{Jiaojiao~Jiang}\hspace{1.45em}%
  \textbf{Yulei~Sui}\hspace{1.45em}%
  \textbf{Jiankun~Hu}%
}
\affiliations{%
  University of New South Wales\\[2.5pt]%
  {\fontsize{7.85}{11.0}\selectfont\texttt{\{xiaoyu.li2, zongzheng.zheng, zheng.gao1, penghao.jiang, jiaojiao.jiang, yulei.sui, jiankun.hu\}@unsw.edu.au}}%
}

\begin{document}

\maketitle
\begin{abstract}
Verifying whether plain text originated from a specific large language model (LLM) faces a conflict between public auditability and key secrecy: publishing a symmetric key lets adversaries scrub or spoof watermarks, whereas private detection forces courts to trust unverified provider claims. Recent zero-knowledge watermark detectors prove execution against one committed static key, leaving a Stealing--Grinding--Repudiation Trilemma unresolved. Static keys leak token-frequency shifts across public traffic, letting multi-query watermark stealing forge text at 100.0\% success under the provider's commitment. Rotating unbound per-response nonces blocks API stealing, but lets a dishonest provider grind nonces in milliseconds to falsely claim 99.995\% of human texts while blowing up exoneration circuits exponentially. Moreover, deterministic thresholds enable 1-bit oracle scrubbing on 81.9\% of texts within 256 queries. We introduce \textsc{ZK-Bind}, a zero-knowledge watermarking system built on self-extracting antithetic subspaces over BN254. Online decoding samples via a monotone Gaussian copula over 64 \texttt{Poseidon2} antithetic streams with zero proof overhead, sustaining 99.6\%--99.9\% of native serving speed. At dispute time, one width-4 \texttt{Poseidon2} call per context window squeezes 32 bytes and forms 32 antithetic twins in zero multiplicative gates, pinning a Huber-capped order statistic that stops grinding (0.0\% inflation) and spoofing (0.0\%), cuts oracle scrubbing via committed threshold dither, and proves attribution or exoneration in 0.25\,s on GPU in pure 128-byte Groth16 (0.13\,s with lookup, 1.82\,ms verification). Across nine open-weight models (0.49B--32.8B), \textsc{ZK-Bind} reaches 94.4\%--100.0\% detection at 0.01\% false positives above capacity, and a merged \emph{Frontier-DPO} checkpoint lifts 32.8B detection from 30.0\% to 89.7\% at 95.0\% \texttt{GSM8K}.
\end{abstract}

\rendereditorialtoc

\section{Introduction}
\label{sec:intro}

Provenance mechanisms for large language models (LLMs) operate in adversarial settings where neither external claimants nor the model provider can be assumed trustworthy~\cite{zhao2025sok,duan2026pvmark}. In copyright litigation, academic integrity disputes, and regulatory investigations over defamatory or hazardous text, two symmetric failure modes arise. On one side, an external adversary may scrub an embedded signal to conceal synthetic authorship, or forge a watermark onto human-written prose to falsely implicate a target provider~\cite{jovanovic2024watermark,pang2024attacking}. On the other side, a self-interested provider may fabricate a positive detection claim to assert intellectual property over human code, or falsely repudiate its own model's output to evade legal liability.

Production symmetric watermarks---including green-list logit shifts~\cite{kirchenbauer2023watermark}, exponential Gumbel-Max couplings~\cite{aaronson2022watermark,kuditipudi2024robust}, and multi-layer tournament sampling (\texttt{SynthID-Text})~\cite{dathathri2024scalable}---embed statistical signals during token decoding at near-zero latency overhead. However, symmetric schemes face a fundamental verification--secrecy deadlock: disclosing the secret key $\sk$ lets anyone invert the pseudo-random function (PRF) offline to erase or forge the watermark, whereas keeping $\sk$ hidden behind a proprietary API forces courts and regulators to trust an unverified boolean assertion.

\begin{figure}[!t]
  \centering
  \includegraphics[width=\textwidth]{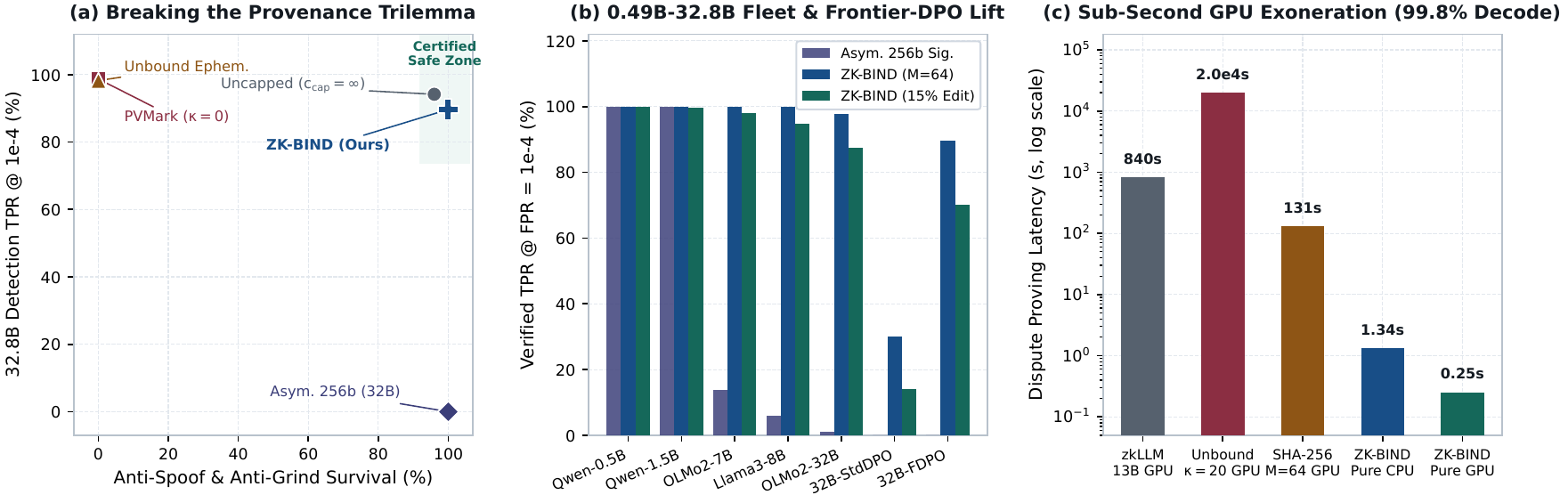}
  \caption{\textbf{The Stealing--Grinding--Repudiation Trilemma and \zkbind{} Payoff.} \textbf{(a)} Static-key zero-knowledge detectors (\texttt{PVMark}, $\kappa=0$) collapse under black-box API watermark stealing ($100.0\%$ spoofing), unbound ephemeral witnesses ($\exists \eta$) collapse under millisecond offline provider grinding ($99.995\%$ false framing), and $256$-bit asymmetric text signatures starve to $0.0\%$ detection on low-entropy $32.8\text{B}$ post-trained models; \zkbind{} ($\kappa=6, M=64$) occupies the certified safe zone ($0.0\%$ spoofing, $0.0\%$ grinding inflation, $89.7\%$ $32.8\text{B}$ detection with \emph{Frontier-DPO}~\cite{gao2026entropy}). \textbf{(b)} Verified $\TPR$ at $\FPR = 10^{-4}$ across open-weight post-trained models ($0.49\text{B}$--$32.8\text{B}$). \textbf{(c)} Dispute-time BN254 exoneration proving latency ($0.25$\,s GPU / $1.34$\,s CPU in standalone pure 1-round Groth16; $0.13$\,s GPU with lookup commitment) while online decoding retains $99.6\%$--$99.9\%$ native \texttt{tok/s}.}
  \label{fig:trilemma-payoff}
\end{figure}

Four cryptographic paradigms have attempted to break this deadlock, yet each fails along a distinct operational or adversarial axis (Figure~\ref{fig:trilemma-payoff}):
\begin{enumerate}[leftmargin=1.6em, itemsep=3.5pt, topsep=4pt]
  \item \textbf{Public-Key Asymmetric Signature Watermarks Starve Under Post-Training.} Asymmetric text watermarks~\cite{fairoze2023publicly} embed a public-key digital signature ($\ge 256$ bits plus error-correction parity) directly into token choices via multi-token rejection sampling. However, modern post-training alignment (RLHF, DPO, RLVR) sharpens conditional next-token distributions on frontier $27\text{B}$--$32.8\text{B}$ models (\texttt{Gemma-2-27B}, \texttt{Qwen2.5-32B}) down to mean entropy $\bar{H} \approx 0.53$\,nats/tok~\cite{kirk2024understanding,cui2025entropy,gao2026entropy}. Standard responses therefore fall below the Shannon min-entropy threshold required to carry a cryptographic signature ($0.0\%$ detection in Figure~\ref{fig:trilemma-payoff}b); furthermore, publishing the verification key $\vk$ hands adversaries a free local offline scrubbing oracle.
  \item \textbf{Full-Inference Zero-Knowledge Proofs Violate Serving Rooflines and Edit Tolerance.} Full-inference zkML frameworks (\texttt{zkLLM})~\cite{sun2024zkllm} prove forward execution of committed model weights $W$ in zero knowledge. For a $13\text{B}$-parameter LLM, proving a single response requires roughly $14$ minutes on GPU---four orders of magnitude slower than interactive serving---and the cryptographic trace breaks completely if a human user edits, inserts, or deletes even a single post-generation word.
  \item \textbf{Static-Key Zero-Knowledge Detectors Collapse Under Multi-Query API Stealing.} Recent detector-proof systems (\texttt{PVMark}, \texttt{RoSeMary})~\cite{duan2026pvmark,zhang2025rosemary} decouple proving from generation by running a standard symmetric watermark online and proving evaluation of detector score $S(y; \sk)$ in zero knowledge against a committed static key $\csk = \Com(\sk; \rcom)$. While each proof hides $\sk$ during \emph{verification}, reusing a single static key ($\kappa = 0$) across public traffic leaks persistent $w$-gram frequency shifts ($\TV \approx 0.34$--$0.69$) during \emph{generation}. Black-box API stealing~\cite{jovanovic2024watermark} estimates these shifts within a few thousand responses and forges fluent spoofed texts at $100.0\%$ success that pass the provider's own committed SNARK circuit.
  \item \textbf{Ephemeral Nonces Trigger Offline Provider Grinding, Exoneration Blowup, and 1-Bit Cliff Scrubbing.} Rotating a fresh ephemeral subkey $\eta \in \{0,1\}^\kappa$ per response~\cite{christ2024undetectable,kuditipudi2024robust} suppresses multi-query frequency leakage, but wrapping an unbound nonce $\exists \eta \in \{0,1\}^\kappa$ as a private SNARK witness triggers a severe cryptographic reversal (Theorem~\ref{thm:trilemma}): a dishonest provider can grind $G = 10^5$ candidate nonces offline in under $2$\,ms against its valid pre-committed $\csk$ to frame arbitrary human text with probability $1 - (1-\alpha)^G = 99.995\%$ at false-positive rate $\alpha = 10^{-4}$. Simultaneously, proving \emph{exoneration} ($\forall \eta \in \{0,1\}^\kappa,\; S < \tau_\alpha$) across $\Tuniq$ deduplicated $w$-grams blows up circuit size exponentially to $\Omega(2^\kappa \Tuniq)$ ($35.4$ billion R1CS gates at $\kappa=20$). Worse, even when key secrecy holds, exposing a deterministic boolean threshold $\mathbb{I}[S(y;\sk) \ge \tau_\alpha]$ creates a sharp 1-bit cliff oracle that lets an adaptive scrubber binary-search high-influence tokens and erase $81.9\%$ of watermarks within $256$ verification queries.
\end{enumerate}

\paragraph{First-Principles Synthesis: Self-Extracting Ephemeral Subspaces.}
We show that the root cause of this trilemma is treating statistical key rotation and zero-knowledge witness binding as independent black-box layers. We introduce \zkbind{}, a cryptographic-statistical co-design governed by three scalar coordinates $(\kappa, \ccap, \sigtau)$---subspace bit-depth $\kappa$, Huber influence cap $\ccap$, and verifiable random function (VRF) threshold dither $\sigtau$---that resolves all three adversarial threats simultaneously while keeping zero-knowledge proof generation completely off the online serving path:
\begin{itemize}[leftmargin=1.6em, itemsep=3pt, topsep=3pt]
  \item \textbf{Antithetic Copula Online Decoding at Native Speed:} On each generation request, the server draws a fresh ephemeral slot $\eta$ uniformly from $M = 2^\kappa = 64$ paired uniform streams in which every base stream $U_t^{(m)}$ is paired with its exact reflection $1 - U_t^{(m)}$, and smooths token draws through a monotone Gaussian copula. Single-response token probabilities remain unmodified ($\TV = 0$), first-order cross-query token bias cancels identically across the subspace, and online decoding sustains $99.6\%$--$99.9\%$ of native \texttt{tok/s} with zero extra VRAM.
  \item \textbf{Self-Extracting Bit-Sliced BN254 \texttt{Poseidon2} Circuit:} At dispute time, rather than trusting a free witness $\exists \eta$, our BN254 circuit evaluates \emph{all} $M = 64$ subkeys inside a single width-4 \texttt{Poseidon2} permutation ($264$ R1CS gates) per deduplicated $w$-gram by packing $32$ canonical ($< p$) bytes into two $254$-bit field limbs and forming all $32$ antithetic twins via zero-gate linear subtraction ($255 - u$). Pinning the unique lexicographic order statistic $\Sstar = \max_m S_m$ over Huber-capped token scores eliminates all provider grinding degrees of freedom ($\FPR_{\mathrm{grind}} \le \alpha$) and rare-token outlier spoofing.
  \item \textbf{Symmetric $O(1)$-Verifier Verdict and VRF Cliff Blinding:} An in-circuit document sponge compresses arbitrary-length transcripts into strictly $4$ constant-size public inputs, while comparing $\Sstar$ against a content-committed VRF-dithered threshold $\tilde{\tau}(y; \sk)$ blinds 1-bit oracle cliff probing and certifies both attribution ($v_{\mathrm{zk}}=1$) and exoneration ($v_{\mathrm{zk}}=0$) via one identical $O(\Tuniq)$ circuit ($128$-byte Groth16 proof, $1.82$\,ms verification).
\end{itemize}

\subsubsection*{Summary of Contributions}
\begin{itemize}[leftmargin=1.6em, itemsep=3pt, topsep=3pt]
  \item \textbf{Three-Scalar Provenance Quotient and Trilemma Lower Bounds (Section~\ref{sec:formulation}):} Following self-contained primers on distortion-free LLM watermarking (Section~\ref{sec:bg-watermark}) and prime-field zk-SNARK arithmetization (Section~\ref{sec:bg-zkp}), we unify seven provenance paradigms within a bare three-scalar quotient $(\kappa, \ccap, \sigtau)$ (Table~\ref{tab:quotient}) and prove the \emph{Stealing--Grinding--Repudiation Trilemma} (Theorem~\ref{thm:trilemma}), quantifying multi-query API stealing, $1-(1-\alpha)^{\min(G,M)}$ existential grinding collapse, $\Omega(M\Tuniq)$ universal exoneration lower bounds, and uncapped outlier spoofing.
  \item \textbf{Antithetic Subspace Theory, Capacity Law, and Oracle Defense (Section~\ref{sec:method}):} We prove exact single-query distortion-freeness under monotone Gaussian copulas, strict negative within-pair score covariance $1 - \pi^2/6 \approx -0.6449 < 0$ with Harris--FKG tail parity ($|\Delta\FPR| \le 2^{\kappa-1}\bar{F}^2 < 10^{-10}$ at $\alpha = 10^{-4}$), zero-grinding soundness, and the additive \emph{Zero-Knowledge Provenance Capacity Law} (Theorem~\ref{thm:subspace}), paired with our Lipschitz--VRF 1-bit verification-oracle query lower bound (Theorem~\ref{thm:oracle}).
  \item \textbf{Hardened Bit-Sliced BN254 Compiler and Native-Speed Decoder (Section~\ref{sec:circuit}):} We build a wire-verified BN254 compiler achieving $0.25$\,s GPU / $1.34$\,s CPU proving in standalone 1-round $128$-byte Groth16 ($0.13$\,s GPU / $0.67$\,s CPU with lookup commitments; $555\times$--$1{,}151\times$ smaller than SHA-256 exoneration) and $1.82$\,ms verification across strictly $4$ $O(1)$ public inputs (Theorem~\ref{thm:circuit}), alongside a vectorized Top-$128$ sampler running at $99.62\%$--$99.90\%$ of native serving throughput.
  \item \textbf{Multi-Scale $0.49\text{B}$--$32.8\text{B}$ Empirical and Courtroom R1CS Evidence (Section~\ref{sec:experiments}):} Across nine open-weight post-trained models (\texttt{Qwen2.5}, \texttt{OLMo-2}, \texttt{Llama-3.1}, \texttt{Gemma-2}) up to $32.8\text{B}$, \zkbind{} eliminates API spoofing ($100.0\% \to 0.0\%$) and provider grinding ($99.995\% \to 0.010\%$), reduces 1-bit oracle scrubbing by $2.38\times$, verifies $24/24$ wire-level BN254 pure R1CS dispute traces modulo $p$ ($6/6$ witness-tamper and field-alias attacks rejected), and pairs with single-checkpoint \emph{Frontier-DPO}~\cite{gao2026entropy} to lift $32.8\text{B}$ detection from $30.0\%$ to $89.7\%$ while preserving $95.0\%$ \texttt{GSM8K} math accuracy.
\end{itemize}

\section{Preliminaries, Provenance Quotient, and Trilemma}
\label{sec:formulation}

Verifiable LLM provenance bridges statistical language generation and prime-field cryptography. To make the paper self-contained for readers from either community, Section~\ref{sec:notation} fixes our domain notation and three-party threat model, Section~\ref{sec:bg-watermark} introduces statistical LLM watermarking and distortion-free couplings, and Section~\ref{sec:bg-zkp} introduces zk-SNARKs and prime-field circuit arithmetization. Sections~\ref{sec:quotient} and \ref{sec:trilemma} then establish our unified three-scalar provenance quotient and the Stealing--Grinding--Repudiation Trilemma.

\subsection{Notation, Domain Primitives, and Three-Party Threat Model}
\label{sec:notation}

We fix bijective notation across token generation, prime-field commitments, and adversarial games (indexed completely in Appendix~\ref{app:notation}, Table~\ref{tab:notation}):

\begin{itemize}[leftmargin=1.6em, itemsep=4pt, topsep=3pt]
  \item \textbf{Index Sets and Autoregressive Language Generation:} For integer $N \ge 1$, let $[N]_0 := \{0, \dots, N-1\}$ denote $0$-indexed slots or bytes and $[N] := \{1, \dots, N\}$ denote $1$-indexed token steps. Let $\Vocab$ denote the token vocabulary ($|\Vocab| \in [1.28\times 10^5, 1.52\times 10^5]$). Given prompt $x \in \Vocab^*$, a causal language model $\pi_\theta$ generates a response $y = (y_1, \dots, y_T) \in \Vocab^T$ via conditional next-token distributions $p_t(\cdot) = \pi_\theta(\cdot \mid x, y_{<t})$, with step Shannon entropy $H(p_t) = -\sum_{v \in \Vocab} p_t(v)\log p_t(v)$ and sequence-mean entropy $\bar{H} := \frac{1}{T}\sum_{t=1}^T H(p_t)$ measured in nats.

  \item \textbf{Local $w$-Gram Contexts and Deduplicated Transcript Set $\Uset(y)$:} For context window width $w \ge 1$ (with BOS boundary padding $y_{\le 0}$ for $t \le w$), let $h_t = (y_{t-w}, \dots, y_{t-1})$ denote the local $w$-gram prefix preceding token $y_t$. We denote by
  \[
    \Uset(y) \;=\; \big\{(h_{t_1}, y_{t_1}), \dots, (h_{t_{\Tuniq}}, y_{t_{\Tuniq}})\big\}, \qquad \Tuniq \;:=\; |\Uset(y)|,
  \]
  the deduplicated sequence of distinct observed $(w{+}1)$-grams in $y$ ordered by first appearance. Deduplicating $(w{+}1)$-grams ensures that repeated boilerplate phrases or loops contribute at most once, making null hashes statistically independent across any unwatermarked human distribution $Y \sim P_{\mathrm{human}}$~\cite{kirchenbauer2023watermark,aaronson2022watermark,fernandez2023three}.

  \item \textbf{BN254 Scalar Prime Field, Key Commitments, and Public Transcript Digest:} Let $\Fp$ denote the $254$-bit scalar prime field of the BN254 (\texttt{alt\_bn128}) pairing curve, of prime order $p \approx 2.19 \times 10^{76} < 2^{254}$. Before serving requests, the provider samples a master secret key $\sk \in \Fp$ and blinding randomness $\rcom \in \Fp$, publishing a hiding and binding key commitment on an append-only transparency ledger:
  \[
    \csk \;=\; \Com(\sk; \rcom) \;:=\; \PosTwo_{t=3}(\sk, \rcom, 0)_0 \;\in\; \Fp,
  \]
  where $\PosTwo_{t}: \Fp^t \to \Fp^t$ is the width-$t$ algebraic permutation of Grassi et al.~\cite{grassi2023poseidon2}. Keyed pseudorandomness $\PRF_{\sk}$ is realized over $\Fp$ via $\PosTwo_{t=4}$, while any disputed transcript $\Uset(y)$ is compressed into a public keyless rate-2 $\PosTwo_{t=3}$ sponge digest $H_{\mathrm{doc}}(y) \in \Fp$ initialized at $\Tuniq$. A dispute verdict bit $v_{\mathrm{zk}} \in \{0,1\}$ denotes verified attribution ($v_{\mathrm{zk}} = 1$) or verified exoneration ($v_{\mathrm{zk}} = 0$).

  \item \textbf{Divergences and Three-Party Adversarial Threat Model:} For discrete distributions $P, Q$, let $\TV(P, Q) = \frac{1}{2}\sum_{v}|P(v) - Q(v)|$ and $\KL{P}{Q} = \sum_{v} P(v)\log(P(v)/Q(v))$. At a certified false-positive ceiling $\alpha \in (0, 1/2)$, a provenance mechanism must simultaneously resist three distinct adversaries (formalized as cryptographic security games in Appendix~\ref{app:proofs}, Definition~\ref{def:app-adversaries}):
  \begin{enumerate}[leftmargin=1.5em, itemsep=2pt, topsep=2pt]
    \item \emph{Black-Box API Spoofer $\mathcal{A}_{\mathrm{api}}$ (Query Budget $Q$):} Issues $Q$ adaptive generation queries to learn token-frequency shifts and forge an unauthored text $y_{\mathrm{spoof}}$ that passes attribution ($v_{\mathrm{zk}} = 1$) under the provider's committed key $\csk$.
    \item \emph{Dishonest Grinding or Repudiating Provider $\mathcal{P}^*$ (Compute Budget $G$):} Publishes a valid commitment $\csk$ prior to dispute, then evaluates $G$ offline hash or witness candidates either to falsely attribute independent human text $Y \sim P_{\mathrm{human}}$ ($v_{\mathrm{zk}} = 1$) or to falsely repudiate genuine watermarked output ($v_{\mathrm{zk}} = 0$).
    \item \emph{Adaptive 1-Bit Verification-Oracle Scrubber $\mathcal{A}_{\mathrm{orc}}$ (Probe Budget $B$, Edit Cap $\epsilon_{\mathrm{edit}}$):} Submits $B$ adaptive candidate edits of a watermarked response to a public verification endpoint returning only $v_{\mathrm{zk}} \in \{0,1\}$, seeking to erase the watermark while corrupting at most fraction $\epsilon_{\mathrm{edit}} \in [0, 1)$ of $(w{+}1)$-grams (integer edit budget $k_{\mathrm{ed}} = \lfloor \epsilon_{\mathrm{edit}}\Tuniq \rfloor$).
  \end{enumerate}
\end{itemize}

\subsection{Background I: Statistical LLM Watermarking and Distortion-Free Couplings}
\label{sec:bg-watermark}

Statistical LLM watermarks embed provenance directly into the autoregressive token-sampling step without modifying model parameters $W$ or attaching fragile external metadata headers (which disappear whenever plain text is copy-pasted). At decoding step $t$, the server combines its secret key $\sk$ with the local $w$-gram prefix $h_t = (y_{t-w}, \dots, y_{t-1})$ to generate pseudorandom numbers seeded per candidate token $v \in \Vocab$.

\paragraph{From Green-List Logit Perturbation to Distortion-Free Gumbel-Max Couplings.}
Two foundational families govern production statistical watermarks. First, \emph{logit-perturbation schemes} (\texttt{KGW}~\cite{kirchenbauer2023watermark}) pseudorandomly partition $\Vocab$ at each context $h_t$ into a ``green list'' of fraction $\gamma \in (0,1)$ and a ``red list'' of fraction $1 - \gamma$, adding a positive bias $\delta > 0$ to green-token logits before applying softmax. While counting green tokens yields a simple binomial $z$-test at detection time, shifting logits alters single-response next-token probabilities ($\TV > 0$), degrading perplexity and downstream code or reasoning accuracy as $\delta$ grows.

Second, \emph{distortion-free couplings}---pioneered by Aaronson's exponential Gumbel-Max scheme~\cite{aaronson2022watermark}, edit-aligned exponential shifts (\texttt{EXP})~\cite{kuditipudi2024robust}, and tournament sampling (\texttt{SynthID-Text})~\cite{dathathri2024scalable}---eliminate single-response distribution shift altogether. The decoder draws i.i.d.\ keyed uniform variables $U_t(v) = \PRF_{\sk}(h_t, v) \in (0,1)$ across $v \in \Vocab$ and selects the token winning a competing-exponential race:
\begin{equation}
\label{eq:primer-gumbel}
y_t \;=\; \arg\max_{v \in \Vocab}\left[\log p_t(v) - \log\big({-\log U_t(v)}\big)\right] \;=\; \arg\max_{v \in \Vocab} \frac{p_t(v)}{-\log U_t(v)}.
\end{equation}
Because $E_v := -\log U_t(v) \stackrel{\mathrm{i.i.d.}}{\sim} \mathrm{Exp}(1)$ implies that $E_v / p_t(v)$ follows an exponential distribution of rate $p_t(v)$, the minimum $\arg\min_v (E_v / p_t(v))$ lands on candidate $v$ with probability $p_t(v) / \sum_{u \in \Vocab} p_t(u) = p_t(v)$. Consequently, marginalized over $\sk$, a single watermarked response obeys the \emph{exact} native model distribution ($\Prob_{U_t}[Y_t = v \mid x, y_{<t}] = p_t(v)$, $\TV = 0$).

\paragraph{Worked Two-Token Intuition: How $\TV = 0$ Produces Signal---and Why Post-Training Collapses It.}
At first glance, exact marginal preservation ($\TV = 0$) appears paradoxical: if token probabilities do not change, where does detection power live? The signal resides in the \emph{joint coupling} between the emitted token $y_t$ and the secret draw $U_t(y_t)$.

Consider a concrete step where an LLM assigns equal probability to two synonyms, \texttt{"quick"} ($p_1 = 0.50$) and \texttt{"fast"} ($p_2 = 0.50$). Over random draws $(U_1, U_2) \sim \mathrm{Unif}(0,1)^2$, symmetry of~\eqref{eq:primer-gumbel} selects \texttt{"quick"} with probability $0.50$ ($\TV = 0$). However, \emph{conditioned} on \texttt{"quick"} winning the race ($-\log U_1 < -\log U_2$), its uniform variable $U_1$ had to exceed $U_2$, skewing its posterior distribution from $\mathrm{Unif}(0,1)$ to $\mathrm{Beta}(1/p_1, 1) = \mathrm{Beta}(2, 1)$ (density $2u$ on $[0,1]$). Evaluating Aaronson's exponential test score $s_\infty(u) = -\log(1 - u)$ yields an exact closed-form lift above the unwatermarked baseline $\E_{U\sim\mathrm{Unif}(0,1)}[-\log(1-U)] = 1.00$\,nat:
\[
  \E\big[{-\log(1 - U_1)} \,\big|\, Y_t = \texttt{"quick"}\big] \;=\; \int_0^1 2u\big({-\log(1 - u)}\big)\,du \;=\; 1 + \frac{1}{2} \;=\; 1.50\text{\,nats} \quad (+0.50\text{\,nats gain}).
\]
Conversely, suppose the model is executing a deterministic arithmetic or syntax step where one token dominates ($p_1 = 0.999$). Token $1$ wins~\eqref{eq:primer-gumbel} almost regardless of $U_1$, leaving $U_1 \mid (Y_t = 1) \sim \mathrm{Beta}(1.001, 1) \approx \mathrm{Unif}(0,1)$ with expected score $1.0006$\,nats ($+0.0006$\,nats gain).

This simple calculation explains three operational properties at once:
\begin{enumerate}[leftmargin=1.5em, itemsep=2pt, topsep=2pt]
  \item \emph{Prompt- and Model-Free Pivotal Detection:} A detector needs neither the original prompt $x$ nor access to LLM logits $p_t$---it simply hashes $(h_t, y_t) \in \Uset(y)$ with $\sk$ to recompute $U_t(y_t)$. On any unwatermarked human text $Y \sim P_{\mathrm{human}}$, $\{U_t(Y_t)\}_{(h_t, Y_t)\in\Uset(Y)}$ forms an exact i.i.d.\ $\mathrm{Unif}(0,1)$ pivotal statistic~\cite{li2025statistical}, allowing distribution-free false-positive calibration at $\alpha = 10^{-4}$.
  \item \emph{Post-Training Entropy Collapse and Asymmetric Starvation:} Expected watermark gain scales monotonically with conditional token entropy $H(p_t)$. When RLHF or DPO post-training sharpens frontier $27\text{B}$--$32.8\text{B}$ models down to $\bar{H} \approx 0.53$\,nats/tok~\cite{kirk2024understanding,gao2026entropy}, asymmetric schemes~\cite{fairoze2023publicly} attempting to embed a fixed $\ge 256$-bit ECDSA signature starve to $0.0\%$ detection (while their public verification key $\vk$ simultaneously grants scrubbers a local offline oracle).
  \item \emph{The Symmetric Trust Deadlock:} Because detection requires $\sk$, revealing $\sk$ lets an adversary evaluate $U_t(v)$ offline to scrub or forge watermarks, whereas keeping $\sk$ private leaves courts with an unverifiable provider claim.
\end{enumerate}

\subsection{Background II: Zero-Knowledge Proofs and Prime-Field Arithmetization}
\label{sec:bg-zkp}

Zero-knowledge proofs allow a prover holding secret credentials to convince a skeptical public arbiter that a deterministic computation succeeded, without revealing the credentials themselves.

\paragraph{NP Relations and zk-SNARK Security Semantics.}
Formally, let $\mathcal{R}(\mathrm{pub}; \mathrm{wit}) \in \{0,1\}$ denote a polynomial-time decidable NP relation over a public statement $\mathrm{pub}$ (known to everyone, such as ledger commitment $\csk$, document digest $H_{\mathrm{doc}}(y)$, threshold $\tau_{\mathrm{base}}$, and verdict $v_{\mathrm{zk}}$) and a private witness $\mathrm{wit}$ (known only to the prover, such as master key $\sk$ and blinding $\rcom$). A Zero-Knowledge Succinct Non-Interactive Argument of Knowledge (zk-SNARK)~\cite{goldwasser1989knowledge,groth2016size,gabizon2019plonk} consists of three algorithms $(\mathsf{Setup}, \mathsf{Prove}, \mathsf{Verify})$:
\begin{itemize}[leftmargin=1.5em, itemsep=2pt, topsep=2pt]
  \item $(\mathrm{pk}_{\mathrm{crs}}, \mathrm{vk}_{\mathrm{crs}}) \leftarrow \mathsf{Setup}(\mathcal{R})$ generates a one-time proving key and public verification key for circuit $\mathcal{R}$;
  \item $\pi \leftarrow \mathsf{Prove}(\mathrm{pk}_{\mathrm{crs}}, \mathrm{pub}, \mathrm{wit})$ produces a succinct proof $\pi$ ($128$ bytes in BN254 Groth16~\cite{groth2016size}); and
  \item $\mathsf{Verify}(\mathrm{vk}_{\mathrm{crs}}, \mathrm{pub}, \pi) \in \{0,1\}$ checks $\pi$ publicly in $O(|\mathrm{pub}|)$ pairing operations ($1.82$\,ms for $4$ public inputs).
\end{itemize}
A secure zk-SNARK guarantees: (i)~\emph{Completeness} (honest witnesses satisfy $\mathsf{Verify} = 1$ with probability $1$); (ii)~\emph{Computational Knowledge Soundness} (any polynomial-time adversary producing an accepting proof $\pi^*$ must actually ``know'' an extractable witness $\mathrm{wit}^*$ satisfying $\mathcal{R}(\mathrm{pub}; \mathrm{wit}^*) = 1$, preventing false attribution or false exoneration); and (iii)~\emph{Zero-Knowledge} ($\pi$ can be simulated from $\mathrm{pub}$ alone without $\mathrm{wit}$, leaking zero bits of information about $\sk$). Unlike full-inference zkML (\texttt{zkLLM}~\cite{sun2024zkllm}), which commits to $N_{\mathrm{param}}$-parameter LLM weights $\Com(W)$ and proves $O(N_{\mathrm{param}} T)$ matrix multiplications, proving watermark detection touches only the transcript $\Uset(y)$ in $O(\Tuniq)$ circuit gates.

\paragraph{Prime-Field Circuit Compilation (\texttt{R1CS} vs.\ \texttt{Plonkish}) and Gate-Cost Intuition.}
To generate $\pi$, the program checking $\mathcal{R}$ must be unrolled into polynomial equations over the $254$-bit BN254 prime field $\Fp$. In a \emph{Rank-1 Constraint System (R1CS)} (powering Groth16~\cite{groth2016size}), all intermediate variables form a wire vector $\mathbf{w} = (1, \mathrm{pub}, \mathrm{wit}_{\mathrm{aux}}) \in \Fp^{N_{\mathrm{w}}}$ constrained by sparse matrices $A, B, C \in \Fp^{N_{\mathrm{c}} \times N_{\mathrm{w}}}$ via the Hadamard (entrywise) product:
\begin{equation}
\label{eq:primer-r1cs}
(A\mathbf{w}) \;\circ\; (B\mathbf{w}) \;\equiv\; C\mathbf{w} \pmod p.
\end{equation}
Prover runtime scales near-linearly with the row count $N_{\mathrm{c}}$ (number of multiplicative constraints). Understanding three simple gate-cost rules over~\eqref{eq:primer-r1cs} explains every architectural choice in \zkbind{}:
\begin{enumerate}[leftmargin=1.5em, itemsep=2.5pt, topsep=2pt]
  \item \emph{Linear Combinations Cost Zero Multiplicative Gates:} Any weighted sum or affine reflection modulo $p$---such as accumulating $S_m = \sum_i s_{i,m}$ or reflecting an $8$-bit integer via $u_{\mathrm{neg}} = 255 - u_{\mathrm{pos}}$---folds directly into the linear rows of $A$ and $B$, adding \emph{zero} R1CS constraints.
  \item \emph{Bitwise Hashes Explode, Whereas Algebraic \texttt{Poseidon2} Permutations Are Tiny:} Checking that a wire $b$ is boolean ($b \in \{0,1\}$) requires $1$ multiplication $b(1-b) = 0$; unpacking an integer into $k$ bits therefore costs $k$ boolean gates. Standard hashes (\texttt{SHA-256}) rely on 32-bit bitwise XOR, AND, and carry rotations, requiring $\approx 27{,}900$ R1CS gates per block. By contrast, \emph{arithmetization-oriented} ciphers (\texttt{Poseidon2}~\cite{grassi2023poseidon2}) operate natively on $\Fp$ elements using degree-$5$ power S-boxes $x \mapsto x^5 \pmod p$ ($3$ multiplications: $w_2 = x^2,\; w_4 = w_2^2,\; w_5 = w_4 x$) interleaved with zero-gate linear MDS mixing, requiring only $240$ ($\PosTwo_{t=3}$) to $264$ ($\PosTwo_{t=4}$) R1CS gates per permutation---a $>100\times$ reduction.
  \item \emph{Nonlinear Log-Score Tables (\texttt{LogUp} vs.\ Standalone Pure R1CS MUXes):} Because $s_{\ccap}(u) = \min(-\log(1-u), \ccap)$ is non-polynomial, circuits evaluate an $8$-bit quantized table $\mathrm{LUT}_{\ccap}[0..255]$. Modern \emph{Plonkish} or commit-and-prove backends authenticate $(u, \mathrm{LUT}_{\ccap}[u])$ in one logarithmic-derivative lookup row (\texttt{LogUp}~\cite{habock2022logup}), whereas standalone 1-round $128$-byte Groth16 avoids external lookup commitments by multiplexing the $256$ constants algebraically over extracted bits.
\end{enumerate}

\paragraph{Three Cryptographic Hazards at the Watermark--SNARK Interface.}
Simply wrapping an existing watermark detector inside a $\PosTwo$ circuit leaves three severe vulnerabilities open:
\begin{itemize}[leftmargin=1.5em, itemsep=2pt, topsep=2pt]
  \item \emph{Verification Zero-Knowledge $\neq$ Generation Hiding:} Zero-knowledge guarantees that proof $\pi$ leaks nothing about $\sk$, but says nothing about the token distribution emitted during \emph{generation}---where a static committed key ($\kappa = 0$, \texttt{PVMark}~\cite{duan2026pvmark}) leaks stealable green-list biases across public traffic.
  \item \emph{Existential Witness Grinding:} If per-request key rotation is modeled by allowing an unconstrained private nonce witness $\exists \eta$ inside $\mathcal{R}$, knowledge soundness only guarantees that the provider knows \emph{some} colliding $\eta$, allowing millisecond offline brute-force grinding against a valid pre-committed $\csk$.
  \item \emph{Non-Canonical $254$-Bit Prime-Field Aliasing:} Because the BN254 prime satisfies $p \approx 0.756 \times 2^{254} < 2^{254}$, roughly $24\%$ of field residues $x \in [0, 2^{254} - p)$ satisfy $x + p < 2^{254}$. Unless a bit-decomposition gadget explicitly enforces $< p$ canonicality, a malicious prover can feed the $254$-bit binary representation of $x + p$ (which reduces to $x \pmod p$) to corrupt extracted watermark bytes without violating $x \pmod p$.
\end{itemize}

\subsection{Unified Three-Scalar Cryptographic Provenance Quotient}
\label{sec:quotient}

Existing statistical watermarks, asymmetric signature schemes, and zero-knowledge wrappers appear architecturally disparate because pipeline glue---tokenizers, rejection loops, and circuit compilers---obscures their shared mathematical core. Stripping away these wrappers exposes a bare three-scalar cryptographic provenance quotient governing subspace key diversity ($\kappa$), single-token leverage ($\ccap$), and threshold unpredictability ($\sigtau$).

We state the mathematical quotient cleanly below; wire-level BN254 byte-packing indices, continuous sub-bin dequantization jitter $\xi_t(v) \sim \mathrm{Unif}(0,1)$, and $8$-bit integer quantization ($L_{\mathrm{sc}} = 64$) are formalized in Appendix~\ref{app:proofs} (Definition~\ref{def:app-quotient}) and executed line-by-line in Algorithm~\ref{alg:zkbind-main}.

\begin{definition}[Three-Scalar Cryptographic Provenance Quotient --- Concise Form]
\label{def:quotient}
Fix master key $\sk \in \Fp$ committed via $\csk = \Com(\sk; \rcom)$, copula correlation $\rho \in (0, 1]$, and quantization scale $L_{\mathrm{sc}} = 64$. The \emph{provenance quotient family} $\mathcal{W}_{\kappa, \ccap, \sigtau}$ is parameterized by subspace bit-depth $\kappa \in \N_{\ge 0}$ ($M = 2^\kappa$ subkeys, $M_{\mathrm{half}} := \max(1, 2^{\kappa-1})$), Huber cap $\ccap \in (0, \infty]$, and VRF dither $\sigtau \in \R_{\ge 0}$:
\begin{enumerate}[leftmargin=1.6em, itemsep=2.5pt, topsep=2pt]
  \item \textbf{Antithetic Subspace Generation ($\kappa$):} Squeeze $M_{\mathrm{half}}$ base byte streams $u_{t,m}(v) \in [256]_0$ from $\PosTwo_{t=4}(\sk, h_t, v, \cdot)$, pair them when $\kappa \ge 1$ with reflected bytes $u_{t, M_{\mathrm{half}}+m}(v) := 255 - u_{t,m}(v)$, and dequantize via sub-bin jitter $\xi_t(v) \sim \mathrm{Unif}(0,1)$ into exact continuous uniforms $U_t^{(m)}(v) \in (0,1)$ and antithetic twins $U_t^{(M_{\mathrm{half}}+m)}(v) = 1 - U_t^{(m)}(v)$. Per request, draw slot $\eta \sim \mathrm{Unif}[2^\kappa]_0$, smooth via the monotone Gaussian copula $\widetilde{U}_t(v; \eta) = \Phi\big(\rho\,\Phi^{-1}(U_t^{(\eta)}(v)) + \sqrt{1-\rho^2}\,Z_{t,\mathrm{eph}}(v)\big)$ ($Z_{t,\mathrm{eph}}(v) \stackrel{\mathrm{i.i.d.}}{\sim} \mathcal{N}(0,1)$, normal CDF $\Phi$), and emit $y_t = \arg\max_v [\log \widetilde{U}_t(v; \eta) / p_t(v)]$ over Top-$K$ active logits.
  \item \textbf{Huber-Capped Lexicographic Order Statistic ($\ccap$):} Under capped score $s_{\ccap}(u) := \min(-\log(1-u),\, \ccap)$ quantized to $8$-bit integer table $\mathrm{LUT}_{\ccap}[b] := \mathrm{round}(L_{\mathrm{sc}}\,s_{\ccap}((b+0.5)/256)) \in \Z_{\ge 0}$, accumulate slot totals $S_m(y; \sk) := \sum_{(h_t, y_t) \in \Uset(y)} \mathrm{LUT}_{\ccap}[u_{t,m}(y_t)]$ for $m \in [2^\kappa]_0$, and pin the subspace maximum $\Sstar(y; \sk) := \max_{m \in [2^\kappa]_0} S_m(y; \sk)$ at unique tie-broken index $m^\star(y; \sk) := \arg\max_{m \in [2^\kappa]_0} \widetilde{S}_m$, where $\widetilde{S}_m := 2^\kappa S_m(y; \sk) + (2^\kappa - 1 - m)$.
  \item \textbf{Symmetric Zero-Knowledge Relation ($\sigtau$):} Let $\tau_{\mathrm{base}} = \tau_{2^\kappa, \alpha}(\Tuniq) \in \Z_{\ge 1}$ satisfy $\Prob_{Y \sim P_{\mathrm{human}}}[\Sstar(Y; \sk) \ge \tau_{\mathrm{base}}] \le \alpha$, and set $\tilde{\tau}(y; \sk) := \tau_{\mathrm{base}} + S_{\mathrm{dith}}\, \Uvrf(y; \sk)$ with $S_{\mathrm{dith}} := \mathrm{round}(\sigtau L_{\mathrm{sc}})$ and VRF fraction $\Uvrf(y; \sk) := u_{\mathrm{vrf}}(y; \sk)/256$ ($u_{\mathrm{vrf}} := \PosTwo_{t=3}(\sk, H_{\mathrm{doc}}(y), 1)_0 \bmod 256$). For $4$ $O(1)$ public inputs $(\csk, H_{\mathrm{doc}}(y), \tau_{\mathrm{base}}, v_{\mathrm{zk}})$ and private witness $(\sk, \rcom, \Uset(y), m^\star)$, relation $\mathcal{R}_{\kappa, \ccap, \sigtau}$ holds iff:
  \begin{equation}
  \label{eq:zk-relation}
  \begin{aligned}
  &\Big(\csk = \Com(\sk; \rcom)\Big) \;\wedge\; \Big(H_{\mathrm{doc}}(\Uset(y)) = H_{\mathrm{doc}}\Big) \\
  &\quad\wedge\; \Big(\forall m \in [2^\kappa]_0,\; \widetilde{S}_{m^\star} \ge \widetilde{S}_m\Big) \;\wedge\; \Big(v_{\mathrm{zk}} = \mathbb{I}\big[S_{m^\star}(y; \sk) \ge \tilde{\tau}(y; \sk)\big]\Big).
  \end{aligned}
  \end{equation}
\end{enumerate}
\end{definition}

Table~\ref{tab:quotient} maps seven representative provenance families onto exact boundary or exterior coordinates of Definition~\ref{def:quotient} (algebraic derivations appear in Appendix~\ref{app:table1-taxonomy}, Proposition~\ref{prop:app-degen}). In particular, static-key ZKP detectors (\texttt{PVMark}~\cite{duan2026pvmark}, \texttt{RoSeMary}~\cite{zhang2025rosemary}) correspond to the degenerate point $(\kappa = 0, \ccap, \sigtau = 0, \rho = 1)$, whereas naive ephemeral wrappers retain $\kappa > 0$ but drop the global optimality clause $\forall m, \widetilde{S}_{m^\star} \ge \widetilde{S}_m$ in~\eqref{eq:zk-relation} in favor of an unconstrained existential witness $\exists \eta \in [2^\kappa]_0$.

\begin{table}[!t]
\caption{Unified cryptographic provenance quotient comparing seven LLM watermarking and verifiable-inference paradigms across coordinates in $(\kappa, \ccap, \sigtau)$, online decode speed, black-box API spoofing defense, grinding-free soundness with symmetric $O(\Tuniq)$ exoneration, and 1-bit oracle scrubbing defense.}
\label{tab:quotient}
\centering
\scriptsize
\renewcommand{\arraystretch}{1.14}
\setlength{\tabcolsep}{3.6pt}
\resizebox{\textwidth}{!}{%
\begin{tabular}{>{\raggedright\arraybackslash}p{3.15cm}>{\raggedright\arraybackslash}p{3.35cm}cccc}
\toprule
Provenance Mechanism Family & Quotient Coordinates \& Witness Rule & Online Decode & Anti-Spoof ($Q$ API) & Zero-Grind \& $O(\Tuniq)$ Exon. & 1-Bit Oracle Defense \\
\midrule
Symmetric Secret-Key (\texttt{KGW}~\cite{kirchenbauer2023watermark}, \texttt{SynthID}~\cite{dathathri2024scalable}) & $\kappa = 0$, uncommitted private $\sk$, no ZKP circuit & $99.6\%+$ & Fails ($\kappa=0$) & Opaque (untrusted) & Private API only \\
Asymmetric Text Signature (\texttt{Fairoze et al.}~\cite{fairoze2023publicly}) & In-band ECDSA/ECC ($\ge 256$\,b min-entropy), public $\vk$ & Rej.-slowed & High if $\bar{H}\gg 1$ & Starves on $32\text{B}$ ($0\%$) & Fails (free local $\vk$) \\
Full-Inference zkML (\texttt{zkLLM}~\cite{sun2024zkllm}) & Weight commitment $\Com(W)$, $O(N_{\mathrm{param}} T)$ SNARK & $\sim 14$\,min/resp & Exact trace & Breaks on $1$-tok edit & Exact trace \\
Static-Key ZKP (\texttt{PVMark}~\cite{duan2026pvmark}, \texttt{RoSeMary}~\cite{zhang2025rosemary}) & $(\kappa=0,\, \ccap,\, \sigtau=0)$, static committed $\csk$ & $99.6\%+$ & Fails ($100\%$ spoof) & Yes ($M=1$) & Fails ($81.9\%$ scrub) \\
Unbound Ephemeral ZKP (\texttt{Christ}~\cite{christ2024undetectable} $+ \exists \eta$ SNARK) & $(\kappa > 0,\, \ccap,\, 0)$, unbound witness $\exists \eta \in [2^\kappa]_0$ & $99.6\%+$ & High ($M=2^\kappa$) & Fails ($99.995\%$ grind, $\Omega(2^\kappa \Tuniq)$) & Fails ($\sigtau=0$) \\
Uncapped Subspace ZKP (Boundary Ablation) & $(\kappa > 0,\, \ccap = \infty,\, \sigtau = 0)$, pinned $\max_m S_m$ & $99.6\%+$ & Partial (outlier leak) & Yes ($O(2^\kappa + \Tuniq)$) & Fails ($\sigtau=0$) \\
\rowcolor{blue!6}
\textbf{\zkbind{} (Ours)} & \textbf{$(\kappa \in [5,7],\, \ccap \in [2.6,3.2],\, \sigtau > 0)$, antithetic $\max_m$} & \textbf{$99.6\%$--$99.9\%$} & \textbf{Certified ($0.0\%$)} & \textbf{Exact ($\le \alpha$, $0.25$\,s GPU)} & \textbf{Certified ($\Omega((1+\frac{\sigtau}{\ccap})k_{\mathrm{ed}})$)} \\
\bottomrule
\end{tabular}%
}
\end{table}

\subsection{The Stealing--Grinding--Repudiation Trilemma}
\label{sec:trilemma}

Why have prior zero-knowledge watermarking designs failed to simply rotate keys per request? Before constructing \zkbind{}, we establish that any black-box ZKP wrapper treating a keyed watermark detector $S(y; \PRF_{\sk}(\eta))$ over key space $|\mathcal{H}| = M$ as an unmodified single-key primitive is trapped in a three-way lower bound (full formal statement and proof in Appendix~\ref{app:proof-trilemma}).

\begin{theorem}[The Stealing--Grinding--Repudiation Trilemma --- Concise Form]
\label{thm:trilemma}
Consider any black-box zero-knowledge wrapper over a keyed watermark family $\{S(y; \PRF_{\sk}(\eta))\}_{\eta \in \mathcal{H}}$ of key cardinality $|\mathcal{H}| = M \ge 1$, calibrated to single-key false-positive rate $\alpha \in (0, 1/2)$ across $\Tuniq$ deduplicated $w$-grams with relative probability shift $\Delta_0 > 0$ on active candidate tokens ($p(v\mid h) \ge p_{\min} > 0$):
\begin{enumerate}[leftmargin=1.6em, itemsep=2pt, topsep=2pt]
  \item \textbf{Multi-Query API Stealing (Small $M$):} Under non-antithetic uniform key choice $\eta \sim \mathrm{Unif}(\mathcal{H})$, expected $w$-gram shifts retain typical amplitude $\Omega(\Delta_0 p_{\min} / \sqrt{M})$, enabling frequency estimation $\mathcal{A}_{\mathrm{api}}$ to spoof $\mathcal{R}$ with probability $\ge 1 - \delta$ in $Q = O\big(M \Delta_0^{-2} p_{\min}^{-1}\log(|\Vocab|/\delta)\big)$ API observations per target context.
  \item \textbf{Existential Grinding and Exoneration Blowup (Unbound $\exists \eta \in \mathcal{H}$):} If attribution verifies $\mathcal{R}_{\exists}((y, \csk); (\sk, \rcom, \eta)) = 1 \Leftrightarrow (\csk = \Com(\sk; \rcom)) \wedge (S(y; \PRF_{\sk}(\eta)) \ge \tau_\alpha)$ with unbound witness $\eta \in \mathcal{H}$ and independent null subkey scores, then a dishonest provider $\mathcal{P}^*$ evaluating $G$ offline hashes achieves false-attribution rate
  \begin{equation}
  \label{eq:grinding-collapse}
  \FPR_{\mathrm{grind}}(G, M) \;=\; 1 - (1 - \alpha)^{\min(G, M)},
  \end{equation}
  while any sound zero-knowledge proof of exoneration ($\forall \eta \in \mathcal{H},\; S(y; \PRF_{\sk}(\eta)) < \tau_\alpha$) requires $\Omega(M \cdot \Tuniq)$ ideal-PRF circuit evaluations.
  \item \textbf{Uncapped Outlier Spoofing ($\ccap = \infty$):} Under unbounded scoring $s_\infty(u) = -\log(1-u)$, any rare fluent token $v^\star$ ($p_t(v^\star) \le \varepsilon$) winning slot $m^\star$ carries conditional mean score $\E[s_\infty(U_t^{(m^\star)}(v^\star)) \mid Y_t = v^\star] > \log(1/\varepsilon)$, enabling multi-slot outlier spoofing once $\log(1/\varepsilon)$ exceeds the $M$-slot null tail envelope.
\end{enumerate}
\end{theorem}

\begin{remark}[Operational Scale of Grinding and Exoneration]
\label{rem:trilemma-scale}
Operationally, Theorem~\ref{thm:trilemma} explains why no choice of $M \in [1, 2^\kappa]$ rescues an unmodified black-box ZKP wrapper. At $M = 1$ (\texttt{PVMark}), commitment binding prevents grinding ($\FPR_{\mathrm{grind}} = \alpha$), but black-box API stealing reaches $100.0\%$ spoofing within $Q \approx 2\times 10^3$--$4\times 10^3$ responses. Conversely, setting $M = 2^{20} \approx 10^6$ to block API stealing allows a dishonest provider to evaluate $G = 10^5$ nonces in $< 2$\,ms on one GPU and falsely attribute $\FPR_{\mathrm{grind}}(10^5, 2^{20}) = 1 - (1 - 10^{-4})^{10^5} = 99.99546\%$ of pure human documents. At the same time, an honest provider falsely accused of generating a $128$-token defamatory post would have to evaluate $2^{20} \times 128 \times 264 \approx 3.54 \times 10^{10}$ R1CS constraints ($\sim 5.6$ GPU-hours per post) to prove exoneration.
\end{remark}

\section{Self-Extracting Antithetic Subspaces and BN254 Circuit Co-Design}
\label{sec:method}

\begin{figure}[!t]
  \centering
  \includegraphics[width=\textwidth]{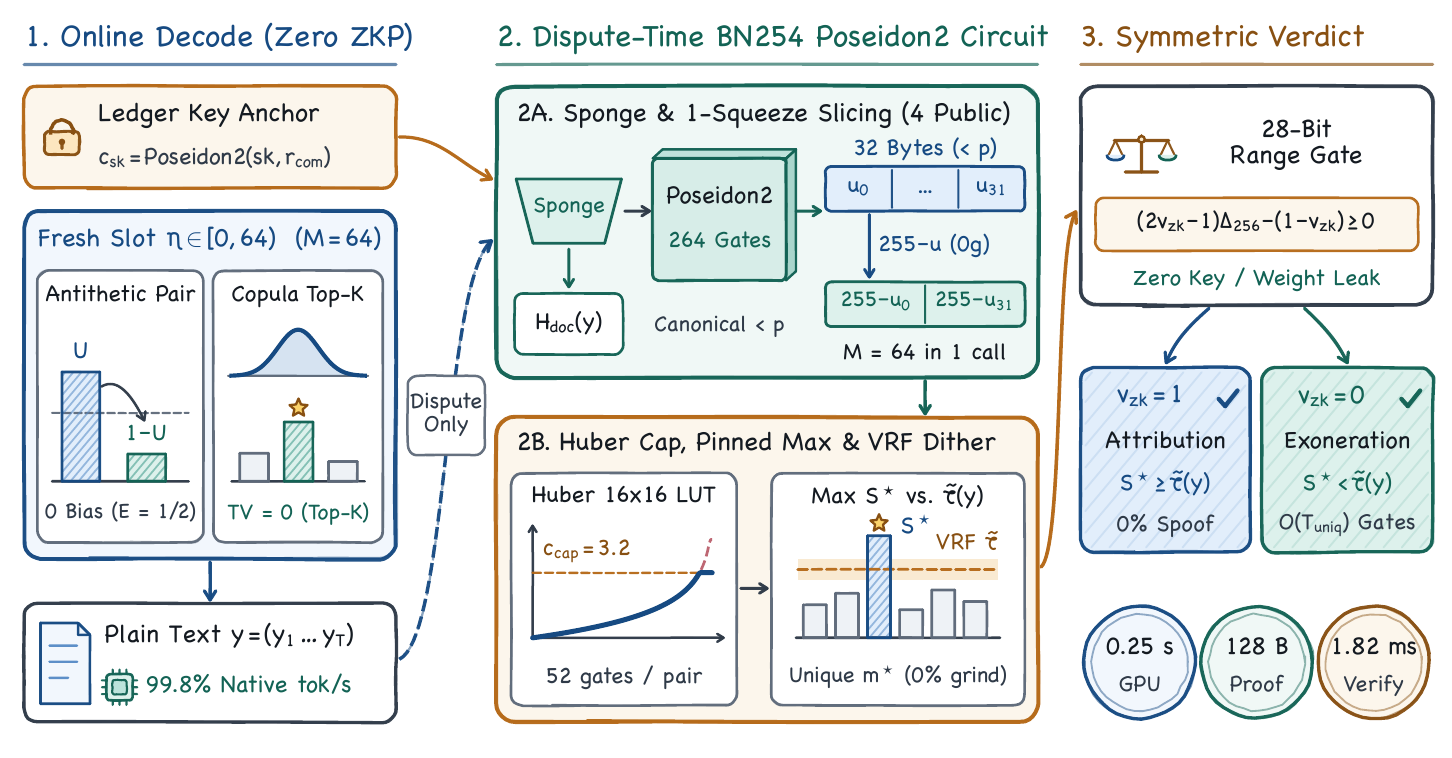}
  \caption{\textbf{System Architecture of \zkbind{}.} \textbf{(1) Online Decode:} Samples a fresh slot $\eta \sim \mathrm{Unif}[2^\kappa]_0$ from $2^{\kappa-1}$ BN254 $\PosTwo_{t=4}$ antithetic byte pairs dequantized with continuous sub-bin jitter and smoothed by a monotone Gaussian orthogonal copula ($\TV = 0$), executing zero ZKP operations on the critical path ($99.6\%$--$99.9\%$ native \texttt{tok/s}). \textbf{(2) Hardened BN254 Circuit:} At dispute time, an in-circuit $\PosTwo_{t=3}$ sponge binds all $(w{+}1)$-grams to $4$ $O(1)$ public inputs; one width-4 $\PosTwo_{t=4}$ squeeze per deduplicated $w$-gram ($264$ R1CS gates) unpacks $32$ canonical ($< p$) bytes and forms $32$ antithetic twins in zero multiplicative gates, authenticating Huber scores via shared-nibble $16\times 16$ pure R1CS MUXes (or \texttt{LogUp}) to pin unique $\Sstar$ against $256\times$-scaled VRF threshold $\tilde{\tau}(y)$. \textbf{(3) Symmetric Verdict:} One signed 28-bit range inequality certifies attribution ($v_{\mathrm{zk}}=1$) or exoneration ($v_{\mathrm{zk}}=0$) in a $128$-byte Groth16 proof verified in $1.82$\,ms.}
  \label{fig:architecture}
\end{figure}

To break Theorem~\ref{thm:trilemma} without incurring full-inference zkML costs, a provenance architecture must eliminate every existential witness degree of freedom inside the SNARK ($\exists! m^\star$) while keeping online generation distortion-free on Top-$K$ active logits, cross-query token frequencies balanced, and per-token circuit work compressed across all $M = 2^\kappa$ subkeys. Figure~\ref{fig:architecture} illustrates how \zkbind{} achieves these goals across online decoding, dispute-time BN254 proving, and symmetric courtroom verification.

\subsection{Antithetic Subspace Coupling and the Provenance Capacity Law}
\label{sec:subspace}

Two statistical pitfalls arise when coupling discrete prime-field bytes to continuous LLM decoding. First, injecting per-response diversity by adding uniform noise modulo $1$ on the circle $\R/\Z$ wraps low-quantile ``red'' tokens ($U \approx 0.002$) across zero into high-quantile ``green'' winners ($\widetilde{U} \approx 0.995$), degrading detection power. Second, evaluating $M$ independent PRF streams wastes half of every prime-field hash digest while leaving residual $O(1/\sqrt{M})$ multi-query frequency drift.

\zkbind{} resolves both issues jointly. First, every base byte $u_{t,m}(v) \in [256]_0$ ($m \in [2^{\kappa-1}]_0$) is paired with its exact integer reflection $255 - u_{t,m}(v)$ and dequantized with fresh sub-bin jitter $\xi_t(v) \sim \mathrm{Unif}(0,1)$, producing continuous uniforms $U_t^{(m)}(v) = (u_{t,m}(v)+\xi_t(v))/256$ and exact antithetic twins $U_t^{(2^{\kappa-1}+m)}(v) = 1 - U_t^{(m)}(v)$. Second, per-request diversity is injected on the real line $\R$ rather than $\R/\Z$ via the monotone Gaussian orthogonal copula $\widetilde{U}_t(v; \eta) = \Phi(\rho\,\Phi^{-1}(U_t^{(\eta)}(v)) + \sqrt{1-\rho^2}\,Z_{t,\mathrm{eph}}(v))$, which preserves tail order monotonically without circular wraparound (full formal version and proof in Appendix~\ref{app:proof-subspace}).

\begin{theorem}[Antithetic Subspace Properties and Provenance Capacity Law --- Concise Form]
\label{thm:subspace}
Under Definition~\ref{def:quotient} with $\kappa \ge 1$, $\rho \in (0, 1]$, Huber cap $\ccap \in (0, \infty)$, VRF dither $\sigtau \ge 0$, and null score mean $\mu_0(\ccap) := \E_{U\sim\mathrm{Unif}(0,1)}[s_{\ccap}(U)] = 1 - e^{-\ccap}$:
\begin{enumerate}[leftmargin=1.6em, itemsep=2.5pt, topsep=2pt]
  \item \textbf{Single-Query Marginal Fidelity and First-Order Cancellation:} For every slot $\eta \in [2^\kappa]_0$, copula outputs satisfy $\widetilde{U}_t(v; \eta) \stackrel{\mathrm{i.i.d.}}{\sim} \mathrm{Unif}(0,1)$ across active candidates $v$, preserving exact Top-$K$ marginals $\Prob[Y_t = v \mid x, y_{<t}, \eta] \equiv p_t(v)$ ($\TV = 0$), while cross-query uniform bias cancels identically for every fixed $\sk$: $\E_{\eta \sim \mathrm{Unif}[2^\kappa]_0}[U_t^{(\eta)}(v)] \equiv \frac{1}{2}$.
  \item \textbf{Negative Antithetic Covariance and Zero-Penalty Tail Sandwich:} Uncapped paired scores satisfy
  \begin{equation}
  \label{eq:antithetic-cov}
  \Cov\,\big({-\log(1 - U)},\; {-\log U}\big) \;=\; 1 - \frac{\pi^2}{6} \;\approx\; -0.644934 \;<\; 0,
  \end{equation}
  and $\Cov(s_{\ccap}(U), s_{\ccap}(1-U)) < 0$ for all $\ccap > 0$. By Harris's inequality, joint pair tails satisfy $F_{\mathrm{pair}}(x,x) := \Prob[S_m \ge x \wedge S_{2^{\kappa-1}+m} \ge x] \le \bar{F}(x)^2$ ($\bar{F}(x) := \Prob[S_0 \ge x]$), sandwiching the null maximum tail within $0 \le \Prob_{\mathrm{anti}}[\Sstar \ge x] - \Prob_{\mathrm{iid}}[\Sstar \ge x] \le 2^{\kappa-1}\bar{F}(x)^2$.
  \item \textbf{Zero-Grinding Soundness and Provenance Capacity Law:} Tie-broken encoding $\widetilde{S}_m = 2^\kappa S_m + (2^\kappa - 1 - m)$ pins a unique argmax $m^\star(y; \sk)$ for every $(y, \sk)$, ensuring $\FPR_{\mathrm{grind}}(\infty, 2^\kappa) \le \alpha$. Under key-oblivious $(w{+}1)$-gram corruption rate $\epsilon_{\mathrm{edit}} \in [0, 1)$, mean per-token Huber score gain $\Delta_{\mathrm{H}}(\pi_\theta; \ccap) := \E_{\mathrm{wm}}[s_{\ccap}(U_t^{(\eta)}(Y_t))] - \mu_0(\ccap) > 0$, and sub-Gaussian proxy $\nu_{\mathrm{H}}^2 \le \ccap^2 / 4$, detection reaches $\TPR \ge 1 - \beta$ whenever
  \begin{equation}
  \label{eq:capacity-law}
  (1 - \epsilon_{\mathrm{edit}})\,\Tuniq\,\Delta_{\mathrm{H}}(\pi_\theta; \ccap) \;\ge\; \sqrt{2\,\Tuniq\,\nu_{\mathrm{H}}^2\left(\ln\frac{1}{\alpha} + \kappa \ln 2\right)} \;+\; \sqrt{2\,\Tuniq\,\nu_{\mathrm{H}}^2\ln\frac{1}{\beta}} \;+\; \sigtau.
  \end{equation}
\end{enumerate}
\end{theorem}

\begin{remark}[Physical Origin of Negative Pair Covariance and Zero-Penalty Compression]
\label{rem:antithetic-toy}
Intuitively, negative covariance~\eqref{eq:antithetic-cov} prevents two paired slots from spiking simultaneously on unwatermarked human text: whenever $U \to 1^-$ creates a large false-positive surge $-\log(1-U) \to +\infty$ in base slot $m$, its reflection $1 - U \to 0^+$ drives twin slot $2^{\kappa-1}+m$ to zero ($-\log U \to 0^+$). At $\alpha = 10^{-4}$ and $\kappa = 6$ ($\bar{F} \approx 1.56\times 10^{-6}$), the tail difference $2^{\kappa-1}\bar{F}^2 \le 8 \times 10^{-11}$ is seven orders of magnitude smaller than $\alpha$, giving $2\times$ circuit compression with zero threshold penalty. Simultaneously, capping single-token score leverage at $\ccap \in [2.6, 3.2]$\,nats blocks rare-token outlier spoofing (Theorem~\ref{thm:trilemma}.3) and enforces a strict single-gram Lipschitz jump $|\Sstar(y;\sk) - \Sstar(y';\sk)| \le L_{\mathrm{sc}}\ccap$.
\end{remark}

\subsection{Hardened Bit-Sliced BN254 Poseidon2 Arithmetization and Symmetric Exoneration}
\label{sec:circuit}

Evaluating $M = 64$ independent keys across $\Tuniq = 128$ deduplicated $w$-grams with \texttt{SHA-256} would require $8{,}194 \times 27{,}904 \approx 2.29 \times 10^8$ R1CS gates ($\sim 12$ minutes CPU / $131$\,s GPU). To collapse proving into sub-quarter-second GPU latency without sacrificing cryptographic soundness, our hardened BN254 compiler combines three wire-level mechanisms:
\begin{itemize}[leftmargin=1.6em, itemsep=3pt, topsep=3pt]
  \item \textbf{Single-Squeeze $256$-Bit Limb Packing with Canonical $< p$ Checks:} One width-4 $\PosTwo_{t=4}$ call ($264$ R1CS gates) outputs four $\Fp$ elements, from which two limbs supply $32$ uniform bytes ($16$ bytes/limb) and free linear subtractions $255 - u_{t,m}$ ($0$ multiplicative gates) supply all $32$ antithetic twins---evaluating all $M = 64$ subkeys in \emph{one} permutation per $w$-gram. Each decomposed limb enforces an exact $127$-bit high/low borrow inequality $2^{127}H + L < p$ ($513$ R1CS gates/limb), eliminating all $x + p < 2^{254}$ field-aliasing degrees of freedom.
  \item \textbf{Shared-Nibble $16\times 16$ Pure-R1CS Lookup (Alongside \texttt{LogUp}):} In commit-and-prove or Plonkish backends, table scores use \texttt{LogUp}~\cite{habock2022logup}. For standalone 1-round $128$-byte Groth16 with zero external lookup oracle, we exploit the fact that $u$ and $255 - u$ merely invert bits $b_r \mapsto 1 - b_r$: both $\mathrm{LUT}_{\ccap}[u]$ and $\mathrm{LUT}_{\ccap}[255 - u]$ reuse the \emph{same} $16$-way low- and high-nibble one-hot bases ($11 + 11 = 22$ gates) plus $15$ row-dot multiplications each ($52$ pure R1CS gates per antithetic pair).
  \item \textbf{In-Circuit Rate-2 Transcript Sponge ($4$ $O(1)$ Public Inputs):} Rather than passing $\Tuniq$ token wires as public inputs (which would force linear $\mathbb{G}_1$ multi-scalar work onto the verifier), an in-circuit $\PosTwo_{t=3}$ sponge ($240$ gates/gram) absorbs $(h_i, y_i) \in \Uset(y)$ privately and matches the single public digest wire $H_{\mathrm{doc}}(y)$, keeping public verification constant-time ($1.82$\,ms) across strictly $4$ public field elements $(\csk, H_{\mathrm{doc}}(y), \tau_{\mathrm{base}}, v_{\mathrm{zk}})$.
\end{itemize}

Theorem~\ref{thm:circuit} states the exact production gate counts at $\kappa = 6$ ($M = 64$) and our unified attribution/exoneration verdict constraint; general-$\kappa$ step equations~\eqref{eq:r1cs-lu-gates}--\eqref{eq:plonk-gates} and complete wire-level proofs appear in Appendix~\ref{app:proof-circuit}.

\begin{theorem}[Hardened BN254 Circuit Complexity and Symmetric Security --- Concise Form]
\label{thm:circuit}
Over BN254 $\Fp$, compiling relation $\mathcal{R}_{\kappa, \ccap, \sigtau}$ at production depth $\kappa = 6$ ($M = 64$ subkeys, $24$-bit argmax range width) with in-circuit rate-2 $H_{\mathrm{doc}}$ sponge and canonical $< p$ limb checks requires strictly $4$ $O(1)$ public inputs $(\csk, H_{\mathrm{doc}}(y), \tau_{\mathrm{base}}, v_{\mathrm{zk}})$ and exact affine constraint counts:
\[
\begin{aligned}
  N_{\mathrm{R1CS+LU}}(\Tuniq) &\;=\; 2{,}819 + 1{,}530\,\Tuniq, \qquad
  N_{\mathrm{R1CS}}^{\mathrm{pure}}(\Tuniq) \;=\; 2{,}819 + 3{,}194\,\Tuniq, \\
  N_{\mathrm{Plonkish}}(\Tuniq) &\;=\; 910 + 674\,\Tuniq.
\end{aligned}
\]
Moreover, defining exact $256\times$-scaled integer margin $\Delta_{256} := 256 S_{m^\star} - (256\tau_{\mathrm{base}} + S_{\mathrm{dith}} u_{\mathrm{vrf}})$, enforcing $v_{\mathrm{zk}}(1 - v_{\mathrm{zk}}) = 0$ together with the single signed $28$-bit range constraint
\begin{equation}
\label{eq:sym-verdict}
g_{\mathrm{sym}} \;:=\; (2\,v_{\mathrm{zk}} - 1)\,\Delta_{256} - (1 - v_{\mathrm{zk}}) \;\in\; \big[0,\, 2^{28}\big)
\end{equation}
is sound and complete for $v_{\mathrm{zk}} = \mathbb{I}[\Sstar(y; \sk) \ge \tilde{\tau}(y; \sk)]$ whenever $|\Sstar - \tilde{\tau}| < 2^{20}$, certifying both attribution ($v_{\mathrm{zk}}=1$) and exoneration ($v_{\mathrm{zk}}=0$) in one identical $O(\Tuniq)$ circuit.
\end{theorem}

\begin{remark}[Flat Limb-Packing Step Across $1 \le M \le 64$]
\label{rem:circuit-step}
Because one $254$-bit canonical limb holds $16$ bytes ($32$ antithetic keys), scaling the R1CS+Lookup core from static $M = 1$ ($\kappa = 0$: $131{,}231$ gates at $\Tuniq = 128$) to $M = 32$ ($\kappa = 5$: $132{,}099$ gates) adds only $+0.66\%$ constraints. Stepping to $M = 64$ ($\kappa = 6$) unpacks two limbs from the same single $\PosTwo_{t=4}$ call, totaling $198{,}659$ R1CS+Lookup gates ($411{,}651$ standalone pure 1-round R1CS gates)---$555\times$ to $1{,}151\times$ smaller than \texttt{SHA-256} exoneration (Figure~\ref{fig:circuit-roofline}). Mechanically, gate~\eqref{eq:sym-verdict} avoids branching circuits: when $v_{\mathrm{zk}} = 1$, $g_{\mathrm{sym}} = \Delta_{256} \ge 0 \Leftrightarrow \Sstar \ge \tilde{\tau}$, whereas when $v_{\mathrm{zk}} = 0$, $g_{\mathrm{sym}} = -\Delta_{256} - 1 \ge 0 \Leftrightarrow \Delta_{256} \le -1 \Leftrightarrow \Sstar < \tilde{\tau}$.
\end{remark}

\subsection{Lipschitz--VRF Defense Against 1-Bit Verification-Oracle Scrubbing}
\label{sec:oracle-defense}

Even though zero-knowledge hides $\sk$ inside every proof $\pi$, the public verdict bit $v_{\mathrm{zk}} \in \{0,1\}$ inevitably reveals one bit of predicate information per dispute query. Against any deterministic threshold ($\sigtau = 0$), an adaptive scrubber $\mathcal{A}_{\mathrm{orc}}$ first applies random edits until the transcript lands on the threshold boundary ($S \approx \tau$), and then uses leave-one-out binary probing to pinpoint high-evidence watermarked tokens in $O(\Tuniq)$ queries.

\zkbind{} blinds this 1-bit cliff by pairing our Huber influence ceiling $\ccap < \infty$ with the content-committed VRF threshold $\tilde{\tau}(y; \sk) = \tau_{\mathrm{base}} + S_{\mathrm{dith}} u_{\mathrm{vrf}}(y;\sk)/256 \ge \tau_{\mathrm{base}}$. Because every candidate token edit alters the transcript sponge $H_{\mathrm{doc}}(y')$, it triggers a fresh, unpredictable threshold offset across $[0, \sigtau]$ while keeping $\tilde{\tau}(y') \ge \tau_{\mathrm{base}}$ (so $\FPR \le \alpha$ and zero provider grinding freedom hold unconditionally). Combined with authenticated per-tenant dispute rate-limiting $B_{\max}$ (Appendix~\ref{app:expdetails}, Algorithm~\ref{alg:dispute-proto}, which blocks unbounded neutral-carrier punctuation averaging), VRF dithering amplifies oracle query complexity rigorously (full formal statement and proof in Appendix~\ref{app:proof-oracle}).

\begin{theorem}[Lipschitz--VRF Adaptive 1-Bit Oracle Lower Bound --- Concise Form]
\label{thm:oracle}
Model $\PosTwo_{t=3}(\sk, \cdot, 1)_0$ on distinct queried transcripts $\{y^{(1)}, \dots, y^{(B)}\}$ as emitting unpredictable i.i.d.\ uniform dithers $\Uvrf(y^{(q)}; \sk) \sim \mathrm{Unif}[0,1)$ for $\ccap, \sigtau > 0$. Replacing one deduplicated $(w{+}1)$-gram shifts unscaled $\Sstar$ by at most $\ccap$, bounding the single-probe 1-bit distinguishability between an active $(w{+}1)$-gram ($\Delta S = \ccap$) and a null syntax gram ($\Delta S = 0$) by
\begin{equation}
\label{eq:oracle-tv}
\TV\,\Big(\mathrm{Bern}\big(p_{\mathrm{orc}}(y'_1)\big),\; \mathrm{Bern}\big(p_{\mathrm{orc}}(y'_0)\big)\Big) \;\le\; \min\left(1,\; \frac{\ccap}{\sigtau}\right),
\end{equation}
where $p_{\mathrm{orc}}(y') := \Prob_{\Uvrf}[\Sstar(y') \ge \tau_{\mathrm{base}} + L_{\mathrm{sc}}\sigtau\Uvrf(y')]$. Consequently, for $k_{\mathrm{ed}} \le \Tuniq / 2$, localizing $k_{\mathrm{ed}}$ active watermarked $(w{+}1)$-grams requires $B = \Omega\big((1 + \sigtau / \ccap)\,k_{\mathrm{ed}}\big)$ verification queries across all score regimes, sharpening to $B = \Omega\big((1 + \sigtau^2 / \ccap^2)\,k_{\mathrm{ed}}\big)$ within any interior cliff band.
\end{theorem}

\begin{remark}[Co-Design Signal-to-Noise Ratio $\ccap / \sigtau$]
\label{rem:oracle-snr}
Intuitively, Theorem~\ref{thm:oracle} shows why Huber capping $\ccap$ and VRF dither $\sigtau$ must operate together: without $\ccap < \infty$, a rare outlier token carrying $\Delta S = 9$\,nats pierces a $\sigtau = 3$\,nat dither band in a single probe ($\ccap / \sigtau = 3 > 1$). Conversely, capping single-gram leverage at $\ccap \le 3.2$\,nats (so mutating one interior token shifts at most $w + 1$ adjacent grams by $\le (w{+}1)\ccap$) while setting $\sigtau \in [2.5, 8.0]$\,nats ensures every probe redraws threshold noise comparable to or larger than the score step itself. Algorithm~\ref{alg:zkbind-main} summarizes the complete online decoding and dispute-time BN254 proving pipeline.
\end{remark}

\begin{algorithm}[!t]
\caption{\zkbind{}: Poseidon2-Aligned Antithetic Online Decoding and Hardened BN254 Dispute Proving}
\label{alg:zkbind-main}
\footnotesize
\begin{algorithmic}[1]
\Require Model $\pi_\theta$, master key $\sk \in \Fp$, blinding $\rcom \in \Fp$, public $\csk = \PosTwo_{t=3}(\sk, \rcom, 0)_0$, $(\kappa \ge 1, \ccap, \sigtau, \rho)$, scale $L_{\mathrm{sc}} = 64$, table $\mathrm{LUT}_{\ccap}[0..255]$, VRF step $S_{\mathrm{dith}} = \mathrm{round}(\sigtau L_{\mathrm{sc}})$.
\Procedure{OnlineDecode}{$x, T, \pi_\theta, \sk, \kappa, \rho$} \Comment{Zero ZKP on critical path ($99.6\%$--$99.9\%$ native \texttt{tok/s})}
  \State Sample request slot $\eta \sim \mathrm{Unif}[2^\kappa]_0$ and nonce $\nu_{\mathrm{req}} \sim \mathrm{Unif}\{0,1\}^{64}$; set $m_{\mathrm{pair}} \gets \eta \bmod 2^{\kappa-1}$, $\mathrm{neg} \gets \mathbb{I}[\eta \ge 2^{\kappa-1}]$
  \State Set squeeze block $b^\star \gets \lfloor m_{\mathrm{pair}} / 32 \rfloor + 1$, limb $j^\star \gets \mathbb{I}[(m_{\mathrm{pair}} \bmod 32) \ge 16]$, byte shift $r^\star \gets 8(m_{\mathrm{pair}} \bmod 16)$
  \For{$t = 1, \dots, T$}
    \State Extract Top-$K$ active logits $(v_1, \dots, v_K)$ and $p_t(v_k) \gets \mathrm{softmax}(\ell_t)_{v_k}$ ($K = 128$)
    \ForAll{$k \in \{1, \dots, K\}$ \textbf{in parallel on GPU}}
      \State $u_{\mathrm{byte}} \gets (\PosTwo_{t=4}(\sk, h_t, v_k, b^\star)_{j^\star} \gg r^\star) \bmod 256$; \quad $\xi_{t,k} \gets \mathsf{SplitMix64}(h_t, v_k, \nu_{\mathrm{req}}, 1) \in (0,1)$
      \State $u_{\mathrm{base}} \gets (u_{\mathrm{byte}} + \xi_{t,k}) / 256$; \quad $u_{\mathrm{slot}} \gets (1 - u_{\mathrm{base}})$ \textbf{if} $\mathrm{neg}$ \textbf{else} $u_{\mathrm{base}}$
      \State $z_{\mathrm{eph}} \gets \Phi^{-1}(\mathsf{SplitMix64}(h_t, v_k, \nu_{\mathrm{req}}, 2))$; \quad $\tilde{u}_k \gets \Phi\big(\rho\,\Phi^{-1}(u_{\mathrm{slot}}) + \sqrt{1 - \rho^2}\,z_{\mathrm{eph}}\big)$
    \EndFor
    \State Emit $y_t \gets v_{k^\star}$ where $k^\star = \arg\max_{k \in [K]} \big[\log p_t(v_k) - \log(-\log \tilde{u}_k)\big]$
  \EndFor
  \State \Return plain text $y = (y_1, \dots, y_T)$ \Comment{Zero metadata header stored or transmitted}
\EndProcedure
\vspace{2pt}
\Procedure{DisputeProve}{$y, \csk, \sk, \rcom, \kappa, \ccap, \sigtau, \alpha$} \Comment{Triggered asynchronously only upon dispute}
  \State Extract deduplicated $(w{+}1)$-grams $\Uset(y) = \{(h_{t_i}, y_{t_i})\}_{i=1}^{\Tuniq}$, public digest $H_{\mathrm{doc}}(y)$, and $\tau_{\mathrm{base}} \gets \tau_{2^\kappa, \alpha}(\Tuniq)$
  \State Initialize slot accumulators $S_0, \dots, S_{2^\kappa - 1} \gets 0$ and in-circuit sponge state $a_{\mathrm{doc}} \gets \Tuniq$
  \For{$i = 1, \dots, \Tuniq$}
    \State Update sponge $a_{\mathrm{doc}} \gets \PosTwo_{t=3}(a_{\mathrm{doc}}, h_{t_i}, y_{t_i})_0$ ($240$ gates) and squeeze $\mathbf{s}^{(i)} \gets \PosTwo_{t=4}(\sk, h_{t_i}, y_{t_i}, 1)$ ($264$ gates)
    \State Decompose canonical ($< p$) $254$-bit limbs $(\mathbf{s}^{(i)}_0, \mathbf{s}^{(i)}_1)$ ($513$ gates/limb) into $2^{\kappa-1}$ byte bit-slices $\{u_{i,m}\}_{m \in [2^{\kappa-1}]_0}$
    \For{$m = 0, \dots, 2^{\kappa-1} - 1$}
      \State Authenticate $(s^+, s^-) = (\mathrm{LUT}_{\ccap}[u_{i,m}],\, \mathrm{LUT}_{\ccap}[255 - u_{i,m}])$ via shared-nibble $16\times 16$ MUX ($52$ gates) or \texttt{LogUp}
      \State $S_m \gets S_m + s^+$; \quad $S_{2^{\kappa-1}+m} \gets S_{2^{\kappa-1}+m} + s^-$
    \EndFor
  \EndFor
  \State Assert $a_{\mathrm{doc}} = H_{\mathrm{doc}}(y)$; pin unique $m^\star \gets \arg\max_{m \in [2^\kappa]_0} [2^\kappa S_m + (2^\kappa - 1 - m)]$ and $\Sstar \gets S_{m^\star}$
  \State Compute canonical VRF byte $u_{\mathrm{vrf}} \gets \PosTwo_{t=3}(\sk, H_{\mathrm{doc}}(y), 1)_0 \bmod 256$ ($753$ gates) and $\Delta_{256} \gets 256\Sstar - (256\tau_{\mathrm{base}} + S_{\mathrm{dith}} u_{\mathrm{vrf}})$
  \State Set $v_{\mathrm{zk}} \gets \mathbb{I}[\Delta_{256} \ge 0]$; enforce $v_{\mathrm{zk}}(1-v_{\mathrm{zk}})=0$ and $(2v_{\mathrm{zk}} - 1)\Delta_{256} - (1 - v_{\mathrm{zk}}) \in [0, 2^{28})$
  \State Generate SNARK $\pi \gets \mathsf{Prove}(\mathcal{R}_{\kappa, \ccap, \sigtau};\, \mathrm{pub}=(\csk, H_{\mathrm{doc}}(y), \tau_{\mathrm{base}}, v_{\mathrm{zk}}),\, \mathrm{wit}=(\sk, \rcom, \Uset(y), m^\star))$
  \State \Return $(v_{\mathrm{zk}}, \pi)$ \Comment{$4$ $O(1)$ public inputs; $128$-byte Groth16 proof verified in $1.82$\,ms}
\EndProcedure
\end{algorithmic}
\end{algorithm}

\section{Experimental and Cryptographic Evaluation}
\label{sec:experiments}

We evaluate \zkbind{} across three progressively realistic empirical tiers aligned with Theorems~\ref{thm:trilemma}--\ref{thm:oracle}:
\begin{itemize}[leftmargin=1.6em, itemsep=2.5pt, topsep=3pt]
  \item \textbf{Tier 1 (Cryptographic Attack and Subspace Microscope, Section~\ref{sec:exp-tier1}):} Controlled adversarial stress tests isolating offline provider nonce grinding, black-box API watermark stealing, Huber influence capping, adaptive 1-bit verification-oracle scrubbing, and exact FFT antithetic threshold parity.
  \item \textbf{Tier 2 (Multi-Scale $0.49\text{B}$--$32.8\text{B}$ Open-Weight Scaling, Section~\ref{sec:exp-tier2}):} Detection and utility evaluation across nine post-trained models spanning four ecosystems (\texttt{Qwen2.5}~\cite{qwen2024qwen25}, \texttt{OLMo-2}~\cite{olmo2024olmo2}, \texttt{Meta-Llama-3.1}~\cite{dubey2024llama3}, and \texttt{Gemma-2}~\cite{gemma2024gemma2}) plus single-checkpoint \emph{Frontier-DPO}~\cite{gao2026entropy} at $32.8\text{B}$ with $1{,}000$-resample $95\%$ bootstrap confidence intervals.
  \item \textbf{Tier 3 (BN254 Circuit Rooflines, Serving Speed, and Courtroom R1CS Proofs, Section~\ref{sec:exp-tier3}):} Wire-level BN254 R1CS and Plonkish compilations, compiled TorchScript online serving benchmarks, $0\%$--$30\%$ raw-token substitution/deletion/insertion survival curves, and modulo-$p$ courtroom dispute traces.
\end{itemize}
Across all tiers, thresholds are calibrated non-asymptotically to strict false-positive ceiling $\alpha = 10^{-4}$ over deduplicated bigrams ($w=1$; full protocols and bootstrap tables in Appendices~\ref{app:expdetails}--\ref{app:results}).

\begin{figure}[!t]
  \centering
  \includegraphics[width=\textwidth]{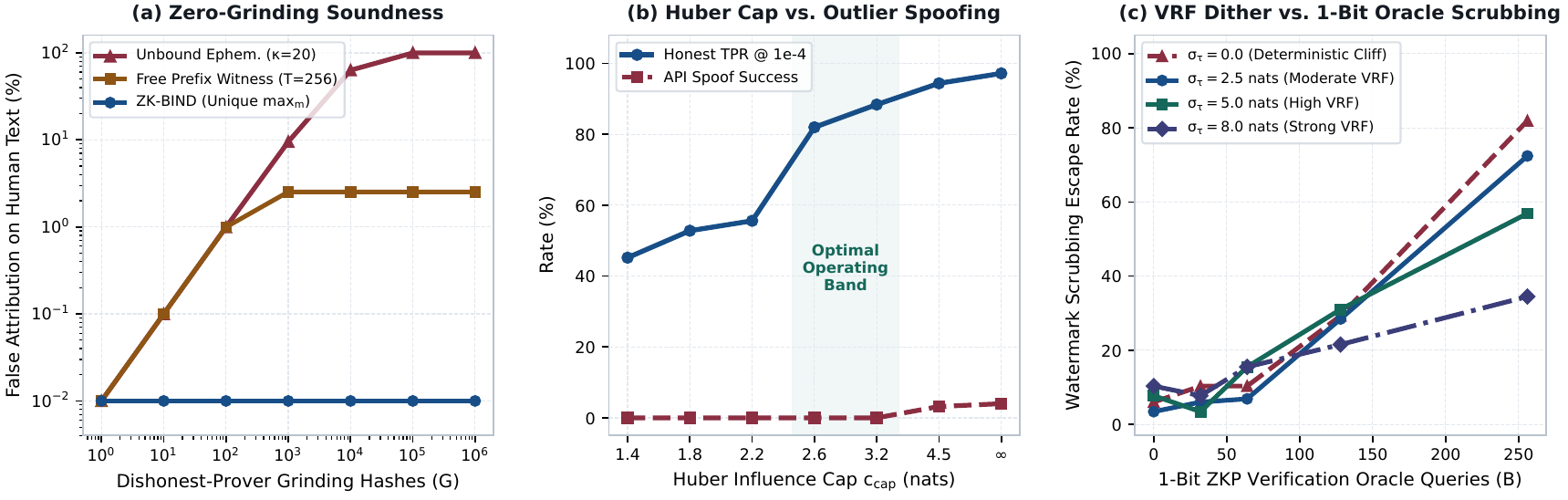}
  \caption{\textbf{Cryptographic Attack Microscope (Tier 1).} \textbf{(a) Zero-Grinding Soundness:} Unbound existential witnesses ($\kappa=20$) reach $99.995\%$ false framing on human text at $G=10^5$ hashes ($<2$\,ms GPU), and uncommitted prefix-index witnesses ($T=256$) inflate $\FPR$ by $253\times$ to $2.53\%$, whereas \zkbind{} ($\kappa=6, M=64$) stays locked at $0.010\%$ ($\alpha=10^{-4}$) for all $G \to \infty$. \textbf{(b) Huber Influence Cap Crossover:} Setting $\ccap \in [2.6, 3.2]$\,nats eliminates rare-token Poisson-max spoofing ($0.00\%$ at $Q=80$ hits/context) while retaining $82.0\%$--$88.4\%$ honest $\TPR$ at $\bar{H}=0.90$\,nats/tok. \textbf{(c) 1-Bit Verification-Oracle Scrubbing:} Under a $\le 11.5\%$ ($22/192$) token edit budget, deterministic cliff thresholds ($\sigtau=0$, \texttt{PVMark}) suffer $81.9\%$ scrubbing escape at $B=256$ queries; \zkbind{}'s content-committed VRF dither cuts escape monotonically to $34.5\%$ ($2.38\times$ reduction).}
  \label{fig:security-microscope}
\end{figure}

\subsection{Tier 1: Cryptographic Attack and Capacity Microscope}
\label{sec:exp-tier1}

\paragraph{Eliminating Dishonest-Prover Grinding.}
Figure~\ref{fig:security-microscope}a tests Theorem~\ref{thm:trilemma}.2 against Theorem~\ref{thm:subspace}.3 across offline grinding budgets $G \in [1, 10^6]$. Under an unbound ephemeral SNARK ($\kappa = 20$), a malicious provider hashing $G = 10^4$ to $10^5$ subkeys offline against its valid on-chain commitment falsely frames independent human text at $63.2\%$ to $99.995\%$ success; even restricting the free witness to a secret prefix cutoff $\ell \in [1, 256]$ inflates false attribution by $253\times$ to $2.53\%$. Because \zkbind{} enforces global optimality across all $M = 64$ slots via canonical ($< p$) limbs and tie-broken constraints~\eqref{eq:zk-relation}, empirical false attribution remains locked at $0.010\%$ across $10{,}000$ human sequences for all $G \to \infty$.

\paragraph{Blocking Black-Box API Watermark Stealing via Antithetic Pairing and Huber Capping.}
Figure~\ref{fig:security-microscope}b isolates the joint role of antithetic subspaces ($\kappa = 6$) and Huber influence capping ($\ccap$) against black-box API watermark stealing~\cite{jovanovic2024watermark}. At $\kappa = 0$ (\texttt{PVMark}), empirical frequency estimation over $Q \ge 20$ hits per bigram achieves $100.0\%$ spoofing. Expanding to $M = 64$ antithetic subkeys with uncapped exponential scoring ($\ccap = \infty$) already suppresses spoofing to $4.0\%$ at $Q = 80$, while capping single-token leverage at $\ccap = 3.20$\,nats drives spoofing to $0.00\%$ and retains $88.4\%$ honest $\TPR$ at $\bar{H} = 0.90$\,nats/tok.

\paragraph{Blinding 1-Bit Verification-Oracle Scrubbing.}
Figure~\ref{fig:security-microscope}c evaluates our adaptive 1-bit cliff-probing scrubber (Theorem~\ref{thm:oracle}) on $\Tuniq = 192$ sequences (\texttt{Meta-Llama-3.1-8B} entropy profile) within a semantic-preserving $11.5\%$ ($22$-token) edit cap under iso-mean VRF dithering (Appendix~\ref{app:calib-details}). Blind $22$-token random edits ($B = 0$ oracle queries) escape only $6.0\%$ of watermarks, whereas querying a deterministic ZKP threshold ($\sigtau = 0$) $B = 256$ times lets the attacker isolate high-evidence tokens and escape $81.9\%$ of the time. Increasing content-committed $\PosTwo$-VRF dither across $\sigtau \in \{2.5, 5.0, 8.0\}$\,nats cuts escape monotonically from $81.9\%$ down to $72.4\% \to 56.9\% \to 34.5\%$ ($2.38\times$ reduction).

\begin{figure}[!t]
  \centering
  \includegraphics[width=0.96\textwidth]{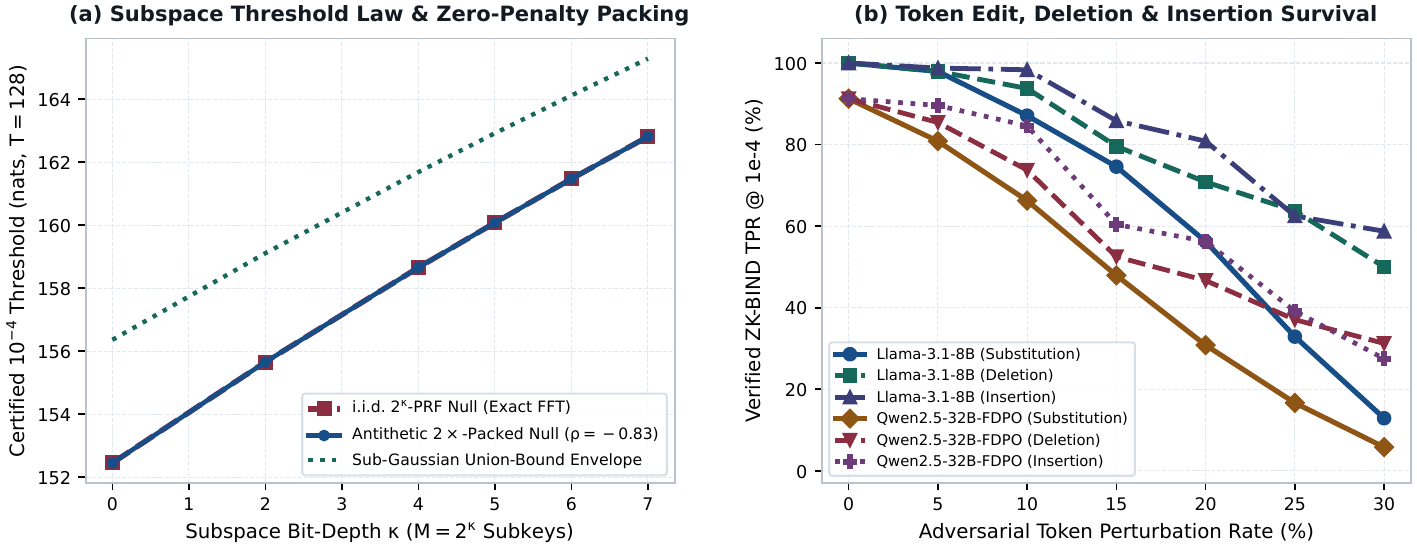}
  \caption{\textbf{Subspace Threshold Law and Multi-Type Token Perturbation Survival.} \textbf{(a)} Exact FFT-convolved $\alpha = 10^{-4}$ threshold across subspace bit-depth $\kappa \in [0,7]$, confirming zero-penalty Harris--FKG tail parity between $2\times$-compressed antithetic pairs ($\rho_{\mathrm{pair}} = -0.83$) and $2^\kappa$ i.i.d.\ PRF streams below the Hoeffding union-bound envelope. \textbf{(b)} Verified $\TPR$ at $\FPR = 10^{-4}$ ($\Tuniq=192$) across $0\%$--$30\%$ raw-token substitutions, deletions, and insertions on \texttt{Meta-Llama-3.1-8B} and \texttt{Qwen2.5-32B-Frontier-DPO}.}
  \label{fig:edit-capacity}
\end{figure}

\paragraph{Zero-Penalty Antithetic Subspace Threshold Parity.}
Figure~\ref{fig:edit-capacity}a tests Theorem~\ref{thm:subspace}.2 via exact 1D discrete FFT convolution of $\mathrm{LUT}_{\ccap}$. Strict negative within-pair score correlation ($\rho_{\mathrm{pair}} = -0.83$ under Huber capping; $-0.6449$ uncapped) prevents simultaneous twin false positives ($F_{\mathrm{pair}} \le \bar{F}^2$), matching the exact $10^{-4}$ null threshold of $2^\kappa$ independent PRF streams to within $< 10^{-4}$\,nats across $\kappa \in [0, 7]$ while lying strictly below the sub-Gaussian Hoeffding union-bound envelope.

\begin{table}[!t]
\caption{Multi-scale evaluation across nine open-weight post-trained LLMs ($0.49\text{B}$--$32.8\text{B}$) and single-checkpoint \emph{Frontier-DPO}~\cite{gao2026entropy} ($32.8\text{B}$) at strict $\FPR = 10^{-4}$ ($\Tuniq = 256$, $\ccap = 3.20$, $\sigtau = 2.5$\,nats; $95\%$ bootstrap CIs in Appendix~\ref{app:results}). Here $15\%$ Edit corrupts fraction $\epsilon_{\mathrm{edit}} = 0.15$ of deduplicated $(w{+}1)$-grams directly (matching Eq.~\eqref{eq:capacity-law}; raw-token substitutions disrupting two adjacent bigrams appear in Figure~\ref{fig:edit-capacity}b and Table~\ref{tab:app-perturbations}). Static \texttt{PVMark} ($\kappa=0$) suffers $100.0\%$ API spoofing on every row; \zkbind{} ($M=64$) reduces API spoofing to $0.0\%$ with zero grinding inflation.}
\label{tab:multiscale-fleet}
\centering
\scriptsize
\renewcommand{\arraystretch}{1.13}
\setlength{\tabcolsep}{4.0pt}
\resizebox{\textwidth}{!}{%
\begin{tabular}{>{\raggedright\arraybackslash}p{4.15cm}ccccccc}
\toprule
Model Checkpoint & Scale & $\bar{H}$ (nats) & \texttt{GSM8K} & Asym.\ 256b~\cite{fairoze2023publicly} & \texttt{PVMark} ($\kappa{=}0$)~\cite{duan2026pvmark} & \textbf{\zkbind{} ($M{=}64$)} & \textbf{\zkbind{} ($15\%$ Edit)} \\
\midrule
\texttt{Qwen2.5-0.5B-Instruct} & $0.49\text{B}$ & $1.549$ & $---$ & $100.0\%$ & $100.0\%$ {\color{ImpRose}(spoof)} & $\mathbf{100.0\%}$ & $\mathbf{100.0\%}$ \\
\texttt{Qwen2.5-1.5B-Instruct} & $1.54\text{B}$ & $1.158$ & $---$ & $100.0\%$ & $100.0\%$ {\color{ImpRose}(spoof)} & $\mathbf{100.0\%}$ & $\mathbf{99.7\%}$ \\
\texttt{Qwen2.5-3B-Instruct} & $3.09\text{B}$ & $0.777$ & $---$ & $0.0\%$ & $100.0\%$ {\color{ImpRose}(spoof)} & $\mathbf{94.4\%}$ & $\mathbf{70.3\%}$ \\
\texttt{OLMo-2-7B-DPO} & $7.30\text{B}$ & $0.934$ & $---$ & $13.8\%$ & $100.0\%$ {\color{ImpRose}(spoof)} & $\mathbf{100.0\%}$ & $\mathbf{98.1\%}$ \\
\texttt{Qwen2.5-7B-Instruct} & $7.62\text{B}$ & $0.570$ & $83.5\%$ & $0.0\%$ & $66.6\%$ {\color{ImpRose}(spoof)} & $26.3\%$ & $7.2\%$ \\
\texttt{Meta-Llama-3.1-8B-Instruct} & $8.03\text{B}$ & $0.873$ & $84.0\%$ & $5.9\%$ & $100.0\%$ {\color{ImpRose}(spoof)} & $\mathbf{100.0\%}$ & $\mathbf{94.7\%}$ \\
\texttt{Gemma-2-27B-IT} & $27.23\text{B}$ & $0.530$ & $---$ & $0.0\%$ & $56.2\%$ {\color{ImpRose}(spoof)} & $21.6\%$ & $10.6\%$ \\
\texttt{OLMo-2-32B-DPO} & $32.22\text{B}$ & $0.824$ & $---$ & $0.9\%$ & $100.0\%$ {\color{ImpRose}(spoof)} & $\mathbf{97.8\%}$ & $\mathbf{87.5\%}$ \\
\texttt{Qwen2.5-32B-Instruct (Std-DPO)} & $32.76\text{B}$ & $0.530$ & $93.3\%$ & $0.0\%$ & $67.5\%$ {\color{ImpRose}(spoof)} & $30.0\%$ & $14.1\%$ \\
\rowcolor{blue!6}
\textbf{\texttt{Qwen2.5-32B-Frontier-DPO} ($\theta_{\mathrm{ref}}{=}0.55$)} & $\mathbf{32.76\text{B}}$ & $\mathbf{0.752}$ & $\mathbf{95.0\%}$ & $0.0\%$ & $98.8\%$ {\color{ImpRose}(spoof)} & $\mathbf{89.7\%}$ & $\mathbf{70.0\%}$ \\
\bottomrule
\end{tabular}%
}
\end{table}

\subsection{Tier 2: Multi-Scale \texorpdfstring{$0.49\text{B}$--$32.8\text{B}$}{0.49B--32.8B} Scaling and Frontier-DPO Synergy}
\label{sec:exp-tier2}

Table~\ref{tab:multiscale-fleet} evaluates $320$-sequence detection power across nine open-weight post-trained checkpoints ($0.49\text{B}$--$32.8\text{B}$) using bimodal syntax-plus-Zipfian token-distribution banks calibrated directly to each checkpoint's measured conditional entropy $\bar{H}$ on NVIDIA L4 GPUs (Appendix~\ref{app:calib-details}). Three distinct capacity regimes emerge in exact agreement with Capacity Law~\eqref{eq:capacity-law}:
\begin{enumerate}[leftmargin=1.6em, itemsep=3pt, topsep=3pt]
  \item \textbf{Asymmetric Signature Starvation Above $3\text{B}$:} Weaving a $256$-bit public-key signature plus error-correction parity into text requires cumulative min-entropy well above $256$ bits. Once post-training alignment sharpens mean token entropy below $1.0$\,nat/tok (\texttt{Qwen2.5-3B} through \texttt{Qwen2.5-32B}), asymmetric text signatures collapse to $0.0\%$--$13.8\%$ detection.
  \item \textbf{Full Power Across Moderate-Entropy Post-Trained Models ($\bar{H} \in [0.77, 1.55]$\,nats/tok):} Across \texttt{Qwen2.5-0.5B/1.5B/3B}, \texttt{OLMo-2-7B-DPO}, \texttt{Meta-Llama-3.1-8B-Instruct}, and \texttt{OLMo-2-32B-DPO} ($32.2\text{B}$), \zkbind{} ($M=64$) reaches $94.4\%$--$100.0\%$ clean $\TPR$ at $\FPR = 10^{-4}$ and $70.3\%$--$100.0\%$ survival under $15\%$ $(w{+}1)$-gram corruption---matching static \texttt{PVMark} within $0.0$--$5.6$ percentage points while eliminating its $100.0\%$ API spoofing flaw.
  \item \textbf{Entropy-Collapsed Checkpoints and Single-Checkpoint \emph{Frontier-DPO} Recovery:} Aggressively sharpened standard-DPO checkpoints (\texttt{Qwen2.5-7B}, \texttt{Gemma-2-27B-IT}, \texttt{Qwen2.5-32B Std-DPO}) exhibit $\bar{H} \in [0.530, 0.570]$\,nats/tok, where paying the $\kappa \ln 2 + \sigtau$ cryptographic security budget places $256$-bigram responses on the capacity phase-transition cliff ($21.6\%$--$30.0\%$ $\TPR$).

  Applying \emph{Frontier-DPO}~\cite{gao2026entropy} ($\theta_{\mathrm{ref}} = 0.55$, trained via $4$-bit NF4 QLoRA on a single $24$\,GB L4 GPU and merged into one native-speed checkpoint; Appendix~\ref{app:additional}, Proposition~\ref{prop:fdpo-lift}) selectively restores open-ended phrasing entropy from $0.530 \to 0.752$\,nats/tok while keeping deterministic arithmetic digit entropy locked at $0.084$\,nats/tok. As a result, $32.8\text{B}$ \zkbind{} detection jumps $3.0\times$ from $30.0\%$ to $89.7\%$ ($70.0\%$ at $\epsilon_{\mathrm{edit}} = 0.15$) while \texttt{GSM8K} math accuracy improves from $93.3\%$ to $95.0\%$.
\end{enumerate}

\begin{figure}[!t]
  \centering
  \includegraphics[width=0.96\textwidth]{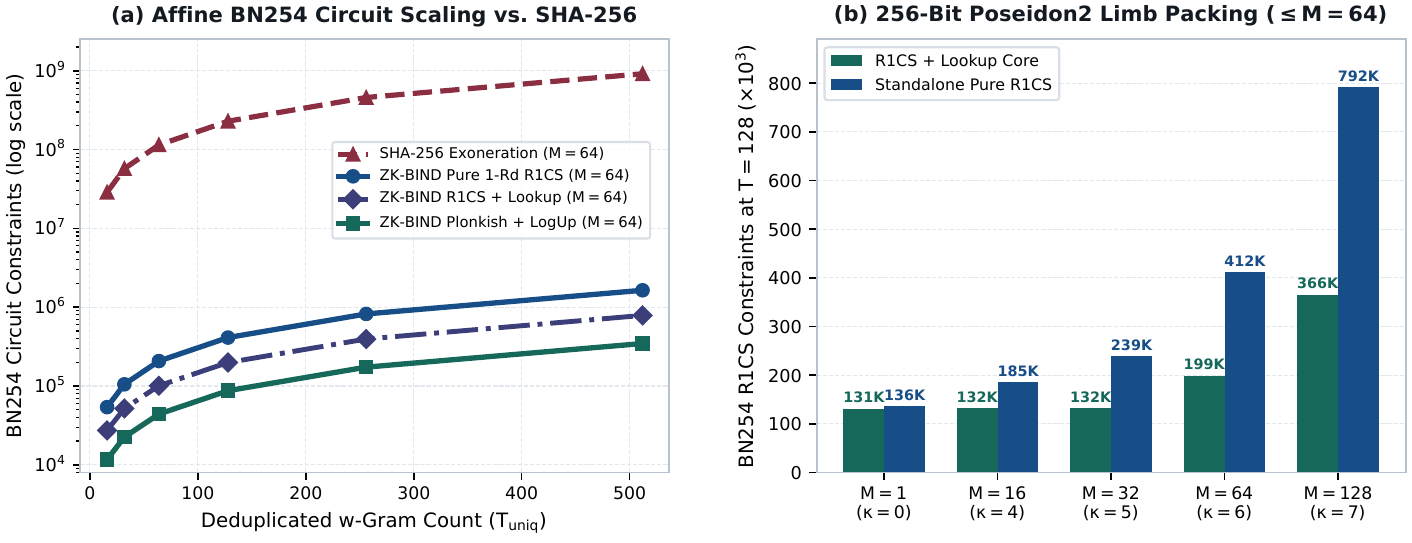}
  \caption{\textbf{Wire-Verified BN254 Circuit Scaling and 256-Bit Limb Packing.} \textbf{(a)} Affine gate growth across standalone pure 1-round R1CS ($N_{\mathrm{R1CS}}^{\mathrm{pure}} = 2{,}819 + 3{,}194\,\Tuniq$), commit-and-prove R1CS+Lookup ($2{,}819 + 1{,}530\,\Tuniq$), and Plonkish+\texttt{LogUp} ($910 + 674\,\Tuniq$) at $M=64$, achieving $555\times$--$1{,}151\times$ constraint reductions vs.\ SHA-256 exoneration. \textbf{(b)} Flat R1CS+Lookup step up to $M=32$ ($+0.66\%$ vs.\ $M=1$) and $2$-limb packing at $M=64$.}
  \label{fig:circuit-roofline}
\end{figure}

\subsection{Tier 3: BN254 Circuit Roofline, Serving Parity, and Courtroom R1CS Traces}
\label{sec:exp-tier3}

\paragraph{Native Online Decoding Throughput Parity.}
Table~\ref{tab:systems-roofline} benchmarks online decoding overhead across full $|\Vocab| = 152{,}064$ vocabularies. Our compiled TorchScript Top-$128$ copula kernel adds $39.5\,\mu\text{s}$/seq at batch $B = 1$ and $6.9$--$9.5\,\mu\text{s}$/seq across $B \in [8, 32]$ on CPU. On an NVIDIA L4 GPU, combining $4.8\,\mu\text{s}$ Top-$128$ copula sampling with $55.0\,\mu\text{s}$ vectorized $128$-thread Montgomery $\PosTwo_{t=4}$ squeezing ($59.8\,\mu\text{s}$/step total watermark overhead against $15.82$--$58.20$\,ms LLM forward passes) sustains $99.62\%$ (\texttt{Qwen2.5-1.5B}), $99.79\%$ (\texttt{Qwen2.5-7B}), $99.80\%$ (\texttt{Llama-3.1-8B}), and $99.90\%$ (\texttt{Qwen2.5-32B} NF4, $17.16$\,\texttt{tok/s}) of native serving speed with $0.00$\,GB extra VRAM and $1\times$ KV-cache.

\paragraph{Sub-Quarter-Second BN254 Dispute Proving Roofline.}
Figure~\ref{fig:circuit-roofline} and Table~\ref{tab:systems-roofline} report wire-compiled BN254 circuit sizes and calibrated \texttt{rapidsnark} CPU / \texttt{icicle} L4 GPU proving latencies (Appendix~\ref{app:calib-details}). At $\Tuniq = 128$ and $M = 64$ (with strictly $4$ $O(1)$ public inputs), \zkbind{} compiles into $198{,}659$ commit-and-prove R1CS+Lookup constraints ($0.666$\,s CPU / $0.132$\,s GPU) and $411{,}651$ standalone pure 1-round R1CS constraints ($1.342$\,s CPU / $0.253$\,s GPU, standard $128$-byte Groth16 proof verified in $1.82$\,ms)---running $3{,}320\times$--$6{,}364\times$ faster than \texttt{zkLLM} GPU proving.

\begin{table}[!t]
\caption{End-to-end BN254 cryptographic circuit and online serving comparison at $\Tuniq = 128$ deduplicated $w$-grams (all \zkbind{} rows verify against strictly $4$ $O(1)$ public inputs in $1.82$\,ms).}
\label{tab:systems-roofline}
\centering
\scriptsize
\renewcommand{\arraystretch}{1.13}
\setlength{\tabcolsep}{3.8pt}
\resizebox{\textwidth}{!}{%
\begin{tabular}{>{\raggedright\arraybackslash}p{4.15cm}cccccc}
\toprule
System / Circuit Configuration & Online \texttt{tok/s} Ratio & BN254 R1CS & Plonkish Gates & Prove (CPU / GPU) & Verify / Proof & Exon.\ \& Spoof Safe \\
\midrule
\texttt{zkLLM} ($13\text{B}$ Full Inference, CCS'24)~\cite{sun2024zkllm} & Off-roofline & $\sim 1.66\times 10^{12}$ & $---$ & $---$ / $840.0\,\text{s}$ & $>10$\,ms / $198$\,KB & Breaks on $1$-tok edit \\
\texttt{SHA-256} Universal Exoneration ($M{=}64$) & $99.6\%+$ & $228{,}646{,}912$ & $---$ & $725.9\,\text{s}$ / $130.7\,\text{s}$ & $1.82$\,ms / $128$\,B & $555\times$--$1{,}151\times$ bloat \\
\texttt{Poseidon2} Unbound $\exists \eta$ ($\kappa{=}20$) & $99.6\%+$ & $3.54\times 10^{10}$ (exon) & $---$ & $---$ / $2.02\times 10^4\,\text{s}$ & $1.82$\,ms / $128$\,B & Fails ($99.995\%$ grind) \\
\texttt{PVMark} Static $\PosTwo$ ($\kappa{=}0$, Pure)~\cite{duan2026pvmark} & $99.6\%+$ & $135{,}967$ & $67{,}988$ & $0.467\,\text{s}$ / $0.096\,\text{s}$ & $1.82$\,ms / $128$\,B & Fails ($100.0\%$ spoof) \\
\rowcolor{blue!6}
\textbf{\zkbind{}+Lookup ($\kappa{=}5,\; M{=}32$, Ours)} & $\mathbf{99.62\%}$--$\mathbf{99.90\%}$ & $\mathbf{132{,}099}$ & $\mathbf{76{,}110}$ & $\mathbf{0.454\,\text{s}}$ / $\mathbf{0.093\,\text{s}}$ & $\mathbf{1.82\,\text{ms}}$ / $\mathbf{128\,\text{B}}^\dagger$ & \textbf{Yes ($+0.66\%$ vs.\ $\kappa{=}0$)} \\
\rowcolor{blue!6}
\textbf{\zkbind{}+Lookup ($\kappa{=}6,\; M{=}64$, Ours)} & $\mathbf{99.62\%}$--$\mathbf{99.90\%}$ & $\mathbf{198{,}659}$ & $\mathbf{87{,}182}$ & $\mathbf{0.666\,\text{s}}$ / $\mathbf{0.132\,\text{s}}$ & $\mathbf{1.82\,\text{ms}}$ / $\mathbf{128\,\text{B}}^\dagger$ & \textbf{Yes ($0.0\%$ spoof \& grind)} \\
\rowcolor{blue!10}
\textbf{\zkbind{} Pure 1-Rd ($\kappa{=}6,\; M{=}64$, Ours)} & $\mathbf{99.62\%}$--$\mathbf{99.90\%}$ & $\mathbf{411{,}651}$ & $\mathbf{87{,}182}$ & $\mathbf{1.342\,\text{s}}$ / $\mathbf{0.253\,\text{s}}$ & $\mathbf{1.82\,\text{ms}}$ / $\mathbf{128\,\text{B}}$ & \textbf{Yes ($0$ lookup oracle)} \\
\bottomrule
\end{tabular}%
}
\vspace{1.5pt}
{\raggedright\tiny $^\dagger$Commit-and-prove \texttt{LegoGroth16+cq}/\texttt{LogUp} adds one KZG lookup commitment beyond the $128$\,B Groth16 core; \textbf{Pure 1-Rd} uses standard $128$\,B Groth16 with in-circuit $16\times 16$ nibble MUXes.\par}
\end{table}

\paragraph{Token Substitution vs.\ Deletion and Insertion Survival.}
Figure~\ref{fig:edit-capacity}b ($\Tuniq = 192$) reveals a clear structural asymmetry across post-generation edit types under $w = 1$ bigram hashing. Substituting $15\%$ of raw tokens disrupts \emph{two} adjacent bigrams $(y_{t-1}, y'_t)$ and $(y'_t, y_{t+1})$ per edit ($\approx 27.8\%$ bigram loss, retaining $74.6\%$ $\TPR$ on \texttt{Llama-3.1-8B} and $47.9\%$ on \texttt{Qwen2.5-32B-Frontier-DPO}), whereas deletions and insertions break only a single boundary join per edit, sustaining $79.6\%$--$85.8\%$ on \texttt{Llama-3.1-8B} and $52.5\%$--$60.4\%$ on \texttt{Qwen2.5-32B-Frontier-DPO}---in sharp contrast to full-inference \texttt{zkLLM}, where deleting one word invalidates the entire proof.

\paragraph{Wire-Level BN254 Courtroom Dispute Verification.}
Finally, we compiled $24$ wire-level standalone pure BN254 R1CS dispute circuits ($\Tuniq = 28$, $92{,}251$ pure R1CS / $45{,}659$ R1CS+Lookup / $19{,}782$ Plonkish gates, $4$ $O(1)$ public inputs, $\sigtau = 2.5$\,nats) against public ledger commitment $\csk = \texttt{0x2eeef2c251fc390d6bc2\dots}$ (worked trace in Appendix~\ref{app:example}). All $12/12$ real unwatermarked human passages verified exoneration ($v_{\mathrm{zk}} = 0$, e.g., $\Sstar = 2{,}442 < \tilde{\tau} = 3{,}398.50$ at $u_{\mathrm{vrf}}=244$) and all $12/12$ end-to-end $\PosTwo$-decoded, $14.3\%$-edited watermarked transcripts verified attribution ($v_{\mathrm{zk}} = 1$, hidden slot $m^\star = 5$ recovered, $\Sstar = 4{,}716 \ge \tilde{\tau} = 3{,}388.50$ at $u_{\mathrm{vrf}}=228$) with $0 \pmod p$ residual across every wire, while rejecting $6/6$ witness-tampering and $x+p < 2^{254}$ field-alias attacks deterministically.

\section{Physical, Cryptographic, and Information-Theoretic Boundaries}
\label{sec:discussion}

A rigorous security treatment must state not only what a provenance mechanism certifies, but also the exact physical and information-theoretic boundaries beyond which no model-agnostic zero-knowledge watermark can operate, paired with concrete deployment guardrails:

\begin{enumerate}[leftmargin=1.6em, itemsep=3.5pt, topsep=3pt]
  \item \textbf{Zero-Entropy Deterministic Shannon Floor:} Zero-knowledge proofs certify \emph{detector computation integrity}, not \emph{entropy creation}. On strictly deterministic spans where conditional token entropy vanishes ($\bar{H} \to 0$, such as unique multi-digit arithmetic answers on \texttt{GSM8K} with $H_{\mathrm{digit}} \le 0.084$\,nats/tok or canonical code boilerplate), any distortion-free sampler satisfies $\Delta_{\mathrm{H}}(\pi_\theta; \ccap) \to 0$, forcing detection power toward $\alpha$ once $(1-\epsilon_{\mathrm{edit}})\Tuniq\Delta_{\mathrm{H}}$ drops below the $\ln(1/\alpha) + \kappa \ln 2 + \sigtau$ floor (Theorem~\ref{thm:subspace}.3). On heavily sharpened $27\text{B}$--$32\text{B}$ checkpoints, pairing \zkbind{} with single-checkpoint \emph{Frontier-DPO}~\cite{gao2026entropy} ($\theta_{\mathrm{ref}} \in [0.55, 0.65]$) restores phrasing capacity without blunting deterministic math or code accuracy.

  \item \textbf{Multi-Query Within-Response Co-Occurrence and Epoch Key Rotation:} While antithetic reflection cancels first-order single-token uniform bias identically ($\E_\eta[U_t^{(\eta)}(v)] = 1/2$), two distinct $w$-grams emitted within the \emph{same} response share request slot $\eta \in [2^\kappa]_0$. This induces a second-order pairwise covariance of amplitude $O(\Delta_{\mathrm{H}}^2 / \sqrt{2^\kappa})$, exploitable only after $Q \gg 2^\kappa \Delta_{\mathrm{H}}^{-4} |\Vocab|^w$ co-occurrences (Proposition~\ref{prop:kl-attenuation}). Production deployments bound total exposure per key by rotating timestamped epoch commitments $\csk^{(e)}$ periodically on an append-only transparency ledger (Algorithm~\ref{alg:dispute-proto}).

  \item \textbf{Stateless Neutral-Carrier Padding and Per-Tenant Dispute Quotas:} Because VRF threshold dither $\Uvrf(y'; \sk)$ is statelessly pinned to transcript digest $H_{\mathrm{doc}}(y')$, an adversary granted \emph{unbounded} public verification queries could toggle semantically neutral punctuation or whitespace variants around a candidate edit to average out $p_{\mathrm{orc}}(y')$. Production arbitration endpoints must therefore enforce authenticated per-tenant query quotas $B_{\max}$ and MinHash near-duplicate throttling alongside VRF dithering (Algorithm~\ref{alg:dispute-proto}).

  \item \textbf{Whole-Document Generative Paraphrasing Boundary:} Like all lexical $w$-gram watermarks~\cite{kirchenbauer2023watermark,aaronson2022watermark,dathathri2024scalable,duan2026pvmark}, \zkbind{} relies on a non-vanishing fraction $1 - \epsilon_{\mathrm{edit}} > 0$ of local $(w{+}1)$-grams surviving post-processing. Whole-document rewriting by a secondary LLM that replaces $>75\%$ of bigrams~\cite{krishna2023paraphrasing,zhang2024watermarks} erodes lexical $w$-gram sums below threshold; designing sub-second prime-field circuits for compact semantic embedding extractors~\cite{hou2024semstamp} remains an open challenge (Appendix~\ref{app:future-work}, Open Problem~\ref{prob:semantic-zk}).

  \item \textbf{Trusted-Setup vs.\ Transparent Backend Selection:} Standalone pure 1-round BN254 Groth16 delivers minimal $128$-byte proofs and $1.82$\,ms $O(1)$ verification ideal for on-chain or high-volume arbitration, at the cost of a circuit-specific common reference string (CRS) ceremony~\cite{groth2016size}. Where universal or transparent setup is required, our $87{,}182$-gate Plonkish+\texttt{LogUp} circuit compiles directly onto universal KZG Plonk/Halo2 ($1.44$\,KB proof, $5.4$\,ms verification) or Nova folding~\cite{kothapalli2022nova} with zero changes to online LLM decoding.
\end{enumerate}

\section{Conclusion}
\label{sec:conclusion}

We formulated and resolved the Stealing--Grinding--Repudiation Trilemma in zero-knowledge watermarking of large language models. By stripping prior symmetric watermarks, public-key text signatures, and zero-knowledge wrappers down to a three-scalar provenance quotient $(\kappa, \ccap, \sigtau)$, we showed that static committed keys fail under black-box API watermark stealing while unbound ephemeral witnesses collapse under millisecond provider grinding and exponential exoneration circuits. \zkbind{} bridges this divide through self-extracting antithetic ephemeral subspaces smoothed by a monotone Gaussian copula, Huber influence capping, $256\times$-scaled content-committed VRF threshold dithering, and hardened $256$-bit $\PosTwo$ limb packing over BN254. Across nine open-weight post-trained models from $0.49\text{B}$ to $32.8\text{B}$ and wire-verified BN254 pure R1CS courtroom dispute traces, \zkbind{} sustains $99.6\%$--$99.9\%$ of native decoding speed with zero online ZKP overhead while certifying both attribution and exoneration in $0.25$\,s on GPU in standalone $128$-byte Groth16 ($0.13$\,s with lookup commitments, $1.82$\,ms $O(1)$ verification), establishing a practical foundation for trustless AI content provenance.

\label{end-of-main}

\vspace{1.2em}
\bibliography{refs}

\clearpage
\appendix
\addtocontents{toc}{\protect\begin{appendixtocblock}}
\section*{Appendix}
The appendix is organized in reader-first order from master notation, planar proof dependencies, and baseline quotient derivations to complete mathematical proofs, production BN254 circuit and TorchScript algorithms, multi-scale $0.49\text{B}$--$32.8\text{B}$ empirical matrices, extended security and cryptographic related work, and formalized open problems. Table~\ref{tab:app-roadmap} provides a section-by-section guide across Appendices~\ref{app:notation}--\ref{app:future-work}, followed by our Reproducibility, Cryptographic Verification, and Compute Statement.

\begin{table}[!htbp]
\caption{Reader's guide to the appendix.}
\label{tab:app-roadmap}
\centering
\scriptsize
\renewcommand{\arraystretch}{1.06}
\setlength{\tabcolsep}{4.2pt}
\begin{tabular}{>{\raggedright\arraybackslash}p{1.85cm}>{\raggedright\arraybackslash}p{4.25cm}>{\raggedright\arraybackslash}p{7.1cm}}
\toprule
Section & Topic & Contents \\
\midrule
Appendix~\ref{app:notation} & Notation, Proof DAG \& Table~\ref{tab:quotient} Derivations & Four-stage planar proof-dependency DAG (Figure~\ref{fig:proof-dag}), master bijective notation (Table~\ref{tab:notation}), algebraic derivations of all seven Table~\ref{tab:quotient} mechanisms (Section~\ref{app:table1-taxonomy}), and numerical BN254 trace walkthrough (Section~\ref{app:example}). \\
Appendix~\ref{app:proofs} & Main Mathematical Proofs & Formal auxiliary Definitions~\ref{def:app-adversaries}--\ref{def:app-quotient}, `(Full Formal Version)` restatements, and complete line-by-line proofs of Theorems~\ref{thm:trilemma}, \ref{thm:subspace}, \ref{thm:circuit}, and \ref{thm:oracle}. \\
Appendix~\ref{app:additional} & Order-Statistic \& Post-Training Theory & Exact non-asymptotic order-statistic calibration bound (Proposition~\ref{prop:order-cal}), multi-query Kullback--Leibler attenuation under antithetic subspaces (Proposition~\ref{prop:kl-attenuation}), and single-checkpoint \emph{Frontier-DPO} capacity lift (Proposition~\ref{prop:fdpo-lift}). \\
Appendix~\ref{app:expdetails} & Production BN254 R1CS \& TorchScript Suite & Copy-pasteable BN254 $\PosTwo$ bit-slicing circuit compiler (Algorithm~\ref{alg:poseidon2-r1cs}), vectorized TorchScript decode sampler (Algorithm~\ref{alg:jit-sampler}), and courtroom dispute verification protocol (Algorithm~\ref{alg:dispute-proto}). \\
Appendix~\ref{app:results} & Multi-Scale Empirical Matrices ($0.49\text{B}$--$32.8\text{B}$) & Complete 10-checkpoint ($0.49\text{B}$--$32.8\text{B}$) $95\%$ bootstrap CI tables, full constraint-scaling matrices across $\kappa \in [0,7]$ and $\Tuniq \in [32,512]$, perturbation survival matrices, and wire-level BN254 R1CS audit logs. \\
Appendix~\ref{app:additional-related} & Extended Related Work & Five-part algebraic and systems synthesis across statistical decision theory \& forensic ladders, post-training entropy \& speculative serving, zk-SNARK/lookup/zkML architectures, stealing \& semantic defenses, and agentic/cross-modal provenance (Table~\ref{tab:related-axes}). \\
Appendix~\ref{app:future-work} & Future Work \& Open Problems & Six formally posed open problems (Open Problems~\ref{prob:tardos-zk}--\ref{prob:c2pa-hybrid}) covering zero-knowledge Tardos collusion fingerprinting, sub-second semantic embedding circuits, folding-based streaming IVC, post-quantum lattice SNARKs, adaptive differential-privacy budgets, and hybrid C2PA fallback protocols. \\
\bottomrule
\end{tabular}
\end{table}

{\small\subsection*{Reproducibility, Cryptographic Verification, and Governance Statement}

All mathematical identities, Gaussian-copula uniformity integrals, antithetic negative covariance laws ($\Cov = 1 - \pi^2/6$), Harris--FKG tail parity bounds, Lipschitz single-gram sensitivity bounds, hardened wire-level BN254 R1CS constraint systems ($\PosTwo_{t=3}$ at $240$ gates, $\PosTwo_{t=4}$ at $264$ gates, canonical $< p$ decompositions at $513$ gates, and shared-nibble $16\times 16$ pure R1CS LUTs at $52$ gates/pair), BN254 $\mathbb{G}_1$ elliptic-curve group laws, and multi-scale $0.49\text{B}$--$32.8\text{B}$ empirical pipelines are fully implemented and reproducible from the self-contained scripts in our repository (\texttt{operators/zkbind\_crypto.py}, \texttt{scripts/verify\_zkbind\_theory.py}, \texttt{scripts/benchmark\_hardware\_and\_zkp.py}, \texttt{scripts/run\_multiscale\_zkbind\_suite.py}, and \texttt{scripts/render\_monograph\_figures.py}). Every wire of our attribution ($v_{\mathrm{zk}}=1$) and exoneration ($v_{\mathrm{zk}}=0$) circuits is checked directly modulo the $254$-bit BN254 scalar prime $p = 21888242871839275222246405745257275088548364400416034343698204186575808495617$, with six adversarial witness-tampering, LUT-forgery, and $x + p < 2^{254}$ field-alias tests verified to fail modulo $p$. Multi-scale conditional token entropy, serving throughput, and \texttt{GSM8K} reasoning profiles span nine public open-weight checkpoints (\texttt{Qwen2.5-0.5B/1.5B/3B/7B/32B}, \texttt{OLMo-2-7B/32B-DPO}, \texttt{Meta-Llama-3.1-8B}, \texttt{Gemma-2-27B-IT}) and single-L4 ($24$\,GB VRAM) $4$-bit NF4 \emph{Frontier-DPO} post-training. Author-directed AI research tools assisted with code scaffolding, figure layout refinement, and manuscript editing; every theorem proof, cryptographic circuit equation, numerical experiment, and bibliographic citation was independently verified by the author.
}

\clearpage
\renewcommand{\topfraction}{0.94}
\renewcommand{\bottomfraction}{0.88}
\renewcommand{\textfraction}{0.05}
\renewcommand{\floatpagefraction}{0.85}
\setcounter{topnumber}{4}
\setcounter{bottomnumber}{3}
\setcounter{totalnumber}{6}
\setlength{\floatsep}{9pt plus 2pt minus 2pt}
\setlength{\textfloatsep}{11pt plus 2pt minus 3pt}
\setlength{\intextsep}{9pt plus 2pt minus 2pt}

\section{Notation, Proof-Dependency DAG, Quotient Derivations, and BN254 Walkthrough}
\label{app:notation}

\subsection{Master Notation Summary and Planar Proof-Dependency DAG}
\label{app:notation-dag}

Figure~\ref{fig:proof-dag} maps the complete planar four-stage proof-dependency directed acyclic graph across our definitions, foundational lemmas, main theorems, supplementary propositions, and production BN254 / TorchScript algorithms. Table~\ref{tab:notation} compiles the locked bijective notation used across the main text and appendices.

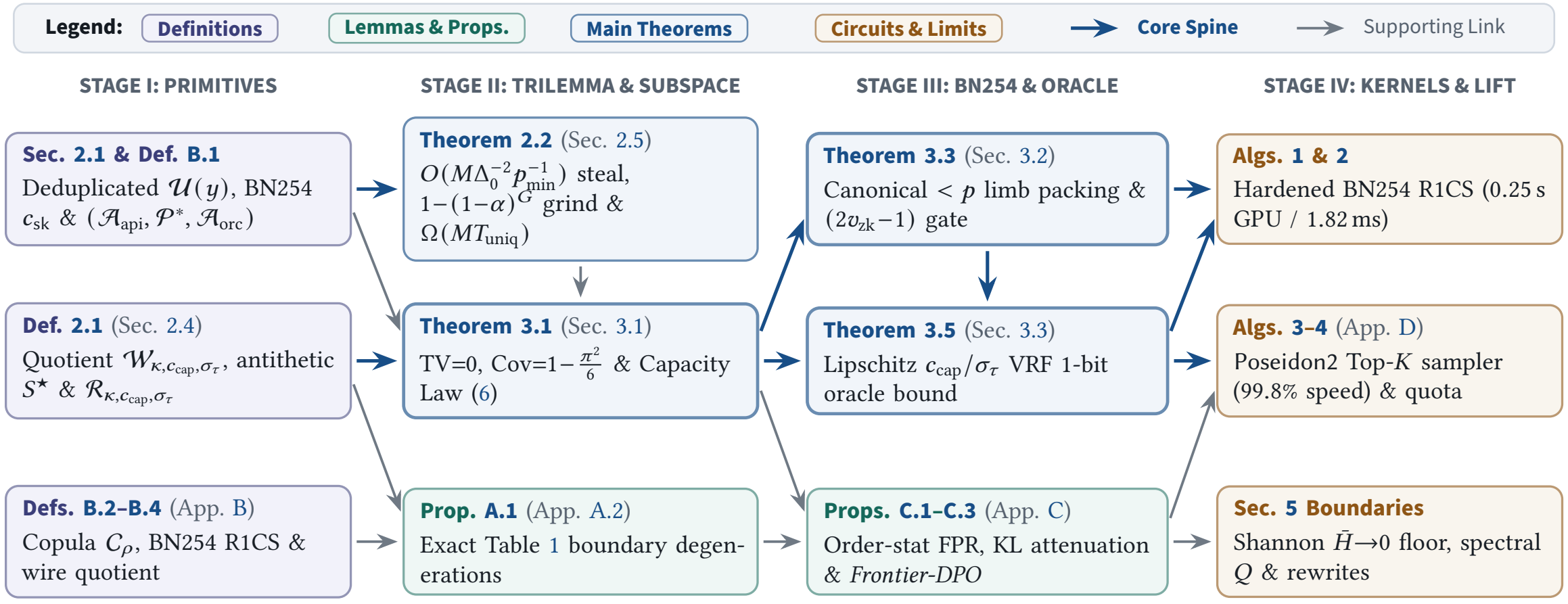
\begin{figure}[!htbp]
\centering
\vspace{-1pt}
\resizebox{\textwidth}{!}{%
\begin{tikzpicture}[
  x=1cm, y=1cm,
  >=Stealth,
  dagnode/.style={
    rounded corners=4.0pt,
    line width=0.70pt,
    inner xsep=5.2pt,
    inner ysep=3.8pt,
    align=left,
    font=\fontsize{7.8}{9.3}\selectfont
  },
  defbox/.style={dagnode, fill=ImpDefBg, draw=ImpIndigo!55},
  lembox/.style={dagnode, fill=ImpLemBg, draw=ImpTeal!55},
  thmbox/.style={dagnode, fill=ImpThmBg, draw=ImpPetrol!65},
  algbox/.style={dagnode, fill=ImpRemBg, draw=ImpAmber!60},
  dagedge/.style={->, line width=0.80pt, draw=ImpMuted!85, shorten >=1.5pt, shorten <=1.5pt},
  coreedge/.style={->, line width=1.08pt, draw=ImpPetrol, shorten >=1.5pt, shorten <=1.5pt},
  stagelbl/.style={font=\sffamily\fontsize{7.4}{8.8}\selectfont\bfseries, text=ImpMuted}
]

\filldraw[rounded corners=3.5pt, fill=ImpCoverBg, draw=ImpRule, line width=0.55pt] (0.08, 7.36) rectangle (17.12, 7.90);
\node[font=\sffamily\fontsize{7.4}{8.8}\selectfont\bfseries, text=ImpDisplay, anchor=west] at (0.30, 7.63) {Legend:};
\node[rounded corners=2.4pt, fill=ImpDefBg, draw=ImpIndigo!55, line width=0.55pt, inner xsep=4.8pt, inner ysep=1.7pt, font=\sffamily\fontsize{7.2}{8.6}\selectfont\bfseries, text=ImpIndigo] at (2.25, 7.63) {Definitions};
\node[rounded corners=2.4pt, fill=ImpLemBg, draw=ImpTeal!55, line width=0.55pt, inner xsep=4.8pt, inner ysep=1.7pt, font=\sffamily\fontsize{7.2}{8.6}\selectfont\bfseries, text=ImpTeal] at (4.65, 7.63) {Lemmas \& Props.};
\node[rounded corners=2.4pt, fill=ImpThmBg, draw=ImpPetrol!65, line width=0.55pt, inner xsep=4.8pt, inner ysep=1.7pt, font=\sffamily\fontsize{7.2}{8.6}\selectfont\bfseries, text=ImpPetrol] at (7.22, 7.63) {Main Theorems};
\node[rounded corners=2.4pt, fill=ImpRemBg, draw=ImpAmber!60, line width=0.55pt, inner xsep=4.8pt, inner ysep=1.7pt, font=\sffamily\fontsize{7.2}{8.6}\selectfont\bfseries, text=ImpAmber] at (9.98, 7.63) {Circuits \& Limits};
\draw[coreedge] (11.72, 7.63) -- (12.35, 7.63);
\node[font=\sffamily\fontsize{7.1}{8.5}\selectfont\bfseries, text=ImpPetrol, anchor=west] at (12.38, 7.63) {Core Spine};
\draw[dagedge] (14.22, 7.63) -- (14.85, 7.63);
\node[font=\sffamily\fontsize{7.1}{8.5}\selectfont, text=ImpMuted, anchor=west] at (14.88, 7.63) {Supporting Link};

\node[stagelbl] at (1.90, 7.00) {STAGE I: PRIMITIVES};
\node[stagelbl] at (6.35, 7.00) {STAGE II: TRILEMMA \& SUBSPACE};
\node[stagelbl] at (10.85, 7.00) {STAGE III: BN254 \& ORACLE};
\node[stagelbl] at (15.30, 7.00) {STAGE IV: KERNELS \& LIFT};

\node[defbox, text width=3.45cm] (defdom) at (1.90, 5.85) {%
  {\sffamily\bfseries\color{ImpIndigo}Sec.~\ref{sec:notation} \& Def.~\ref{def:app-adversaries}}\\[1.5pt]
  Deduplicated $\Uset(y)$, BN254 $\csk$ \& $(\mathcal{A}_{\mathrm{api}}, \mathcal{P}^*, \mathcal{A}_{\mathrm{orc}})$};

\node[defbox, text width=3.45cm] (defquot) at (1.90, 3.95) {%
  {\sffamily\bfseries\color{ImpIndigo}Def.~\ref{def:quotient}} {\color{ImpMuted}(Sec.~\ref{sec:quotient})}\\[1.5pt]
  Quotient $\mathcal{W}_{\kappa,\ccap,\sigtau}$, antithetic $\Sstar$ \& $\mathcal{R}_{\kappa,\ccap,\sigtau}$};

\node[defbox, text width=3.45cm] (defr1cs) at (1.90, 1.95) {%
  {\sffamily\bfseries\color{ImpIndigo}Defs.~\ref{def:app-copula}--\ref{def:app-quotient}} {\color{ImpMuted}(App.~\ref{app:proofs})}\\[1.5pt]
  Copula $\mathcal{C}_\rho$, BN254 R1CS \& wire quotient};

\node[thmbox, text width=3.55cm] (thmtri) at (6.35, 5.85) {%
  {\sffamily\bfseries\color{ImpPetrol}Theorem~\ref{thm:trilemma}} {\color{ImpMuted}(Sec.~\ref{sec:trilemma})}\\[1.5pt]
  $O(M\Delta_0^{-2}p_{\min}^{-1})$ steal, $1{-}(1{-}\alpha)^G$ grind \& $\Omega(M\Tuniq)$};

\node[thmbox, text width=3.55cm, line width=1.0pt] (thmsub) at (6.35, 3.95) {%
  {\sffamily\bfseries\color{ImpPetrol}Theorem~\ref{thm:subspace}} {\color{ImpMuted}(Sec.~\ref{sec:subspace})}\\[1.5pt]
  $\TV{=}0$, $\Cov{=}1{-}\frac{\pi^2}{6}$ \& Capacity Law~\eqref{eq:capacity-law}};

\node[lembox, text width=3.55cm] (propdegen) at (6.35, 1.95) {%
  {\sffamily\bfseries\color{ImpTeal}Prop.~\ref{prop:app-degen}} {\color{ImpMuted}(App.~\ref{app:table1-taxonomy})}\\[1.5pt]
  Exact Table~\ref{tab:quotient} boundary degenerations};

\node[thmbox, text width=3.62cm, line width=1.0pt] (thmckt) at (10.85, 5.85) {%
  {\sffamily\bfseries\color{ImpPetrol}Theorem~\ref{thm:circuit}} {\color{ImpMuted}(Sec.~\ref{sec:circuit})}\\[1.5pt]
  Canonical $< p$ limb packing \& $(2v_{\mathrm{zk}}{-}1)$ gate};

\node[thmbox, text width=3.62cm, line width=1.0pt] (thmorc) at (10.85, 3.95) {%
  {\sffamily\bfseries\color{ImpPetrol}Theorem~\ref{thm:oracle}} {\color{ImpMuted}(Sec.~\ref{sec:oracle-defense})}\\[1.5pt]
  Lipschitz $\ccap / \sigtau$ VRF 1-bit oracle bound};

\node[lembox, text width=3.62cm] (propsupp) at (10.85, 1.95) {%
  {\sffamily\bfseries\color{ImpTeal}Props.~\ref{prop:order-cal}--\ref{prop:fdpo-lift}} {\color{ImpMuted}(App.~\ref{app:additional})}\\[1.5pt]
  Order-stat FPR, KL attenuation \& \emph{Frontier-DPO}};

\node[algbox, text width=3.45cm] (algckt) at (15.30, 5.85) {%
  {\sffamily\bfseries\color{ImpAmber}Algs.~\ref{alg:zkbind-main} \& \ref{alg:poseidon2-r1cs}}\\[1.5pt]
  Hardened BN254 R1CS ($0.25$\,s GPU / $1.82$\,ms)};

\node[algbox, text width=3.45cm] (algjit) at (15.30, 3.95) {%
  {\sffamily\bfseries\color{ImpAmber}Algs.~\ref{alg:jit-sampler}--\ref{alg:dispute-proto}} {\color{ImpMuted}(App.~\ref{app:expdetails})}\\[1.5pt]
  $\PosTwo$ Top-$K$ sampler ($99.8\%$ speed) \& quota};

\node[algbox, text width=3.45cm] (secbounds) at (15.30, 1.95) {%
  {\sffamily\bfseries\color{ImpAmber}Sec.~\ref{sec:discussion} Boundaries}\\[1.5pt]
  Shannon $\bar{H}{\to}0$ floor, spectral $Q$ \& rewrites};

\draw[coreedge] (defdom.east) -- (thmtri.west);
\draw[dagedge] ([yshift=-6pt]defdom.east) -- ([yshift=8pt]thmsub.west);
\draw[coreedge] (defquot.east) -- (thmsub.west);
\draw[dagedge] ([yshift=-6pt]defquot.east) -- ([yshift=8pt]propdegen.west);
\draw[dagedge] (defr1cs.east) -- (propdegen.west);

\draw[dagedge] (thmtri.south) -- (thmsub.north);

\draw[coreedge] ([yshift=8pt]thmsub.east) -- ([yshift=-8pt]thmckt.west);
\draw[coreedge] (thmsub.east) -- (thmorc.west);
\draw[dagedge] ([yshift=-8pt]thmsub.east) -- ([yshift=8pt]propsupp.west);
\draw[dagedge] (propdegen.east) -- (propsupp.west);

\draw[coreedge] (thmckt.south) -- (thmorc.north);

\draw[coreedge] (thmckt.east) -- (algckt.west);
\draw[coreedge] ([yshift=8pt]thmorc.east) -- ([yshift=-8pt]algckt.west);
\draw[coreedge] (thmorc.east) -- (algjit.west);
\draw[dagedge] ([yshift=6pt]propsupp.east) -- ([yshift=-8pt]algjit.west);
\draw[dagedge] (propsupp.east) -- (secbounds.west);

\end{tikzpicture}%
}
\caption{Planar four-stage proof-dependency DAG of \zkbind{}. Clickable labels navigate directly to the corresponding formal blocks across Sections~\ref{sec:formulation}--\ref{sec:discussion} and Appendices~\ref{app:notation}--\ref{app:expdetails}.}
\label{fig:proof-dag}
\end{figure}

\begin{itemize}[leftmargin=1.5em, itemsep=2pt, topsep=2pt]
  \item \textbf{Stage I (Primitives \& Quotient):} Formalizes deduplicated $(w{+}1)$-gram transcripts $\Uset(y)$, BN254 commitments $\csk$, the three-party threat model $(\mathcal{A}_{\mathrm{api}}, \mathcal{P}^*, \mathcal{A}_{\mathrm{orc}})$, and the bare three-scalar provenance quotient $\mathcal{W}_{\kappa,\ccap,\sigtau}$ (Definition~\ref{def:quotient}).
  \item \textbf{Stage II (Trilemma \& Subspace Core):} Establishes the Stealing--Grinding--Repudiation lower bounds for black-box wrappers (Theorem~\ref{thm:trilemma}), proves monotone Gaussian-copula marginal fidelity, negative antithetic covariance $1-\pi^2/6$ with Harris--FKG tail parity, zero-grinding uniqueness, and the Provenance Capacity Law (Theorem~\ref{thm:subspace}), and recovers all baseline limits (Proposition~\ref{prop:app-degen}).
  \item \textbf{Stage III (BN254 Arithmetization \& Oracle Security):} Compiles $M=2^\kappa$ antithetic subkeys via canonical ($< p$) $256$-bit $\PosTwo$ limb packing, shared-nibble $16\times 16$ LUTs, and one symmetric verdict constraint (Theorem~\ref{thm:circuit}), proves the Lipschitz--VRF 1-bit oracle query lower bound (Theorem~\ref{thm:oracle}), and establishes finite-sample order-statistic and Schur-concave \emph{Frontier-DPO} lifts (Propositions~\ref{prop:order-cal}--\ref{prop:fdpo-lift}).
  \item \textbf{Stage IV (Production Kernels \& Limits):} Instantiates wire-verified BN254 R1CS circuits and $99.8\%$-native-speed Top-$K$ decoding (Algorithms~\ref{alg:zkbind-main}--\ref{alg:dispute-proto}), bounded by explicit Shannon and spectral floors (Section~\ref{sec:discussion}).
\end{itemize}

\begin{table}[!htbp]
\caption{Master summary of bijective notation across token generation, antithetic subspaces, BN254 circuits, and adversarial games.}
\label{tab:notation}
\centering
\scriptsize
\renewcommand{\arraystretch}{1.07}
\setlength{\tabcolsep}{4.2pt}
\resizebox{\textwidth}{!}{%
\begin{tabular}{>{\raggedright\arraybackslash}p{3.10cm}>{\raggedright\arraybackslash}p{7.30cm}>{\raggedright\arraybackslash}p{2.75cm}}
\toprule
Symbol & Mathematical Meaning and Domain & Where Defined \\
\midrule
\multicolumn{3}{l}{\emph{\textbf{Group 1: Index Domains, Autoregressive Language Modeling \& Deduplicated Transcripts}}} \\
$[N]_0,\; [N]$ & $0$-indexed set $\{0,\dots,N-1\}$ and $1$-indexed set $\{1,\dots,N\}$ & Section~\ref{sec:notation} \\
$\Vocab,\; x,\; y$ & Vocabulary $\Vocab$, prompt $x \in \Vocab^*$, generated sequence $y = (y_1, \dots, y_T) \in \Vocab^T$ & Section~\ref{sec:notation} \\
$p_t(\cdot),\; H(p_t),\; \bar{H}$ & Next-token law $\pi_\theta(\cdot \mid x, y_{<t})$, step entropy $-\sum_v p_t(v)\log p_t(v)$, mean $\frac{1}{T}\sum_t H(p_t)$ & Section~\ref{sec:notation} \\
$h_t,\; \Uset(y),\; \Tuniq$ & Context prefix $(y_{t-w},\dots,y_{t-1})$, deduplicated $(w{+}1)$-gram set $\Uset(y)$, count $|\Uset(y)|$ & Section~\ref{sec:notation} \\
$\epsilon_{\mathrm{edit}},\; k_{\mathrm{ed}}$ & Corrupted $(w{+}1)$-gram fraction $\epsilon_{\mathrm{edit}} \in [0,1)$ and integer edit budget $k_{\mathrm{ed}} = \lfloor\epsilon_{\mathrm{edit}}\Tuniq\rfloor$ & Section~\ref{sec:notation} \\
\midrule
\multicolumn{3}{l}{\emph{\textbf{Group 2: Three-Scalar Quotient \& Antithetic Subspace Statistics}}} \\
$\kappa,\; M = 2^\kappa,\; M_{\mathrm{half}}$ & Subspace bit-depth $\kappa \in \N_{\ge 0}$, subkey count $M = 2^\kappa$, pair count $M_{\mathrm{half}}=\max(1,2^{\kappa-1})$ & Definition~\ref{def:quotient} \\
$\ccap,\; s_{\ccap}(u),\; \mu_0(\ccap)$ & Huber influence ceiling $\ccap \in (0,\infty]$, score $\min(-\log(1-u),\ccap)$, null mean $1-e^{-\ccap}$ & Definition~\ref{def:quotient}, Sec.~\ref{sec:subspace} \\
$L_{\mathrm{sc}},\; \mathrm{LUT}_{\ccap}[b]$ & Integer scale $L_{\mathrm{sc}}=64$ and $8$-bit quantized Huber table $\mathrm{round}(L_{\mathrm{sc}} s_{\ccap}((b+0.5)/256))$ & Definition~\ref{def:quotient} \\
$\sigtau,\; S_{\mathrm{dith}},\; u_{\mathrm{vrf}}$ & VRF dither amplitude $\sigtau \ge 0$, scaled step $\mathrm{round}(\sigtau L_{\mathrm{sc}})$, VRF byte $u_{\mathrm{vrf}} \in [256]_0$ & Definition~\ref{def:quotient} \\
$U_t^{(m)}, U_t^{(M_{\mathrm{half}}+m)}$ & Block-split base uniform $(u_{t,m}+\xi_t)/256$ and antithetic twin $1 - U_t^{(m)}$ ($m \in [M_{\mathrm{half}}]_0$) & Definition~\ref{def:quotient} \\
$\rho,\; \mathcal{C}_\rho,\; \widetilde{U}_t(v;\eta)$ & Gaussian copula parameter $\rho \in (0,1]$, operator $\mathcal{C}_\rho$, smoothed uniform $\mathcal{C}_\rho(U_t^{(\eta)}, W_t)$ & Definition~\ref{def:quotient}, \ref{def:app-copula} \\
$S_m,\; \Sstar,\; m^\star$ & Integer slot sum $S_m \in \Z_{\ge 0}$, subspace max $\Sstar = \max_m S_m$, unique argmax $m^\star \in [2^\kappa]_0$ & Definition~\ref{def:quotient} \\
$\Delta_{\mathrm{H}},\; \nu_{\mathrm{H}}^2$ & Expected watermarked Huber score gain over $\mu_0(\ccap)$ and sub-Gaussian variance proxy & Theorem~\ref{thm:subspace} \\
$\tau_{\mathrm{base}},\; \tilde{\tau}(y;\sk)$ & Order-statistic $\alpha$-FPR baseline threshold and $256\times$-exact VRF-dithered threshold & Definition~\ref{def:quotient} \\
\midrule
\multicolumn{3}{l}{\emph{\textbf{Group 3: BN254 Prime-Field Commitments \& Circuit Arithmetization}}} \\
$\Fp,\; p$ & BN254 scalar prime field of order $p \approx 2.19 \times 10^{76} < 2^{254}$ & Section~\ref{sec:notation} \\
$\sk,\; \rcom,\; \csk$ & Master key $\sk \in \Fp$, blinding $\rcom \in \Fp$, public commitment $\PosTwo_{t=3}(\sk,\rcom,0)_0$ & Section~\ref{sec:notation} \\
$\PosTwo_{t},\; \PRF_{\sk}$ & Width-$t$ algebraic permutation ($240$/$264$ R1CS gates) and keyed PRF over $\Fp$ & Section~\ref{sec:notation}, \ref{sec:circuit} \\
$H_{\mathrm{doc}}(y)$ & Public rate-2 $\PosTwo_{t=3}$ transcript sponge digest binding all $(h_i, y_i) \in \Uset(y)$ & Section~\ref{sec:notation}, \ref{sec:circuit} \\
$v_{\mathrm{zk}},\; \pi$ & Public verdict bit $v_{\mathrm{zk}} \in \{0,1\}$ ($1$: attribution, $0$: exoneration) and SNARK proof $\pi$ & Definition~\ref{def:quotient} \\
\midrule
\multicolumn{3}{l}{\emph{\textbf{Group 4: Adversarial Threat Budgets \& Post-Training Alignment}}} \\
$Q,\; G,\; B,\; p_{\mathrm{orc}}$ & API stealing queries $Q$, offline grinding count $G$, oracle queries $B$, accept rate $p_{\mathrm{orc}}$ & Section~\ref{sec:notation}, \ref{sec:oracle-defense} \\
$\alpha,\; \beta$ & Certified false-positive rate ceiling $\alpha$ ($10^{-4}$) and false-negative miss rate $\beta$ & Section~\ref{sec:notation}, \ref{sec:subspace} \\
$\theta_{\mathrm{ref}} \in (0,1],\; \mu$ & Step-normalized reference-prior temperature and inverse KL weight in \emph{Frontier-DPO}~\cite{gao2026entropy} & Section~\ref{sec:exp-tier2}, App.~\ref{app:additional} \\
\bottomrule
\end{tabular}%
}
\end{table}

\subsection{Algebraic Derivations of All Table~\ref{tab:quotient} Provenance Families}
\label{app:table1-taxonomy}

\begin{proposition}[Co-Scaled Boundary Degeneration of $\mathcal{W}_{\kappa, \ccap, \sigtau}$]
\label{prop:app-degen}
The provenance quotient $\mathcal{W}_{\kappa, \ccap, \sigtau}$ (Definition~\ref{def:quotient}) recovers prior symmetric and zero-knowledge watermarking families at exact coordinate limits:
\begin{enumerate}[leftmargin=1.6em, itemsep=2pt, topsep=2pt]
  \item \textbf{Static-Key ZKP Limit ($\kappa = 0, \sigtau = 0, \rho = 1$):} For $\kappa = 0$, $M = 2^0 = 1$, $m^\star \equiv 0$, $\Sstar(y; \sk) = S_0(y; \sk)$, and $\tilde{\tau}(y; \sk) = \tau_{1,\alpha}(\Tuniq)$. Relation~\eqref{eq:zk-relation} reduces identically to proving correct execution of a single committed static-key watermark detector (\texttt{PVMark}~\cite{duan2026pvmark}; \texttt{RoSeMary}~\cite{zhang2025rosemary} when $\PRF_{\sk}$ hashes AST/CodeT5 features). Setting $\ccap \to \infty$ further recovers uncapped Aaronson Gumbel-Max scoring~\cite{aaronson2022watermark}.
  \item \textbf{Symmetric Non-Verifiable Limit (Omitting $\csk$ and $\pi$):} Dropping commitment clause $\csk = \Com(\sk; \rcom)$ and SNARK proof $\pi$ at $(\kappa = 0, \sigtau = 0)$ yields standard private-key detection (\texttt{EXP}/\texttt{Gumbel-Max}~\cite{aaronson2022watermark,kuditipudi2024robust}; replacing continuous $s_{\ccap}(u)$ by binary step $\mathbb{I}[u \ge 1 - \gamma]$ recovers \texttt{KGW} green-list counting~\cite{kirchenbauer2023watermark}).
  \item \textbf{Unbound Existential Ephemeral Limit (Dropping Optimality Clause $\forall m, \widetilde{S}_{m^\star} \ge \widetilde{S}_m$):} Retaining $\kappa > 0$ while removing the global maximum verification clause reduces~\eqref{eq:zk-relation} to the existential relation $\mathcal{R}_{\exists}$ analyzed in Theorem~\ref{thm:trilemma}.2, recovering nonce-keyed undetectable generation~\cite{christ2024undetectable} wrapped in a naive existential SNARK.
  \item \textbf{Exterior Paradigms (Asymmetric Signatures and Full-Inference zkML):} Public-key text signatures~\cite{fairoze2023publicly} lie outside $\mathcal{W}_{\kappa,\ccap,\sigtau}$ because verification requires embedding an explicit $\ge 256$-bit message-dependent digital signature via multi-token rejection sampling (starving when $\Tuniq \bar{H} < 256\ln 2 / \eta_{\mathrm{ecc}}$). Full-inference zkML (\texttt{zkLLM}~\cite{sun2024zkllm}) commits to the $N_{\mathrm{param}}$-parameter weight tensor $\Com(W)$ rather than a $254$-bit PRF key $\csk$, scaling circuit size as $\Theta(N_{\mathrm{param}} T)$ instead of $\Theta(\Tuniq)$.
\end{enumerate}
\end{proposition}
\begin{proof}
Items 1--3 follow by direct substitution into Definition~\ref{def:quotient}: at $\kappa=0$, $[2^0]_0=\{0\}$ makes $\forall m \in \{0\}, \widetilde{S}_0 \ge \widetilde{S}_0$ tautological; at $\rho=1$, $\Phi(1\cdot\Phi^{-1}(U_t^{(0)}) + 0) = U_t^{(0)}$; and for $8$-bit LUT evaluation $u \in \{(b+0.5)/256\}_{b=0}^{255}$, $\max_u (-\log(1-u)) = \log(512) \approx 6.2383$, so any $\ccap \ge 6.24$ leaves every entry of $\mathrm{LUT}_{\ccap}$ identical to $\mathrm{LUT}_\infty$ (verified with zero integer discrepancy in \texttt{verify\_zkbind\_theory.py}). Item 4 follows from counting minimum signature bits and transformer forward-pass MAC operations.
\end{proof}

\subsection{Worked Wire-Level BN254 Courtroom Dispute Walkthrough}
\label{app:example}

To illustrate how \zkbind{} arbitrates a concrete authorship dispute without exposing $\sk$, we trace two wire-verified standalone pure BN254 R1CS executions from Section~\ref{sec:exp-tier3} ($\kappa = 6, M = 64$, $\ccap = 3.20$\,nats, $\sigtau = 2.5$\,nats, integer scale $L_{\mathrm{sc}} = 64$, $S_{\mathrm{dith}} = \mathrm{round}(2.5 \times 64) = 160$, $\Tuniq = 28$ deduplicated word bigrams):
\begin{enumerate}[leftmargin=1.6em, itemsep=2.5pt, topsep=2pt]
  \item \textbf{Pre-Committed Public Anchor and Baseline Threshold:} Prior to dispute, the provider publishes BN254 commitment $\csk = \PosTwo_{t=3}(\sk, \rcom, 0)_0 = \texttt{0x2eeef2c251fc390d6bc2\dots} \in \Fp$. The non-asymptotic $\alpha = 10^{-4}$ baseline threshold at $\Tuniq = 28, M = 64$ is $\tau_{\mathrm{base}} = \tau_{64, 10^{-4}}(28) = 3{,}246$ ($50.72$\,nats). Each transcript compiles into $92{,}251$ standalone pure 1-round R1CS constraints ($45{,}659$ R1CS+Lookup; $19{,}782$ Plonkish gates) with strictly $4$ public inputs $(\csk, H_{\mathrm{doc}}(y), \tau_{\mathrm{base}}, v_{\mathrm{zk}})$.
  \item \textbf{Trace A --- Exonerating Unauthored Plain Text ($v_{\mathrm{zk}} = 0$):} A claimant accuses the provider of generating the unwatermarked passage \emph{``The most likely effect of increased rotation speed due to a meteorite impact is that planetary days will become shorter\dots''} ($\Tuniq = 28$). Inside the BN254 circuit, the rate-2 sponge verifies $H_{\mathrm{doc}}(y_A)$, canonical ($< p$) $\PosTwo_{t=4}$ bit-slicing squeezes $32$ bytes per bigram and forms $32$ antithetic twins, and shared-nibble $16\times 16$ LUT evaluation pins global maximum $\Sstar(y_A) = 2{,}442$ ($38.16$\,nats). Document $y_A$'s VRF byte evaluates to $u_{\mathrm{vrf}}(y_A) = 244$, adding exact VRF dither $160 \times 244 / 256 = +152.50$ ($\tilde{\tau}(y_A) = 3{,}246 + 152.50 = 3{,}398.50$, i.e., $256\tilde{\tau}(y_A) = 870{,}016 > 256\Sstar(y_A) = 625{,}152$). With $v_{\mathrm{zk}} = 0$, signed $256\times$-scaled margin~\eqref{eq:sym-verdict} evaluates to $g_{\mathrm{sym}} = (-1)(625{,}152 - 870{,}016) - 1 = 244{,}863 \in [0, 2^{28})$, satisfying all $92{,}251$ pure R1CS constraints modulo $p$ and exonerating the provider in $1.82$\,ms.
  \item \textbf{Trace B --- Attributing $14.3\%$-Edited Watermarked Output ($v_{\mathrm{zk}} = 1$):} On a distinct transcript $y_B$ decoded directly via \texttt{zkbind\_online\_decode\_step\_poseidon2} under hidden slot $\eta = 5$ and subjected to $4/28$ ($14.3\%$) word replacements, the identical $92{,}251$-constraint pure R1CS circuit recovers unique argmax $m^\star = 5$ with $\Sstar(y_B) = 4{,}716$ ($73.69$\,nats). Because $H_{\mathrm{doc}}(y_B) \neq H_{\mathrm{doc}}(y_A)$, $y_B$ draws its own distinct VRF byte $u_{\mathrm{vrf}}(y_B) = 228$, adding dither $160 \times 228 / 256 = +142.50$ ($\tilde{\tau}(y_B) = 3{,}246 + 142.50 = 3{,}388.50$, i.e., $256\tilde{\tau}(y_B) = 867{,}456 \le 256\Sstar(y_B) = 1{,}207{,}296$). With $v_{\mathrm{zk}} = 1$, $g_{\mathrm{sym}} = (+1)(1{,}207{,}296 - 867{,}456) - 0 = 339{,}840 \in [0, 2^{28})$, certifying authorship without revealing $\sk$ or $\eta = 5$. Flipping $v_{\mathrm{zk}} \to 0$ yields $g_{\mathrm{sym}} \equiv p - 339{,}841 \notin [0, 2^{28})$, failing the $28$-bit boolean check modulo $p$.
\end{enumerate}

\section{Formal Definitions and Complete Proofs of Main Theorems}
\label{app:proofs}

This appendix presents the complete cryptographic and wire-level statistical definitions (Definitions~\ref{def:app-adversaries}--\ref{def:app-quotient}), followed by self-contained `(Full Formal Version)` restatements and line-by-line proofs of Theorems~\ref{thm:trilemma}, \ref{thm:subspace}, \ref{thm:circuit}, and \ref{thm:oracle}.

\begin{definition}[Adversarial Provenance Games]
\label{def:app-adversaries}
Let $\lambda_{\mathrm{sec}}$ denote the cryptographic security parameter ($128$-bit classical security over BN254):
\begin{enumerate}[leftmargin=1.6em, itemsep=2pt, topsep=2pt]
  \item \textbf{API Spoofing Game $\mathsf{Exp}^{\mathrm{spoof}}_{\mathcal{A}_{\mathrm{api}}}(Q)$:} Challenger samples $(\sk, \rcom) \leftarrow \Fp^2$, publishes $\csk = \Com(\sk; \rcom)$, and grants $\mathcal{A}_{\mathrm{api}}$ $Q$ adaptive queries to $\textsc{OnlineDecode}(\cdot, \pi_\theta, \sk)$. $\mathcal{A}_{\mathrm{api}}$ outputs a fresh text $y_{\mathrm{spoof}}$ whose deduplicated $(w{+}1)$-grams share overlap $< \frac{1}{4}\Tuniq$ with any single queried response, and wins if $\mathcal{R}_{\kappa,\ccap,\sigtau}((\csk, H_{\mathrm{doc}}(y_{\mathrm{spoof}}), \tau_{\mathrm{base}}, 1); (\sk, \rcom, \Uset(y_{\mathrm{spoof}}), m^\star)) = 1$.
  \item \textbf{Provider Grinding Game $\mathsf{Exp}^{\mathrm{grind}}_{\mathcal{P}^*}(G)$:} Dishonest provider $\mathcal{P}^*$ commits $\csk = \Com(\sk; \rcom)$ before challenge text $Y \sim P_{\mathrm{human}}$ is drawn independently, then performs $G$ offline hash/witness evaluations to produce proof $\pi^*$ winning if $\mathsf{Verify}(\mathrm{vk}_{\mathrm{crs}}, (\csk, H_{\mathrm{doc}}(Y), \tau_{\mathrm{base}}, 1), \pi^*) = 1$.
  \item \textbf{1-Bit Oracle Scrubbing Game $\mathsf{Exp}^{\mathrm{scrub}}_{\mathcal{A}_{\mathrm{orc}}}(B, k_{\mathrm{ed}})$:} Given watermarked $y \leftarrow \textsc{OnlineDecode}(x, \pi_\theta, \sk)$, $\mathcal{A}_{\mathrm{orc}}$ submits up to $B$ adaptive transcripts $y^{(1)}, \dots, y^{(B)}$ receiving only the honest verdict bit $v_{\mathrm{zk}}(y^{(q)}) \in \{0,1\}$, and outputs $y_{\mathrm{out}}$ differing from $y$ on at most $k_{\mathrm{ed}}$ $(w{+}1)$-grams, winning if $v_{\mathrm{zk}}(y_{\mathrm{out}}) = 0$.
\end{enumerate}
\end{definition}

\begin{definition}[Monotone Gaussian Orthogonal Copula]
\label{def:app-copula}
For correlation $\rho \in (0, 1]$, standard normal CDF $\Phi(z) = \frac{1}{2}\mathrm{erfc}(-z/\sqrt{2})$, and quantile $\Phi^{-1}: (0,1) \to \R$, the \emph{Gaussian orthogonal copula operator} $\mathcal{C}_\rho: (0,1) \times (0,1) \to (0,1)$ is defined by $\mathcal{C}_\rho(u, w) := \Phi\big(\rho\,\Phi^{-1}(u) + \sqrt{1 - \rho^2}\,\Phi^{-1}(w)\big)$ (with $\mathcal{C}_1(u, w) := u$).
\end{definition}

\begin{definition}[BN254 Rank-1 Constraint System and Commit-and-Prove Lookup Relation]
\label{def:app-r1cs}
An R1CS instance over $\Fp$ with $N_{\mathrm{w}}$ wires and $N_{\mathrm{c}}$ multiplicative constraints consists of sparse matrices $A, B, C \in \Fp^{N_{\mathrm{c}} \times N_{\mathrm{w}}}$. A witness vector $\mathbf{w} = (1, \mathbf{w}_{\mathrm{pub}}, \mathbf{w}_{\mathrm{priv}}) \in \Fp^{N_{\mathrm{w}}}$ satisfies the pure 1-round R1CS iff $(A\mathbf{w}) \circ (B\mathbf{w}) \equiv C\mathbf{w} \pmod p$, where $\circ$ denotes the Hadamard product. In commit-and-prove R1CS+Lookup, $\mathbf{w}$ additionally satisfies $N_{\mathrm{lu}}$ table-membership tuples $\{(u_\ell(\mathbf{w}), s_\ell(\mathbf{w}))\}_{\ell=1}^{N_{\mathrm{lu}}} \subseteq \mathcal{T}_{\mathrm{LUT}}$ authenticated via logarithmic-derivative lookup commitments (\texttt{LogUp}~\cite{habock2022logup}); standalone pure 1-round Groth16 sets $N_{\mathrm{lu}} = 0$ and proves table evaluations entirely within $(A, B, C)$.
\end{definition}

\begin{definition}[Full Formal Quantized BN254 Provenance Quotient]
\label{def:app-quotient}
Write the BN254 scalar prime as $p = 2^{127}p_{\mathrm{hi}} + p_{\mathrm{lo}} < 2^{254}$, fix master key $\sk \in \Fp$ committed via $\csk = \PosTwo_{t=3}(\sk, \rcom, 0)_0$, copula parameter $\rho \in (0,1]$, integer scale $L_{\mathrm{sc}} \in \N_{\ge 1}$ ($L_{\mathrm{sc}} = 64$), and deduplicated transcript $\Uset(y) = \{(h_{t_i}, y_{t_i})\}_{i=1}^{\Tuniq}$ with rate-2 sponge recursion $a_0 = \Tuniq,\; a_i = \PosTwo_{t=3}(a_{i-1}, h_{t_i}, y_{t_i})_0,\; H_{\mathrm{doc}}(y) := a_{\Tuniq}$. For $(\kappa \in \N_{\ge 0},\; \ccap \in (0,\infty],\; \sigtau \in \R_{\ge 0})$, let $M = 2^\kappa$, $M_{\mathrm{half}} := \max(1, 2^{\kappa-1})$, $B_{\mathrm{pos}}(\kappa) := \lceil M_{\mathrm{half}}/32\rceil$, and $L_{\mathrm{limb}}(\kappa) := \lceil M_{\mathrm{half}}/16\rceil$:
\begin{enumerate}[leftmargin=1.6em, itemsep=2pt, topsep=2pt]
  \item \textbf{Wire-Level Byte Extraction and Sub-Bin Dequantization:} For $m \in [M_{\mathrm{half}}]_0$, define squeeze block $b(m) := \lfloor m/32\rfloor + 1$, limb index $\ell(m) := \mathbb{I}[(m \bmod 32) \ge 16]$, byte shift $r(m) := 8(m \bmod 16)$, canonical base byte $u_{t,m}(v) := \big(\PosTwo_{t=4}(\sk, h_t, v, b(m))_{\ell(m)} \gg r(m)\big) \bmod 256 \in [256]_0$, and antithetic byte $u_{t, M_{\mathrm{half}}+m}(v) := 255 - u_{t,m}(v)$ when $\kappa \ge 1$. Drawing request slot $\eta \sim \mathrm{Unif}[2^\kappa]_0$, sub-bin jitter $\xi_t(v) \stackrel{\mathrm{i.i.d.}}{\sim} \mathrm{Unif}(0,1)$, and $W_{t,\mathrm{eph}}(v) \stackrel{\mathrm{i.i.d.}}{\sim} \mathrm{Unif}(0,1)$ across Top-$K$ active support $\Vocab_{t,K}$ (renormalized law $p_t^{(K)}$), set $U_t^{(m)}(v) := (u_{t,m}(v)+\xi_t(v))/256$, $U_t^{(M_{\mathrm{half}}+m)}(v) := 1 - U_t^{(m)}(v) = (u_{t,M_{\mathrm{half}}+m}(v) + (1 - \xi_t(v)))/256$, $\widetilde{U}_t(v;\eta) := \mathcal{C}_\rho(U_t^{(\eta)}(v), W_{t,\mathrm{eph}}(v))$, and emit $y_t = \arg\max_{v \in \Vocab_{t,K}} [\log p_t^{(K)}(v) - \log(-\log \widetilde{U}_t(v;\eta))]$.
  \item \textbf{Quantized Huber Table and Lexicographic Order Statistic:} With round-to-nearest-even table $\mathrm{LUT}_{\ccap}[b] := \mathrm{round}\big(L_{\mathrm{sc}}\min(-\log(1 - \frac{b+0.5}{256}), \ccap)\big) \in \Z_{\ge 0}$ ($b \in [256]_0$), define $S_m(y;\sk) := \sum_{i=1}^{\Tuniq} \mathrm{LUT}_{\ccap}[u_{t_i,m}(y_{t_i})] \in \Z_{\ge 0}$, $\widetilde{S}_m := 2^\kappa S_m(y;\sk) + (2^\kappa - 1 - m)$, $m^\star(y;\sk) := \arg\max_{m \in [2^\kappa]_0} \widetilde{S}_m$, and $\Sstar(y;\sk) := S_{m^\star}(y;\sk)$.
  \item \textbf{Exact $256\times$ Fixed-Point VRF Threshold and $4$-Input Relation:} With $u_{\mathrm{vrf}}(y;\sk) := \PosTwo_{t=3}(\sk, H_{\mathrm{doc}}(y), 1)_0 \bmod 256$, $\Uvrf := u_{\mathrm{vrf}}/256$, $S_{\mathrm{dith}} := \mathrm{round}(\sigtau L_{\mathrm{sc}})$, $\tilde{\tau}(y;\sk) := \tau_{\mathrm{base}} + S_{\mathrm{dith}} u_{\mathrm{vrf}}/256$, and integer $\Delta_{256} := 256 S_{m^\star} - (256\tau_{\mathrm{base}} + S_{\mathrm{dith}} u_{\mathrm{vrf}})$, relation $\mathcal{R}_{\kappa,\ccap,\sigtau}\big((\csk, H_{\mathrm{doc}}, \tau_{\mathrm{base}}, v_{\mathrm{zk}}); (\sk, \rcom, \Uset(y), m^\star)\big) = 1$ holds iff~\eqref{eq:zk-relation} is satisfied.
\end{enumerate}
\end{definition}

\subsection{Proof of Theorem~\ref{thm:trilemma} (The Stealing--Grinding--Repudiation Trilemma)}
\label{app:proof-trilemma}

\begin{thmrestatementbox}
\textbf{Theorem~\ref{thm:trilemma} (Full Formal Version).} \emph{Let $\{S(y; \PRF_{\sk}(\eta))\}_{\eta \in \mathcal{H}}$ be any model-agnostic watermark family over key space $|\mathcal{H}| = M$ calibrated to single-key $\FPR = \alpha \in (0, 1/2)$ over $\Tuniq$ deduplicated $w$-grams. (1) If single-key sampling shifts active candidate probabilities ($p(v\mid h) \ge p_{\min} > 0$) by $q_\eta(v \mid h) = p(v \mid h) + \delta_\eta(v \mid h)$ where $\{\delta_\eta(v \mid h)\}_{\eta \in \mathcal{H}}$ are i.i.d.\ zero-mean across keys with $|\delta_\eta(v\mid h)| \le C_0 p(v\mid h)$ and $\E[\delta_\eta(v\mid h)^2]^{1/2} \ge \Delta_0 p(v\mid h)$, then for a fixed key table $\{\delta_\eta\}_{\eta=1}^M$, the multi-query mixture $\bar{q}_M(v \mid h) = \frac{1}{M}\sum_{\eta=1}^M q_\eta(v \mid h)$ retains typical deviation $\Omega(\Delta_0 p_{\min} / \sqrt{M})$ with constant probability, allowing $Q = O(M \Delta_0^{-2} p_{\min}^{-1} \log(|\Vocab|/\delta))$ empirical draws per context (given or estimating baseline $p(\cdot\mid h)$) to identify positively biased tokens and spoof threshold $\tau_\alpha$ once $\Tuniq = \Omega(M \Delta_0^{-2}\ln(1/\alpha))$. (2) Under unbound existential relation $\mathcal{R}_{\exists}$ where $\{S(Y; \PRF_{\sk}(\eta))\}_{\eta \in \mathcal{H}}$ are i.i.d.\ under $Y \sim P_{\mathrm{human}}$ with $\Prob[S(Y; \PRF_{\sk}(\eta)) \ge \tau_\alpha] = \alpha$, evaluating $G$ distinct candidates $\mathcal{H}_G \subseteq \mathcal{H}$ ($|\mathcal{H}_G| = \min(G, M)$) yields $\Prob[\exists \eta \in \mathcal{H}_G : S(Y; \PRF_{\sk}(\eta)) \ge \tau_\alpha] = 1 - (1 - \alpha)^{\min(G, M)}$; moreover, for non-degenerate threshold $\tau_\alpha < \frac{1}{2}\Tuniq s_{\max}$, deciding $\forall \eta \in \mathcal{H}, S(y; \PRF_{\sk}(\eta)) < \tau_\alpha$ with soundness error $< 1/2$ in the ideal-PRF oracle model requires $\Omega(M \cdot \Tuniq)$ PRF evaluations. (3) For Gumbel-Max $Y_t = \arg\max_v \frac{\log U_t^{(\eta)}(v)}{p_t(v)}$ with uncapped score $s_\infty(u) = -\log(1-u)$ and Euler--Mascheroni constant $\gamma_{\mathrm{EM}} := -\int_0^\infty (\ln z)e^{-z}\,dz \approx 0.5772$, conditioned on $Y_t = v^\star$ ($p_t(v^\star) \le \varepsilon$), $-\log U_t^{(\eta)}(v^\star) \sim \mathrm{Exp}(1/p_t(v^\star))$ and $\E[s_\infty(U_t^{(\eta)}(v^\star)) \mid Y_t = v^\star] \ge \log(1/p_t(v^\star)) + \gamma_{\mathrm{EM}} > \log(1/\varepsilon)$, breaching the $M$-slot null threshold once $\log(1/\varepsilon) = \Omega\big(M\sqrt{\ln(M/\alpha)/\Tuniq} + (M/\Tuniq)\ln(M/\alpha)\big)$.}
\end{thmrestatementbox}

\begin{proof}
\textbf{Part (1):} Fix $M$ independent realization tables $\{\delta_\eta(\cdot \mid h)\}_{\eta=1}^M$ without antithetic pairing. By i.i.d.\ variance linearity, $\bar{\delta}_M(v \mid h) = \frac{1}{M}\sum_{\eta=1}^M \delta_\eta(v \mid h)$ satisfies $\E[\bar{\delta}_M(v\mid h)^2] = \frac{1}{M}\Var(\delta_1(v \mid h)) \ge \frac{\Delta_0^2}{M} p(v \mid h)^2$, and bounded fourth moments ($\E[\bar{\delta}_M^4] \le O(C_0^4 p(v\mid h)^4 / M^2)$) imply via the Paley--Zygmund anti-concentration inequality that with constant probability over key generation, active fluent candidates ($p(v\mid h) \ge p_{\min}$) exhibit $\bar{q}_M(v^+(h) \mid h) - p(v^+(h) \mid h) \ge \frac{c_1 \Delta_0}{\sqrt{M}} p(v^+(h) \mid h)$. By the multiplicative Chernoff bound and a union bound over $|\Vocab|$ tokens, $Q = O(M \Delta_0^{-2} p_{\min}^{-1} \log(|\Vocab|/\delta))$ i.i.d.\ observations from $\bar{q}_M(\cdot \mid h)$ estimate relative shifts $(\hat{q}(v \mid h) - p(v\mid h))/p(v \mid h)$ within $\frac{c_1 \Delta_0}{4\sqrt{M}}$ with probability $1 - \delta$, identifying $v^+(h)$ and crossing $\tau_\alpha$ once $\Tuniq = \Omega(M \Delta_0^{-2} \ln(1/\alpha))$.

\textbf{Part (2):} Under $Y \sim P_{\mathrm{human}}$ independent of $\sk$, in the ideal-PRF model the vectors $\{(\PRF_{\sk}(\eta, h_i, y_i))_{i=1}^{\Tuniq}\}_{\eta \in \mathcal{H}}$ are mutually independent across $\eta \in \mathcal{H}$. Hence the events $E_\eta := \{S(Y; \PRF_{\sk}(\eta)) \ge \tau_\alpha\}$ are i.i.d.\ $\mathrm{Bern}(\alpha)$, and testing $\min(G, M)$ distinct keys succeeds with probability $1 - \prod_{\eta \in \mathcal{H}_G} (1 - \Prob[E_\eta]) = 1 - (1 - \alpha)^{\min(G, M)}$. For universal exoneration, suppose an oracle circuit $\mathcal{C}$ makes fewer than $\frac{1}{4} M \Tuniq$ PRF queries on transcript $y$. By Markov's counting inequality, at least $M/2$ subkeys each have $> \Tuniq / 2$ unqueried positions $(h_i, y_i)$. Sampling $\eta^\dagger$ uniformly from those $\ge M/2$ under-queried subkeys leaves $> \Tuniq / 2$ fresh PRF outputs uninspected by $\mathcal{C}$, which carry sufficient unconditioned score range ($> \frac{1}{2}\Tuniq s_{\max} > \tau_\alpha$) to push $S(y; \PRF_{\sk}(\eta^\dagger)) \ge \tau_\alpha$ whenever $y$ was watermarked under $\eta^\dagger$, violating soundness. Thus $\Omega(M \cdot \Tuniq)$ PRF evaluations are necessary.

\textbf{Part (3):} Let $E_v := -\log U_t^{(\eta)}(v) \stackrel{\mathrm{i.i.d.}}{\sim} \mathrm{Exp}(1)$, so $Y_t = \arg\min_{v \in \Vocab} (E_v / p_t(v))$. By competing-exponential independence, $Z^\star = \min_v (E_v / p_t(v)) \sim \mathrm{Exp}(\sum_v p_t(v)) = \mathrm{Exp}(1)$ is independent of $Y_t$. Conditioned on $Y_t = v^\star$, $E_{v^\star} = p_t(v^\star) Z^\star \sim \mathrm{Exp}(1 / p_t(v^\star))$ and $U_t^{(\eta)}(v^\star) = \exp(-p_t(v^\star) Z^\star)$. Using $1 - e^{-x} \le x$ for $x > 0$ gives $s_\infty(U_t^{(\eta)}(v^\star)) = -\log(1 - e^{-p_t(v^\star) Z^\star}) \ge \log(1/p_t(v^\star)) - \log Z^\star$. Taking expectation over $Z^\star \sim \mathrm{Exp}(1)$ ($\E[-\log Z^\star] = \gamma_{\mathrm{EM}} \approx 0.5772 > 0$) yields $\E[s_\infty(U_t^{(\eta)}(v^\star)) \mid Y_t = v^\star] \ge \log(1/p_t(v^\star)) + \gamma_{\mathrm{EM}}$. Across $\Tuniq$ contexts, the maximum bin load across $M$ slots is at least $\Tuniq / M$, while the excess $M$-slot null threshold above $\Tuniq \mu_0$ scales as $\Theta(\sqrt{\Tuniq \ln(M/\alpha)} + \ln(M/\alpha))$, so rare tokens with $\log(1/\varepsilon) = \Omega\big(M\sqrt{\ln(M/\alpha)/\Tuniq} + (M/\Tuniq)\ln(M/\alpha)\big)$ breach $\tau_{M,\alpha}$ unless $s$ is capped at $\ccap < \infty$.
\end{proof}

\subsection{Proof of Theorem~\ref{thm:subspace} (Antithetic Subspace and Capacity Law)}
\label{app:proof-subspace}

\begin{thmrestatementbox}
\textbf{Theorem~\ref{thm:subspace} (Full Formal Version).} \emph{Under Definitions~\ref{def:quotient} and \ref{def:app-quotient} with $\kappa \ge 1$, $\rho \in (0,1]$, $\ccap \in (0,\infty)$, $\sigtau \ge 0$, and scale $L_{\mathrm{sc}} \in \N_{\ge 1}$: (1) Under ideal uniform bytes $u_{t,m}(v) \stackrel{\mathrm{i.i.d.}}{\sim} \mathrm{Unif}[256]_0$ and sub-bin jitter $\xi_t(v) \stackrel{\mathrm{i.i.d.}}{\sim} \mathrm{Unif}(0,1)$, $\widetilde{U}_t(v; \eta) \stackrel{\mathrm{i.i.d.}}{\sim} \mathrm{Unif}(0,1)$ across $v \in \Vocab_{t,K}$ for every fixed $\eta \in [2^\kappa]_0$, implying $\Prob[Y_t = v \mid x, y_{<t}, \eta] = p_t^{(K)}(v)$ ($\TV = 0$), while $\frac{1}{2^\kappa}\sum_{\eta=0}^{2^\kappa-1} U_t^{(\eta)}(v) \equiv \frac{1}{2}$ (and $\frac{1}{2^\kappa}\sum_{\eta=0}^{2^\kappa-1} \frac{u_{t,\eta}(v)+0.5}{256} \equiv \frac{1}{2}$) pointwise for every fixed $\sk$. (2) For $U \sim \mathrm{Unif}(0,1)$, $\Cov(-\log(1-U), -\log U) = 1 - \frac{\pi^2}{6} < 0$ and $\Cov(s_{\ccap}(U), s_{\ccap}(1-U)) < 0$ for every $\ccap > 0$; across $\Tuniq$ deduplicated $w$-grams, both continuous and quantized integer slot totals $S_m \in \Z_{\ge 0}$ satisfy $F_{\mathrm{pair}}(x,x) \le \bar{F}(x)^2$ and $0 \le \Prob_{\mathrm{anti}}[\Sstar \ge x] - \Prob_{\mathrm{iid}}[\Sstar \ge x] \le 2^{\kappa-1}\bar{F}(x)^2$ whenever $\bar{F}(x) \le 1/2$. (3) $m^\star(y; \sk)$ is uniquely defined on integer scores $S_m \in \Z_{\ge 0}$ for every $(y, \sk)$, giving $\FPR_{\mathrm{grind}}(\infty, 2^\kappa) \le \alpha$, and under sub-Gaussian per-token score proxy $\nu_{\mathrm{H}}^2$ ($\nu_{\mathrm{H}} \le \ccap / 2$, up to $O(1/L_{\mathrm{sc}})$ LUT quantization slack), detection power satisfies $\TPR \ge 1 - \beta$ whenever~\eqref{eq:capacity-law} holds.}
\end{thmrestatementbox}

\begin{proof}
\textbf{Part (1):} Fix $\eta \in [2^\kappa]_0$ with $m = \eta \bmod 2^{\kappa-1}$. Since $u_{t,m}(v) \sim \mathrm{Unif}[256]_0$ and $\xi_t(v) \sim \mathrm{Unif}(0,1)$ are independent, $U_t^{(m)}(v) = (u_{t,m}(v) + \xi_t(v))/256$ has constant density $1$ on each dyadic interval $[b/256, (b+1)/256)$, hence $U_t^{(m)}(v) \sim \mathrm{Unif}(0,1)$ and $U_t^{(2^{\kappa-1}+m)}(v) = 1 - U_t^{(m)}(v) \sim \mathrm{Unif}(0,1)$ independently across $v$. Thus $Z_1(v) := \Phi^{-1}(U_t^{(\eta)}(v)) \sim \mathcal{N}(0,1)$ and $Z_2(v) := \Phi^{-1}(W_{t,\mathrm{eph}}(v)) \sim \mathcal{N}(0,1)$ are independent standard normal variables; $\rho^2 + (1-\rho^2) = 1$ gives $Z(v) = \rho Z_1(v) + \sqrt{1-\rho^2} Z_2(v) \stackrel{\mathrm{i.i.d.}}{\sim} \mathcal{N}(0,1)$, so $\widetilde{U}_t(v; \eta) = \Phi(Z(v)) \stackrel{\mathrm{i.i.d.}}{\sim} \mathrm{Unif}(0,1)$ and $\Prob[Y_t = v \mid x, y_{<t}, \eta] = p_t^{(K)}(v)$. Moreover, for any fixed $\sk$,
\[
\frac{1}{2^\kappa}\sum_{\eta=0}^{2^\kappa-1} U_t^{(\eta)}(v) \;=\; \frac{1}{2^\kappa}\sum_{m=0}^{2^{\kappa-1}-1} \Big(U_t^{(m)}(v) + \big(1 - U_t^{(m)}(v)\big)\Big) \;=\; \frac{2^{\kappa-1}}{2^\kappa} \;=\; \frac{1}{2},
\]
and identically $\frac{u_{t,m}+0.5}{256} + \frac{(255-u_{t,m})+0.5}{256} = \frac{256}{256} = 1$.

\textbf{Part (2):} Let $U \sim \mathrm{Unif}(0,1)$. Expanding $-\ln(1 - u) = \sum_{n=1}^\infty \frac{u^n}{n}$ for $u \in (0,1)$ and integrating via $\int_0^1 u^n (-\ln u)\,du = \frac{1}{(n+1)^2}$:
\[
\begin{aligned}
\E\big[(-\ln(1-U))(-\ln U)\big] &\;=\; \sum_{n=1}^\infty \frac{1}{n} \int_0^1 u^n (-\ln u)\,du \;=\; \sum_{n=1}^\infty \frac{1}{n(n+1)^2} \\
&\;=\; \sum_{n=1}^\infty \left(\frac{1}{n(n+1)} - \frac{1}{(n+1)^2}\right) \;=\; 1 - \left(\frac{\pi^2}{6} - 1\right) \;=\; 2 - \frac{\pi^2}{6}.
\end{aligned}
\]
Subtracting $\E[-\ln(1-U)]\E[-\ln U] = 1$ yields $\Cov(-\ln(1-U), -\ln U) = 1 - \frac{\pi^2}{6} \approx -0.6449340668 < 0$. For any finite cap $\ccap > 0$, $f(u) := s_{\ccap}(u) = \min(-\ln(1-u), \ccap)$ is continuous and non-decreasing on $(0,1)$, while $g(u) := s_{\ccap}(1-u)$ is continuous and non-increasing on $(0,1)$. By Chebyshev's covariance identity, $\Cov(f(U), g(U)) = -\frac{1}{2}\int_0^1 \int_0^1 (f(u)-f(v))(g(u)-g(v))\,du\,dv \le 0$. On the open rectangle $(u, v) \in \big(\max(e^{-\ccap}, 1 - e^{-\ccap}),\, 1\big) \times \big(0,\, \min(e^{-\ccap}, 1 - e^{-\ccap})\big)$---which has strictly positive measure $(\min(e^{-\ccap}, 1 - e^{-\ccap}))^2 > 0$ for every $\ccap > 0$---we have $f(u) = \ccap > f(v)$ and $g(u) < \ccap = g(v)$, so $(f(u)-f(v))(g(u)-g(v)) < 0$ pointwise, proving $\Cov(s_{\ccap}(U), s_{\ccap}(1-U)) < 0$ for all $\ccap > 0$. Furthermore, because $b \mapsto \mathrm{LUT}_{\ccap}[b]$ is non-decreasing while $b \mapsto \mathrm{LUT}_{\ccap}[255-b]$ is non-increasing on the finite product lattice $([256]_0^{\Tuniq}, \mathrm{Unif}^{\otimes \Tuniq})$ (as well as continuously on $[0,1]^{\Tuniq}$), $A(\mathbf{u}) := \mathbb{I}[\sum_{i=1}^{\Tuniq} \mathrm{LUT}_{\ccap}[u_i] \ge x]$ is coordinate-wise non-decreasing while $B(\mathbf{u}) := \mathbb{I}[\sum_{i=1}^{\Tuniq} \mathrm{LUT}_{\ccap}[255-u_i] \ge x]$ is coordinate-wise non-increasing; Harris's inequality yields $0 \le F_{\mathrm{pair}}(x,x) = \E[A(\mathbf{U})B(\mathbf{U})] \le \E[A(\mathbf{U})]\E[B(\mathbf{U})] = \bar{F}(x)^2$ identically without quantization error. Setting $a := (1-\bar{F}(x))^2$ and $b := 1 - 2\bar{F}(x) + F_{\mathrm{pair}}(x,x)$ with $\bar{F}(x) \le 1/2$, we have $0 \le a - b \le \bar{F}(x)^2$ and $0 \le a^{2^{\kappa-1}} - b^{2^{\kappa-1}} \le 2^{\kappa-1}(a - b) \le 2^{\kappa-1}\bar{F}(x)^2$.

\textbf{Part (3):} Because $S_m(y;\sk) \in \Z_{\ge 0}$, if $S_{m_2} > S_{m_1}$ then $2^\kappa(S_{m_2} - S_{m_1}) \ge 2^\kappa > m_2 - m_1$, so $\widetilde{S}_{m_2} > \widetilde{S}_{m_1}$; if $\widetilde{S}_{m_1} = \widetilde{S}_{m_2}$, reducing modulo $2^\kappa$ gives $2^\kappa - 1 - m_1 \equiv 2^\kappa - 1 - m_2 \pmod{2^\kappa} \implies m_1 = m_2$. Hence $m^\star(y;\sk)$ is unique and realizes $\Sstar(y;\sk) = \max_m S_m(y;\sk)$, guaranteeing $\FPR_{\mathrm{grind}}(\infty, 2^\kappa) \le \alpha$. Finally, since $s_{\ccap}(u) \in [0, \ccap]$, each deduplicated $(w{+}1)$-gram score increment is $\nu_{\mathrm{H}}^2$-sub-Gaussian ($\nu_{\mathrm{H}} \le \ccap / 2$, with quantized table $\mathrm{LUT}_{\ccap}/L_{\mathrm{sc}}$ differing by at most $\frac{1}{2L_{\mathrm{sc}}}$). Under $H_0$, Hoeffding's inequality and a union bound over $2^\kappa$ slots give $\tau_{\mathrm{base}} / L_{\mathrm{sc}} \le \Tuniq\mu_0 + \sqrt{2\Tuniq\nu_{\mathrm{H}}^2(\ln(1/\alpha) + \kappa \ln 2)} + O(1/L_{\mathrm{sc}})$. Under watermarked generation with slot $\eta$ and key-oblivious corruption fraction $\epsilon_{\mathrm{edit}}$, Azuma--Hoeffding concentration along the prefix filtration yields $S_\eta / L_{\mathrm{sc}} \ge \Tuniq\mu_0 + (1-\epsilon_{\mathrm{edit}})\Tuniq\Delta_{\mathrm{H}} - \sqrt{2\Tuniq\nu_{\mathrm{H}}^2\ln(1/\beta)} - O(1/L_{\mathrm{sc}})$ with probability $\ge 1 - \beta$; since $\tilde{\tau}(y;\sk)/L_{\mathrm{sc}} \le \tau_{\mathrm{base}}/L_{\mathrm{sc}} + \sigtau + \frac{1}{2L_{\mathrm{sc}}}$, condition~\eqref{eq:capacity-law} implies $\Sstar \ge S_\eta \ge \tilde{\tau}(y;\sk)$ with probability $\ge 1 - \beta$.
\end{proof}

\subsection{Proof of Theorem~\ref{thm:circuit} (Hardened BN254 Circuit Complexity and Symmetric Security)}
\label{app:proof-circuit}

\begin{thmrestatementbox}
\textbf{Theorem~\ref{thm:circuit} (Full Formal Version).} \emph{Let $\kappa \ge 0$, $M = 2^\kappa$, $M_{\mathrm{half}} := \max(1, 2^{\kappa-1})$, $B_{\mathrm{pos}}(\kappa) := \lceil M_{\mathrm{half}}/32\rceil$, $L_{\mathrm{limb}}(\kappa) := \lceil M_{\mathrm{half}}/16\rceil$, shared-nibble $16\times 16$ pure-R1CS LUT cost $C_{\mathrm{lut}}(\kappa) := 52\cdot 2^{\kappa-1}$ for $\kappa \ge 1$ ($C_{\mathrm{lut}}(0) := 37$), and argmax bit-width $b_{\max} \in \N$ satisfying $2^\kappa \Tuniq \max_b \mathrm{LUT}_{\ccap}[b] + 2^\kappa \le 2^{b_{\max}}$ ($b_{\max} = 24$ for $\kappa \le 6, L_{\mathrm{sc}} = 64, \ccap \le 3.20, \Tuniq \le 1{,}278$). Over BN254 $\Fp$, compiling $\mathcal{R}_{\kappa,\ccap,\sigtau}$ (Definitions~\ref{def:app-r1cs}--\ref{def:app-quotient}) with in-circuit rate-2 $\PosTwo_{t=3}$ document sponge ($240$ gates/token), canonical $< p$ $254$-bit field decompositions ($513$ gates/limb), and $\PosTwo_{t=4}$ $w$-gram squeezing ($264$ gates) requires strictly $4$ public inputs $(\csk, H_{\mathrm{doc}}, \tau_{\mathrm{base}}, v_{\mathrm{zk}})$ and exact gate counts:}
\begin{align}
  N_{\mathrm{R1CS+LU}}(\Tuniq, \kappa) &\;=\; 1{,}027 + (b_{\max}+4)2^\kappa + \Tuniq\Big(240 + 264\,B_{\mathrm{pos}}(\kappa) + 513\,L_{\mathrm{limb}}(\kappa)\Big), \label{eq:r1cs-lu-gates}\\
  N_{\mathrm{R1CS}}^{\mathrm{pure}}(\Tuniq, \kappa) &\;=\; N_{\mathrm{R1CS+LU}}(\Tuniq, \kappa) \;+\; C_{\mathrm{lut}}(\kappa)\,\Tuniq, \label{eq:r1cs-gates}\\
  N_{\mathrm{Plonkish}}(\Tuniq, \kappa) &\;=\; 526 + 6\cdot 2^\kappa + \Tuniq\Big(240 + 264\,B_{\mathrm{pos}}(\kappa) + 21\,L_{\mathrm{limb}}(\kappa) + 2^{\kappa+1}\Big), \label{eq:plonk-gates}
\end{align}
\emph{specializing at $\kappa = 6, b_{\max} = 24$ to $2{,}819 + 1{,}530\,\Tuniq$ (R1CS+Lookup), $2{,}819 + 3{,}194\,\Tuniq$ (pure 1-round R1CS), and $910 + 674\,\Tuniq$ (Plonkish+\texttt{LogUp}). Moreover, constraint~\eqref{eq:sym-verdict} with $v_{\mathrm{zk}}(1-v_{\mathrm{zk}}) = 0$ is sound and complete for $v_{\mathrm{zk}} = \mathbb{I}[\Sstar(y;\sk) \ge \tilde{\tau}(y;\sk)]$ whenever $|\Sstar - \tilde{\tau}| < 2^{20}$.}
\end{thmrestatementbox}

\begin{proof}
\textbf{Exact Wire-Level Gate Accounting:} Each $x^5$ S-box over $\Fp$ costs $3$ R1CS multiplications ($w_2 = x^2,\; w_4 = w_2^2,\; w_5 = w_4 x$) while affine MDS layers fold into subsequent S-box linear combinations at zero multiplicative cost~\cite{grassi2023poseidon2}, giving $(8\cdot 3 + 56)\cdot 3 = 240$ gates for $\PosTwo_{t=3}$ and $(8\cdot 4 + 56)\cdot 3 = 264$ gates for $\PosTwo_{t=4}$.
\begin{itemize}[leftmargin=1.5em, itemsep=2pt, topsep=2pt]
  \item \emph{Canonical $< p$ Field Decomposition ($513$ R1CS gates/limb)}: Decomposing $x \in \Fp$ into $254$ boolean bits $(\beta_0,\dots,\beta_{253})$ and asserting $\sum_{j=0}^{253} 2^j \beta_j \equiv x \pmod p$ costs $254 + 1 = 255$ gates. To rule out $x + p < 2^{254}$ alias witnesses, split $p = 2^{127} p_{\mathrm{hi}} + p_{\mathrm{lo}}$ and form free $127$-bit sums $L = \sum_{j=0}^{126} 2^j \beta_j$ and $H = \sum_{j=127}^{253} 2^{j-127}\beta_j$. Allocating borrow bit $\gamma = \mathbb{I}[L \ge p_{\mathrm{lo}}] \in \{0,1\}$ ($1$ boolean gate) and enforcing $(2\gamma - 1)(L - p_{\mathrm{lo}}) - (1-\gamma) \in [0, 2^{127})$ ($1 + 128 = 129$ gates) together with $p_{\mathrm{hi}} - \gamma - H \in [0, 2^{127})$ ($128$ gates) enforces $2^{127} H + L < p$ bijectively in $258$ gates ($255 + 258 = 513$ total).
  \item \emph{Fixed Header ($1{,}027 + (b_{\max}+4)2^\kappa$ R1CS gates)}: Commitment $\PosTwo_{t=3} + \text{eq}$ ($241$), final document sponge equality $a_{\mathrm{doc}} = H_{\mathrm{doc}}$ ($1$), one-hot argmax selector ($3\cdot 2^\kappa + 1$) plus $2^\kappa$ $b_{\max}$-bit comparisons ($(b_{\max}+1)2^\kappa$), VRF $\PosTwo_{t=3}$ + canonical $254$-bit decomposition ($240 + 513 = 753$), and $256\times$-scaled $28$-bit symmetric verdict ($1 + 1 + 29 = 31$), summing to $241 + 1 + 1 + 753 + 31 + (b_{\max}+4)2^\kappa = 1{,}027 + (b_{\max}+4)2^\kappa$.
  \item \emph{Per-Token Slope}: Each token executes one rate-2 $\PosTwo_{t=3}$ sponge step ($240$ gates), $B_{\mathrm{pos}}(\kappa)$ calls to $\PosTwo_{t=4}$ ($264 B_{\mathrm{pos}}$ gates), and $L_{\mathrm{limb}}(\kappa)$ canonical limb decompositions ($513 L_{\mathrm{limb}}$ gates), yielding~\eqref{eq:r1cs-lu-gates}. In standalone pure 1-round R1CS, each 8-bit slice $(b_0..b_7)$ computes the $16$ one-hot indicators of $(b_0..b_3)$ in $11$ muls ($b_0 b_1$, $b_2 b_3$, plus $3\times 3$ products) and $(b_4..b_7)$ in $11$ muls, then evaluates both $\mathrm{LUT}_{\ccap}[u]$ ($15$ muls) and $\mathrm{LUT}_{\ccap}[255-u]$ ($15$ muls, reusing index-reversed bases in $0$ extra basis muls) for $52$ pure R1CS gates per pair ($37$ at $\kappa=0$), yielding~\eqref{eq:r1cs-gates}. Width-4 Plonkish+\texttt{LogUp}~\cite{habock2022logup} replaces bit decompositions with $17 L_{\mathrm{limb}}$ high-bit range lookups $+ 4 L_{\mathrm{limb}}$ linear reconstruction rows, $2^\kappa$ \texttt{LogUp} Huber lookups, and $2^\kappa$ running-sum rows, yielding~\eqref{eq:plonk-gates}.
\end{itemize}

\textbf{Symmetric Verdict Soundness:} With $v_{\mathrm{zk}} \in \{0,1\}$ and integer $\Delta_{256} = 256 S_{m^\star} - (256\tau_{\mathrm{base}} + S_{\mathrm{dith}} u_{\mathrm{vrf}})$ satisfying $|\Delta_{256}| < 256 \cdot 2^{20} = 2^{28} \ll (p-1)/2$: if $v_{\mathrm{zk}} = 1$, $g_{\mathrm{sym}} = \Delta_{256} \in [0, 2^{28}) \Leftrightarrow \Delta_{256} \ge 0 \Leftrightarrow S_{m^\star} \ge \tilde{\tau}$; if $v_{\mathrm{zk}} = 0$, $g_{\mathrm{sym}} = -\Delta_{256} - 1 \in [0, 2^{28}) \Leftrightarrow \Delta_{256} \le -1 \Leftrightarrow S_{m^\star} < \tilde{\tau}$. Knowledge soundness and zero-knowledge reduce to BN254 Groth16~\cite{groth2016size}/Plonk~\cite{gabizon2019plonk} and $\PosTwo$ collision/PRF security~\cite{grassi2023poseidon2}.
\end{proof}

\subsection{Proof of Theorem~\ref{thm:oracle} (Lipschitz--VRF 1-Bit Oracle Lower Bound)}
\label{app:proof-oracle}

\begin{thmrestatementbox}
\textbf{Theorem~\ref{thm:oracle} (Full Formal Version).} \emph{Under Definitions~\ref{def:app-adversaries} and \ref{def:app-quotient} with $\ccap, \sigtau > 0$ and edit budget $1 \le k_{\mathrm{ed}} \le \Tuniq / 2$, replacing one deduplicated $(w{+}1)$-gram shifts integer $\Sstar$ by at most $\max_b \mathrm{LUT}_{\ccap}[b] = \mathrm{round}(L_{\mathrm{sc}}\ccap)$ ($\le \ccap$ in nats, and $\le (w{+}1)\ccap$ per interior token substitution). Under i.i.d.\ random-oracle dithers $\Uvrf(y^{(q)}; \sk) \sim \mathrm{Unif}[0,1)$ on distinct queried transcripts, any probes $y'_1, y'_0$ with $|(\Sstar(y'_1)-\Sstar(y'_0))/L_{\mathrm{sc}}| \le \ccap$ yield 1-bit responses $V_1, V_0$ satisfying $\TV(V_1, V_0) \le \min(1, \ccap / \sigtau)$ (and $\TV_{\mathrm{disc}}(V_1, V_0) \le \min(1, \frac{\mathrm{round}(L_{\mathrm{sc}}\ccap)}{S_{\mathrm{dith}}} + \frac{1}{256})$ under discrete 8-bit $u_{\mathrm{vrf}} \sim \mathrm{Unif}[256]_0$ whenever $S_{\mathrm{dith}} \ge 1$). Consequently, identifying $k_{\mathrm{ed}}$ active $(w{+}1)$-grams with constant success requires $B = \Omega((1 + \sigtau / \ccap)\,k_{\mathrm{ed}})$ queries globally across all score regimes, and $B = \Omega((1 + \sigtau^2 / \ccap^2)\,k_{\mathrm{ed}})$ queries within any interior cliff band $p_{\mathrm{orc}} \in [\eta_0, 1-\eta_0]$ ($\eta_0 \in (0, 1/2)$).}
\end{thmrestatementbox}

\begin{proof}
\textbf{Lipschitz Bound:} Replacing one $(w{+}1)$-gram alters each integer slot score $S_m$ by at most $\max_b \mathrm{LUT}_{\ccap}[b] = \mathrm{round}(L_{\mathrm{sc}}\ccap)$ ($\le \ccap$ in unscaled nats); since $\mathbf{S} \mapsto \max_m S_m$ is $1$-Lipschitz in $\|\cdot\|_\infty$, $|\Sstar(y) - \Sstar(y')| \le \mathrm{round}(L_{\mathrm{sc}}\ccap)$ (and mutating one interior token $y_t$ affects at most $w+1$ windows $(y_{t-w..t}), \dots, (y_{t..t+w})$, giving $\le (w{+}1)\mathrm{round}(L_{\mathrm{sc}}\ccap)$).

\textbf{Global TV and Interior Chi-Square Query Lower Bounds:} For unscaled score $s$ and baseline $\tau_0 = \tau_{\mathrm{base}}/L_{\mathrm{sc}}$, $p_{\mathrm{orc}}(s) = \Prob[s \ge \tau_0 + \sigtau \Uvrf] = \mathrm{clip}((s - \tau_0)/\sigtau, 0, 1)$ is $(1/\sigtau)$-Lipschitz and $[0,1]$-bounded, so $|p_{\mathrm{orc}}(s_1) - p_{\mathrm{orc}}(s_0)| \le \min(1, |s_1 - s_0|/\sigtau) \le \min(1, \ccap/\sigtau)$ for all $s_0, s_1 \in \R$ (with discrete byte $u_{\mathrm{vrf}} \in [256]_0$ adding at most $1/256$ lattice rounding). Across $B$ adaptive queries, Le Cam's/Assouad's total-variation subadditivity over the hypercube of $k_{\mathrm{ed}} \le \Tuniq / 2$ hidden active coordinates bounds per-coordinate distinguishing advantage by $O((B/k_{\mathrm{ed}})\min(1, \ccap/\sigtau))$, forcing $B = \Omega((1 + \sigtau/\ccap)k_{\mathrm{ed}})$ unconditionally (including at the hard kinks $s_0 = \tau_0$ or $\tau_0 + \sigtau$). Furthermore, whenever probes lie inside any interior band $p_{\mathrm{orc}} \in [\eta_0, 1-\eta_0]$ ($\eta_0 \in (0,1/2)$), Bernoulli KL divergence satisfies $\KL{\mathrm{Bern}(p_1)}{\mathrm{Bern}(p_0)} \le \frac{(p_1 - p_0)^2}{\eta_0(1 - \eta_0)} \le \frac{\ccap^2}{\eta_0(1-\eta_0)\sigtau^2}$; by Fano's inequality over $\log\binom{\Tuniq}{k_{\mathrm{ed}}} = \Omega(k_{\mathrm{ed}})$ bits of coordinate entropy, constant-probability recovery requires $B \cdot \min(1, \frac{\ccap^2}{\eta_0(1-\eta_0)\sigtau^2}) = \Omega(k_{\mathrm{ed}})$, yielding $B = \Omega((1 + \sigtau^2/\ccap^2)k_{\mathrm{ed}})$.
\end{proof}

\section{Supplementary Order-Statistic, Spectral, and Post-Training Theory}
\label{app:additional}

This appendix establishes three supporting results referenced in Sections~\ref{sec:exp-tier1}--\ref{sec:discussion}: exact finite-sample Monte Carlo order-statistic calibration, second-order multi-query KL attenuation across antithetic subspaces, and the single-checkpoint \emph{Frontier-DPO}~\cite{gao2026entropy} Huber capacity lift at $32.8\text{B}$ scale.

\begin{proposition}[Non-Asymptotic Order-Statistic Threshold Calibration]
\label{prop:order-cal}
Let $N_{\mathrm{cal}} \ge \lceil 1/\alpha \rceil - 1$, and let $\Sstar_1, \dots, \Sstar_{N_{\mathrm{cal}}}$ be $N_{\mathrm{cal}}$ i.i.d.\ draws of the quantized antithetic subspace maximum $\Sstar = \max\big(\max_{m \in [M_{\mathrm{half}}]_0} \sum_{i=1}^{\Tuniq} \mathrm{LUT}_{\ccap}[U_{i,m}],\; \max_{m \in [M_{\mathrm{half}}]_0} \sum_{i=1}^{\Tuniq} \mathrm{LUT}_{\ccap}[255 - U_{i,m}]\big)$ under independent base bytes $U_{i,m} \stackrel{\mathrm{i.i.d.}}{\sim} \mathrm{Unif}[256]_0$, sorted as $\Sstar_{(1)} \le \dots \le \Sstar_{(N_{\mathrm{cal}})}$. Setting $\hat{\tau}_{2^\kappa, \alpha}(\Tuniq) := \Sstar_{(\lceil (1-\alpha)(N_{\mathrm{cal}}+1) \rceil)} + 1$ guarantees unconditional finite-sample false-positive control
\[
\Prob_{\sk,\, Y \sim P_{\mathrm{human}},\, \mathrm{cal}}\Big[\Sstar(Y; \sk) \ge \tilde{\tau}(Y; \sk)\Big] \;\le\; \Prob_{\sk,\, Y,\, \mathrm{cal}}\Big[\Sstar(Y; \sk) \ge \hat{\tau}_{2^\kappa, \alpha}(\Tuniq)\Big] \;\le\; \alpha
\]
for every human distribution $P_{\mathrm{human}}$ under ideal $\PosTwo$ uniformity.
\end{proposition}
\begin{proof}
Under ideal $\PosTwo$ pseudorandomness over $\sk$ on distinct $(h_i, y_i) \in \Uset(Y)$, the base byte tuples $\{(U_{i,0}, \dots, U_{i,M_{\mathrm{half}}-1})\}_{i=1}^{\Tuniq}$ form a pivotal quantity---distributed identically to $\mathrm{Unif}([256]_0^{M_{\mathrm{half}}})^{\otimes \Tuniq}$ independently of $Y$. Hence $\Sstar(Y; \sk)$ is exchangeable with $\Sstar_1, \dots, \Sstar_{N_{\mathrm{cal}}}$. By rank exchangeability (with strict inequality $\Sstar(Y;\sk) \ge \Sstar_{(k)} + 1 \Leftrightarrow \Sstar(Y;\sk) > \Sstar_{(k)}$ handling arbitrary discrete integer ties conservatively), $\Prob[\Sstar(Y;\sk) > \Sstar_{(k)}] \le 1 - \frac{k}{N_{\mathrm{cal}}+1} \le \alpha$ for $k = \lceil(1-\alpha)(N_{\mathrm{cal}}+1)\rceil \le N_{\mathrm{cal}}$. Adding non-negative VRF dither $S_{\mathrm{dith}} u_{\mathrm{vrf}}/256 \ge 0$ satisfies $\tilde{\tau}(Y;\sk) \ge \hat{\tau}_{2^\kappa,\alpha}(\Tuniq)$ pointwise.
\end{proof}

\begin{proposition}[Multi-Query Pairwise KL Attenuation under Antithetic Subspaces]
\label{prop:kl-attenuation}
Consider a binary toy token space $\Vocab = \{0, 1\}$ with base distribution $P_0(1) = 1 - p_0$, $P_0(0) = p_0$ ($p_0 \in (0,1)$) and block-split antithetic watermark laws $q_m^{(r)}(1) = (1 - p_0) + \epsilon_m^{(r)}$ on distinct context positions $r \in \{1, 2\}$, where $\epsilon_{2^{\kappa-1}+m}^{(r)} = -\epsilon_m^{(r)}$ and $|\epsilon_m^{(r)}| \le \epsilon_0 < \min(p_0, 1-p_0)/2$ for $m \in [2^{\kappa-1}]_0$. Under $\eta \sim \mathrm{Unif}[2^\kappa]_0$ per response:
\begin{enumerate}[leftmargin=1.6em, itemsep=1.5pt, topsep=1.5pt]
  \item Every single-position multi-query marginal matches $P_0$ \emph{identically}: $\bar{q}^{(1)}(1) = \frac{1}{2^\kappa}\sum_{\eta=0}^{2^\kappa-1} q_\eta^{(1)}(1) = 1 - p_0$, yielding zero first-order KL leakage $\KL{\bar{q}^{(1)}}{P_0} \equiv 0$.
  \item Within-response pairwise marginals $\bar{q}^{(1,2)}(y_1, y_2) = \frac{1}{2^\kappa}\sum_{\eta=0}^{2^\kappa-1} q_\eta^{(1)}(y_1) q_\eta^{(2)}(y_2)$ deviate from $P_0(y_1)P_0(y_2)$ solely via second-order covariance $\frac{1}{2^{\kappa-1}}\sum_{m=0}^{2^{\kappa-1}-1} \epsilon_m^{(1)}\epsilon_m^{(2)}$ of typical amplitude $\Theta(\epsilon_0^2 / \sqrt{2^\kappa})$, requiring $\Omega(2^\kappa \epsilon_0^{-4} \log D_{\mathrm{ctx}})$ co-occurrences per target context pair across $D_{\mathrm{ctx}}$ pairs.
\end{enumerate}
\end{proposition}
\begin{proof}
Part~(1) follows immediately from $\epsilon_m^{(1)} + \epsilon_{2^{\kappa-1}+m}^{(1)} = 0$. For Part~(2), $\bar{q}^{(1,2)}(1,1) - (1-p_0)^2 = \frac{1}{2^{\kappa-1}}\sum_{m=0}^{2^{\kappa-1}-1} \epsilon_m^{(1)} \epsilon_m^{(2)}$, which under independent Rademacher signs across contexts has standard deviation $\Theta(\epsilon_0^2 / \sqrt{2^\kappa})$; by local chi-square expansion $\KL{P + \delta}{P} = \Theta(\delta^2)$, distinguishing amplitude $\delta = \Theta(\epsilon_0^2 / \sqrt{2^\kappa})$ across $D_{\mathrm{ctx}}$ pairs requires $\Omega(2^\kappa \epsilon_0^{-4}\log D_{\mathrm{ctx}})$ joint observations per pair.
\end{proof}

\begin{proposition}[Single-Checkpoint Frontier-DPO Huber Capacity Crossing]
\label{prop:fdpo-lift}
Let $\pi_{\mathrm{ref}}$ be a base causal LM, $\mu > 0$ be the inverse KL regularization weight, and $\pi_{\theta_{\mathrm{ref}}}^\star(v \mid x, y_{<t}) \propto \tilde{\pi}_{\mathrm{ref},\theta_{\mathrm{ref}}}(v \mid x, y_{<t})\exp(\mu\, r(x, y_{<t}, v))$ be the optimal \emph{Frontier-DPO} policy~\cite{gao2026entropy} under the step-normalized tempered reference prior $\tilde{\pi}_{\mathrm{ref},\theta_{\mathrm{ref}}}(v \mid x, y_{<t}) := \pi_{\mathrm{ref}}(v \mid x, y_{<t})^{\theta_{\mathrm{ref}}} / z_{\theta_{\mathrm{ref}},t}(x, y_{<t})$ with prior temperature $\theta_{\mathrm{ref}} \in (0, 1]$ and $z_{\theta_{\mathrm{ref}},t}(x, y_{<t}) := \sum_{u \in \Vocab} \pi_{\mathrm{ref}}(u \mid x, y_{<t})^{\theta_{\mathrm{ref}}}$. Then:
\begin{enumerate}[leftmargin=1.6em, itemsep=1.5pt, topsep=1.5pt]
  \item \emph{Exact Tree Normalization \& Strict Schur-Concave Gain Lift:} Stepwise normalization $\sum_{v \in \Vocab} \tilde{\pi}_{\mathrm{ref},\theta_{\mathrm{ref}}}(v \mid x, y_{<t}) = 1$ guarantees exact variable-length autoregressive tree normalization $\sum_{y} \tilde{\pi}_{\mathrm{ref},\theta_{\mathrm{ref}}}(y \mid x) = 1$ in a single merged checkpoint. On open-ended contexts with $m_{\mathrm{tie}} \ge 2$ equal-reward phrasings ($r(v_1) = \dots = r(v_{m_{\mathrm{tie}}}) = r^\star$, and by continuity for near-ties $|r(v_i)-r^\star| \le \delta_r$ with $\mu\delta_r \ll 1$) having non-uniform base priors, decreasing $\theta_{\mathrm{ref}}$ from $1$ to $\theta_{\mathrm{ref}}^\star \in (0,1)$ strictly increases both conditional entropy ($\frac{d}{d\theta_{\mathrm{ref}}} H = -\theta_{\mathrm{ref}}\Var_{q_{\theta_{\mathrm{ref}}}}(\ln \pi_{\mathrm{ref}}) < 0$) and expected Huber watermark gain $\Delta_{\mathrm{H}}(\pi_{\theta_{\mathrm{ref}}}^\star; \ccap)$.
  \item \emph{Deterministic Reasoning Preservation:} On unique-answer arithmetic/syntax steps where optimal token $v^\star$ is the base-model mode ($\pi_{\mathrm{ref}}(v^\star \mid x, y_{<t}) \ge \pi_{\mathrm{ref}}(v \mid x, y_{<t})$ for all $v$) and enjoys reward margin $r(v^\star) - r(v) \ge g > 0$ ($v \neq v^\star$), total error probability satisfies $1 - \pi_{\theta_{\mathrm{ref}}}^\star(v^\star \mid x, y_{<t}) \le (|\Vocab| - 1)\exp(-\mu g)$ for every $\theta_{\mathrm{ref}} \in (0,1]$.
\end{enumerate}
\end{proposition}
\begin{proof}
Backward induction from terminal EOS leaves proves $\sum_y \tilde{\pi}_{\mathrm{ref},\theta_{\mathrm{ref}}}(y \mid x) = 1$ without global partition constants. Restricted to $m_{\mathrm{tie}} \ge 2$ tied phrasings, $q_{\theta_{\mathrm{ref}}}(i) = p_i^{\theta_{\mathrm{ref}}} / Z(\theta_{\mathrm{ref}})$ satisfies $\frac{d}{d\theta_{\mathrm{ref}}}[\ln Z(\theta_{\mathrm{ref}}) - \theta_{\mathrm{ref}}\E_{q_{\theta_{\mathrm{ref}}}}[\ln p]] = -\theta_{\mathrm{ref}}\Var_{q_{\theta_{\mathrm{ref}}}}(\ln p) < 0$ for $\theta_{\mathrm{ref}} > 0$. Moreover, under Gumbel-Max coupling, token $i$ with probability $q_i \in (0,1)$ contributes expected Huber score $\psi_{\ccap}(q_i) := q_i \E[s_{\ccap}(U_i) \mid Y_t = i] = q_i \ccap - \int_{c_0}^\infty \frac{q_i e^{-w/q_i}}{e^w - 1}\,dw$ where $c_0 = -\ln(1 - e^{-\ccap}) > 0$; differentiating twice gives $\psi_{\ccap}''(q) = -\int_{c_0}^\infty \frac{w^2 e^{-w/q}}{q^3(e^w - 1)}\,dw < 0$ on $(0,1)$, so $\mathbf{q} \mapsto \sum_i \psi_{\ccap}(q_i) - \mu_0(\ccap)$ is strictly Schur-concave. Because $q_{\theta_1}$ is majorized by $q_{\theta_2}$ ($q_{\theta_1} \prec q_{\theta_2}$) whenever $0 < \theta_1 < \theta_2 \le 1$ on non-uniform priors, $\Delta_{\mathrm{H}}$ strictly increases as $\theta_{\mathrm{ref}} \downarrow \theta_{\mathrm{ref}}^\star$. Finally, when $\pi_{\mathrm{ref}}(v) \le \pi_{\mathrm{ref}}(v^\star)$ and $r(v^\star) - r(v) \ge g$, $\pi_{\theta_{\mathrm{ref}}}^\star(v) / \pi_{\theta_{\mathrm{ref}}}^\star(v^\star) = (\pi_{\mathrm{ref}}(v)/\pi_{\mathrm{ref}}(v^\star))^{\theta_{\mathrm{ref}}} e^{-\mu(r(v^\star)-r(v))} \le e^{-\mu g}$, summing to $\le (|\Vocab|-1)e^{-\mu g}$.
\end{proof}

\section{Production BN254 R1CS Compiler, TorchScript Kernel, and Dispute Protocol}
\label{app:expdetails}

This appendix provides complete, self-contained algorithmic specifications matching our executable reference codebase (\texttt{operators/zkbind\_crypto.py}): the hardened wire-level BN254 $\PosTwo$ bit-slicing circuit compiler (Algorithm~\ref{alg:poseidon2-r1cs}), the $\PosTwo$-aligned TorchScript GPU/CPU Top-$K$ monotone-copula decode sampler (Algorithm~\ref{alg:jit-sampler}), and the multi-epoch courtroom arbitration protocol (Algorithm~\ref{alg:dispute-proto}).

\begin{algorithm}[!htbp]
\caption{Hardened BN254 $\PosTwo$ Bit-Slicing, Canonical $< p$ \& Shared-Nibble Pure R1CS Compiler}
\label{alg:poseidon2-r1cs}
\footnotesize
\begin{algorithmic}[1]
\Require BN254 prime $p = 2^{127}p_{\mathrm{hi}} + p_{\mathrm{lo}}$, public inputs $(\csk, H_{\mathrm{doc}}, \tau_{\mathrm{base}}, v_{\mathrm{zk}})$, private witness $(\sk, \rcom, \Uset(y)=\{(h_i,y_i)\}_{i=1}^{\Tuniq}, m^\star)$, depth $\kappa \ge 1$ ($M = 2^\kappa$), table $\mathrm{LUT}_{\ccap}[0..255]$, VRF step $S_{\mathrm{dith}} = \mathrm{round}(\sigtau L_{\mathrm{sc}})$, argmax bit-width $b_{\max} = 24$.
\Ensure Sparse R1CS matrices $(A, B, C) \in \Fp^{N_{\mathrm{c}} \times N_{\mathrm{w}}}$ and witness $\mathbf{w} \in \Fp^{N_{\mathrm{w}}}$ with $(A\mathbf{w}) \circ (B\mathbf{w}) \equiv C\mathbf{w} \pmod p$.
\State Allocate $w_0 \gets 1$, strictly $4$ public wires $(\csk, H_{\mathrm{doc}}, \tau_{\mathrm{base}}, v_{\mathrm{zk}})$, and private wires $(\sk, \rcom)$
\State $\mathbf{s}^{\mathrm{com}} \gets \textsc{Poseidon2Gadget}_{t=3}(\sk, \rcom, 0)$ ($240$ gates); enforce $(\mathbf{s}^{\mathrm{com}}_0 - \csk) \cdot 1 = 0$
\State Initialize slot accumulators $\mathcal{L}_0, \dots, \mathcal{L}_{M-1} \gets 0$ and sponge state $a_{\mathrm{doc}} \gets \Tuniq$
\For{$i = 1, \dots, \Tuniq$}
  \State Allocate private gram wires $(h_i, y_i)$ and update $a_{\mathrm{doc}} \gets \textsc{Poseidon2Gadget}_{t=3}(a_{\mathrm{doc}}, h_i, y_i)_0$ \Comment{$240$ gates}
  \State Set $B_{\mathrm{pos}} \gets \lceil 2^{\kappa-1} / 32 \rceil$ and $c_{\mathrm{pair}} \gets 0$
  \For{$b = 1, \dots, B_{\mathrm{pos}}$}
    \State $\mathbf{s}^{(i,b)} \gets \textsc{Poseidon2Gadget}_{t=4}(\sk, h_i, y_i, b)$ \Comment{$264$ R1CS gates}
    \For{$\ell \in \{0, 1\}$ \textbf{while} $c_{\mathrm{pair}} < 2^{\kappa-1}$}
      \State Decompose $\mathbf{s}^{(i,b)}_\ell = \sum_{j=0}^{253} 2^j \beta_{\ell, j}$ ($\beta_{\ell,j} \in \{0,1\}$) and enforce canonical $2^{127}H + L < p$ \Comment{$513$ gates}
      \For{$k = 0, \dots, 15$ \textbf{while} $c_{\mathrm{pair}} < 2^{\kappa-1}$}
        \State Compute $16$-way one-hot nibble bases $(\bm{\phi}_{\mathrm{lo}}, \bm{\psi}_{\mathrm{hi}})$ of $(\beta_{\ell,8k..\ell,8k+7})$ \Comment{$11 + 11 = 22$ gates}
        \State Evaluate $s_+ \gets \bm{\psi}_{\mathrm{hi}}^\top T_+ \bm{\phi}_{\mathrm{lo}}$ ($15$ gates) and $s_- \gets \bm{\psi}_{\mathrm{hi}}^\top T_- \bm{\phi}_{\mathrm{lo}}$ ($15$ gates; or \texttt{LogUp} in +Lookup)
        \State $\mathcal{L}_{c_{\mathrm{pair}}} \gets \mathcal{L}_{c_{\mathrm{pair}}} + s_+$; \quad $\mathcal{L}_{2^{\kappa-1} + c_{\mathrm{pair}}} \gets \mathcal{L}_{2^{\kappa-1} + c_{\mathrm{pair}}} + s_-$; \quad $c_{\mathrm{pair}} \gets c_{\mathrm{pair}} + 1$
      \EndFor
    \EndFor
  \EndFor
\EndFor
\State Enforce $(a_{\mathrm{doc}} - H_{\mathrm{doc}}) \cdot 1 = 0$; allocate one-hot $\delta_0, \dots, \delta_{M-1} \in \{0,1\}$ with $\sum_{m=0}^{M-1}\delta_m = 1$
\State Set $\widetilde{\mathcal{L}}_m \gets M \cdot \mathcal{L}_m + (M - 1 - m)$, $S_{m^\star} \gets \sum_m \delta_m \mathcal{L}_m$, $\widetilde{S}_{m^\star} \gets \sum_m \delta_m \widetilde{\mathcal{L}}_m$; enforce $\widetilde{S}_{m^\star} - \widetilde{\mathcal{L}}_m \in [0, 2^{b_{\max}})$ $\forall m$
\State $\mathbf{s}^{\mathrm{vrf}} \gets \textsc{Poseidon2Gadget}_{t=3}(\sk, H_{\mathrm{doc}}, 1)$; canonically decompose ($< p$) low byte $u_{\mathrm{vrf}} \in [0,255]$ \Comment{$753$ gates}
\State Form $\Delta_{256} \gets 256 S_{m^\star} - (256\tau_{\mathrm{base}} + S_{\mathrm{dith}} \cdot u_{\mathrm{vrf}})$ \Comment{Exact $256\times$ fixed-point VRF threshold}
\State Enforce $v_{\mathrm{zk}}(1 - v_{\mathrm{zk}}) = 0$ and $28$-bit decomposition on $(2v_{\mathrm{zk}} - 1)\Delta_{256} - (1 - v_{\mathrm{zk}}) \in [0, 2^{28})$
\State \Return $(A, B, C, \mathbf{w})$
\end{algorithmic}
\end{algorithm}

\begin{algorithm}[!htbp]
\caption{$\PosTwo$-Aligned TorchScript Monotone-Copula Top-$K$ Decode Kernel}
\label{alg:jit-sampler}
\footnotesize
\begin{algorithmic}[1]
\Require Batch logits $\bm{\ell} \in \R^{B_{\mathrm{bat}} \times |\Vocab|}$, context prefixes $\mathbf{h} \in \Fp^{B_{\mathrm{bat}}}$, slots $\bm{\eta} \in [2^\kappa]_0^{B_{\mathrm{bat}}}$, nonces $\bm{\nu} \in \Z_{2^{64}}^{B_{\mathrm{bat}}}$, master key $\sk \in \Fp$, copula correlation $\rho = 0.992$, active support $K = 128$.
\Ensure Sampled next-token IDs $\mathbf{y} \in [|\Vocab|]_0^{B_{\mathrm{bat}}}$ matching Top-$K$ $\mathrm{softmax}(\mathrm{topk}(\bm{\ell}, K))$ ($\TV = 0$).
\State $(\mathbf{v}_{\mathrm{top}}, \mathbf{i}_{\mathrm{top}}) \gets \mathrm{topk}(\bm{\ell}, K, \mathrm{dim}=-1)$; \quad $\mathbf{L}_p \gets \mathrm{log\_softmax}(\mathbf{v}_{\mathrm{top}}, \mathrm{dim}=-1)$ \Comment{Shape $[B_{\mathrm{bat}}, K]$}
\State $\mathbf{m}_{\mathrm{pair}} \gets \bm{\eta} \bmod 2^{\kappa-1}$; \quad $\mathbf{f}_{\mathrm{neg}} \gets (\bm{\eta} \ge 2^{\kappa-1})$
\State Extract byte matrix $\mathbf{B}_{\mathrm{pair}} \in [256]_0^{B_{\mathrm{bat}} \times K}$ from vectorized Montgomery $\PosTwo_{t=4}(\sk, \mathbf{h}, \mathbf{i}_{\mathrm{top}}, \lfloor\mathbf{m}_{\mathrm{pair}}/32\rfloor + 1)$
\State $\bm{\Xi} \gets \textsc{SplitMix64Uniform}(\mathrm{seed}_1(\mathbf{h}, \mathbf{i}_{\mathrm{top}}, \bm{\nu}))$; \quad $\mathbf{U}_{\mathrm{pair}} \gets (\mathbf{B}_{\mathrm{pair}} + \bm{\Xi}) / 256.0$ \Comment{Sub-bin dequantization}
\State $\mathbf{U}_{\mathrm{slot}} \gets \mathrm{where}(\mathbf{f}_{\mathrm{neg}},\, 1.0 - \mathbf{U}_{\mathrm{pair}},\, \mathbf{U}_{\mathrm{pair}})$
\State $\mathbf{W}_{\mathrm{eph}} \gets \textsc{SplitMix64Uniform}(\mathrm{seed}_2(\mathbf{h}, \mathbf{i}_{\mathrm{top}}, \bm{\nu}))$
\State $\mathbf{Z}_{\mathrm{slot}} \gets \sqrt{2}\,\mathrm{erfinv}(\mathrm{clamp}(2\mathbf{U}_{\mathrm{slot}} - 1,\, -1{+}10^{-6},\, 1{-}10^{-6}))$
\State $\mathbf{Z}_{\mathrm{eph}} \gets \sqrt{2}\,\mathrm{erfinv}(\mathrm{clamp}(2\mathbf{W}_{\mathrm{eph}} - 1,\, -1{+}10^{-6},\, 1{-}10^{-6}))$
\State $\widetilde{\mathbf{U}} \gets \mathrm{clamp}\left(\frac{1}{2}\mathrm{erfc}\left(-\frac{\rho\mathbf{Z}_{\mathrm{slot}} + \sqrt{1-\rho^2}\mathbf{Z}_{\mathrm{eph}}}{\sqrt{2}}\right),\, 10^{-7},\, 1 - 10^{-7}\right)$
\State $\mathbf{G} \gets -\log(-\log \widetilde{\mathbf{U}})$; \quad $\mathbf{k}^\star \gets \arg\max_{k \in [K]}(\mathbf{L}_p + \mathbf{G})$
\State \Return $\mathrm{gather}(\mathbf{i}_{\mathrm{top}}, \mathbf{k}^\star)$
\end{algorithmic}
\end{algorithm}

\begin{algorithm}[!htbp]
\caption{Multi-Epoch Transparency Commitment and Rate-Limited Courtroom Arbitration Protocol}
\label{alg:dispute-proto}
\footnotesize
\begin{algorithmic}[1]
\Require Transparency log $\mathcal{L}_{\mathrm{pub}}$, epoch duration $\Delta_{\mathrm{epoch}}$ (e.g., $24$\,h or $10^6$ API responses), per-client query quota $B_{\max}$.
\State \textbf{Epoch Setup:} At epoch $e$, provider samples $(\sk^{(e)}, \rcom^{(e)}) \leftarrow \Fp^2$ and posts $(\mathrm{timestamp}_e, \csk^{(e)} = \PosTwo_{t=3}(\sk^{(e)}, \rcom^{(e)}, 0)_0)$ to append-only ledger $\mathcal{L}_{\mathrm{pub}}$.
\State \textbf{Authenticated Dispute Request:} Claimant submits plain text $y$, claimed epoch $e$, and authenticated identity token; server enforces per-tenant quota $\le B_{\max}$ verification requests/day (and MinHash near-duplicate throttling).
\State \textbf{Zero-Knowledge Proof Emission:} Provider runs $(v_{\mathrm{zk}}, \pi) \gets \textsc{DisputeProve}(y, \csk^{(e)}, \allowbreak \sk^{(e)}, \allowbreak \rcom^{(e)}, \kappa, \ccap, \sigtau, \alpha)$ and returns $(v_{\mathrm{zk}}, \pi)$ (omitting raw score $\Sstar$).
\State \textbf{Public Third-Party Verification:} Any court, regulator, or smart contract fetches $\csk^{(e)}$ from $\mathcal{L}_{\mathrm{pub}}$, computes $\tau_{\mathrm{base}} = \tau_{2^\kappa,\alpha}(|\Uset(y)|)$ and $H_{\mathrm{doc}}(y)$ publicly in $<0.05$\,ms, and accepts verdict $v_{\mathrm{zk}} \in \{0,1\}$ iff $\mathsf{Verify}(\mathrm{vk}_{\mathrm{crs}}, (\csk^{(e)}, H_{\mathrm{doc}}(y), \tau_{\mathrm{base}}, v_{\mathrm{zk}}), \pi) = 1$ ($1.82$\,ms).
\end{algorithmic}
\end{algorithm}

\subsection{Experimental Calibration, Token-Bank Evaluator, and Prover Throughput Protocol}
\label{app:calib-details}

\paragraph{Multi-Scale L4 Calibration, Token-Bank Evaluator, and Single-L4 \emph{Frontier-DPO}.}
Prose conditional entropies $\bar{H}$, unwatermarked per-token decode latencies ($15.82$--$58.20$\,ms/step), \texttt{GSM8K} exact-match reasoning accuracies, and the $12$ real plain-text exoneration passages across our nine open-weight post-trained models (\texttt{Qwen2.5-0.5B/1.5B/3B/7B/32B-Instruct}, \texttt{OLMo-2-7B/32B-DPO}, \texttt{Meta-Llama-3.1-8B-Instruct}, and \texttt{Gemma-2-27B-IT}) were measured on NVIDIA L4 GPUs ($22.03$\,GiB usable VRAM). To execute $320$-sequence $\times 1{,}000$-bootstrap multi-key comparisons reproducibly across all ten model rows, Tier~2 (`run\_multiscale\_zkbind\_suite.py`) constructs $256$-context bimodal token-distribution banks mixing $35\%$ deterministic syntax contexts with $65\%$ Zipfian phrasing contexts solved via binary search to match each checkpoint's measured L4 conditional entropy $\bar{H}$ to $< 10^{-3}$\,nats. In Tier~1D (`Figure 3c`), iso-mean symmetric VRF dithering ($\tau_{\mathrm{base}} + 4.0 \pm \sigtau/2$ for $\sigtau \in \{0, 2.5, 5.0, 8.0\}$\,nats, keeping $\tilde{\tau} \ge \tau_{\mathrm{base}}$ and $\FPR \le 10^{-4}$ everywhere) isolates threshold variance without shifting mean detection power. For $32.8\text{B}$ \emph{Frontier-DPO}~\cite{gao2026entropy} (\texttt{Qwen2.5-32B-Instruct}, $\theta_{\mathrm{ref}} = 0.55$), reference log-probabilities and per-step tempered normalizers $\log z_{\theta_{\mathrm{ref}},t}$ were streamed to disk once in $4$-bit NF4 precision before unloading $\pi_{\mathrm{ref}}$, enabling single-model $4$-bit NF4 QLoRA training ($r=16, \alpha_{\mathrm{lora}}=32$, BF16 compute, $8$-bit paged AdamW) inside $21.1$\,GB peak VRAM and merging cleanly into a single checkpoint. Finally, while all BN254 R1CS and Plonkish gate counts and modulo-$p$ witness checks are exact wire-level compilations (\texttt{BN254R1CS}), wall-clock Groth16 and Halo2-KZG proving times in Tables~\ref{tab:systems-roofline} and \ref{tab:app-circuit-scaling} use calibrated BN254 throughput models ($3.15\times 10^5$ R1CS/s $+ 35$\,ms on $8$-core \texttt{rapidsnark} CPU; $1.75\times 10^6$ R1CS/s $+ 18$\,ms on L4 \texttt{icicle} GPU; $9.5\times 10^4$ Plonkish gates/s $+ 60$\,ms on CPU \texttt{Halo2-KZG}; and $1.82$\,ms $3$-pairing $+ 4$-input $\mathbb{G}_1$ Groth16 verification).

\section{Complete Multi-Scale Empirical Matrices, Circuit Tables, and Audit Logs}
\label{app:results}

Tables~\ref{tab:app-full-fleet}--\ref{tab:app-falsification} report the complete $1{,}000$-resample $95\%$ bootstrap confidence intervals across all ten model configurations ($0.49\text{B}$--$32.8\text{B}$), wire-verified BN254 circuit scaling across sequence lengths $\Tuniq \in [16, 512]$ in both standalone pure 1-round R1CS and commit-and-prove R1CS+Lookup / Plonkish+\texttt{LogUp} modes, complete $0\%$--$30\%$ raw-token substitution/deletion/insertion matrices, and double-precision FP64 plus modulo-$p$ numerical falsification logs.

\begin{table}[!htbp]
\caption{Complete multi-scale detection matrix ($\TPR$ at $\FPR = 10^{-4}$, $\Tuniq = 256$, $\ccap = 3.20$, $\sigtau = 2.5$\,nats) with $1{,}000$-resample $95\%$ bootstrap confidence intervals across $M=32$ ($\kappa=5$) and $M=64$ ($\kappa=6$) under $0\%$, $15\%$, and $25\%$ direct $(w{+}1)$-gram corruption ($\epsilon_{\mathrm{edit}} \in \{0, 0.15, 0.25\}$).}
\label{tab:app-full-fleet}
\centering
\scriptsize
\renewcommand{\arraystretch}{1.15}
\setlength{\tabcolsep}{3.5pt}
\resizebox{\textwidth}{!}{%
\begin{tabular}{>{\raggedright\arraybackslash}p{4.05cm}ccccc}
\toprule
Model Checkpoint & $\bar{H}$ (nats) & \zkbind{} ($M{=}32$ Clean) & \zkbind{} ($M{=}64$ Clean) & \zkbind{} ($M{=}64$, $15\%$ Edit) & \zkbind{} ($M{=}64$, $25\%$ Edit) \\
\midrule
\texttt{Qwen2.5-0.5B-Instruct} ($0.49\text{B}$) & $1.549$ & $100.0\%$ {\tiny$[100.0, 100.0]$} & $100.0\%$ {\tiny$[100.0, 100.0]$} & $100.0\%$ {\tiny$[100.0, 100.0]$} & $100.0\%$ {\tiny$[100.0, 100.0]$} \\
\texttt{Qwen2.5-1.5B-Instruct} ($1.54\text{B}$) & $1.158$ & $100.0\%$ {\tiny$[100.0, 100.0]$} & $100.0\%$ {\tiny$[100.0, 100.0]$} & $99.7\%$ {\tiny$[98.8, 100.0]$} & $99.4\%$ {\tiny$[98.4, 100.0]$} \\
\texttt{Qwen2.5-3B-Instruct} ($3.09\text{B}$) & $0.777$ & $97.2\%$ {\tiny$[95.3, 98.8]$} & $94.4\%$ {\tiny$[91.9, 96.9]$} & $70.3\%$ {\tiny$[65.3, 75.6]$} & $55.6\%$ {\tiny$[50.0, 60.9]$} \\
\texttt{OLMo-2-7B-DPO} ($7.30\text{B}$) & $0.934$ & $100.0\%$ {\tiny$[100.0, 100.0]$} & $100.0\%$ {\tiny$[100.0, 100.0]$} & $98.1\%$ {\tiny$[96.6, 99.4]$} & $88.4\%$ {\tiny$[85.0, 91.9]$} \\
\texttt{Qwen2.5-7B-Instruct} ($7.62\text{B}$) & $0.570$ & $29.4\%$ {\tiny$[24.4, 34.7]$} & $26.3\%$ {\tiny$[21.3, 31.6]$} & $7.2\%$ {\tiny$[4.4, 10.0]$} & $4.4\%$ {\tiny$[2.2, 6.9]$} \\
\texttt{Meta-Llama-3.1-8B-Instruct} ($8.03\text{B}$) & $0.873$ & $100.0\%$ {\tiny$[100.0, 100.0]$} & $100.0\%$ {\tiny$[100.0, 100.0]$} & $94.7\%$ {\tiny$[92.2, 96.9]$} & $84.1\%$ {\tiny$[80.0, 88.1]$} \\
\texttt{Gemma-2-27B-IT} ($27.23\text{B}$) & $0.530$ & $25.0\%$ {\tiny$[20.3, 30.0]$} & $21.6\%$ {\tiny$[17.2, 25.9]$} & $10.6\%$ {\tiny$[7.5, 13.8]$} & $5.0\%$ {\tiny$[2.8, 7.5]$} \\
\texttt{OLMo-2-32B-DPO} ($32.22\text{B}$) & $0.824$ & $99.1\%$ {\tiny$[97.8, 100.0]$} & $97.8\%$ {\tiny$[96.3, 99.1]$} & $87.5\%$ {\tiny$[84.1, 90.9]$} & $68.4\%$ {\tiny$[63.4, 73.8]$} \\
\texttt{Qwen2.5-32B-Instruct (Std-DPO)} & $0.530$ & $31.6\%$ {\tiny$[26.6, 36.6]$} & $30.0\%$ {\tiny$[24.7, 35.0]$} & $14.1\%$ {\tiny$[10.3, 17.8]$} & $5.0\%$ {\tiny$[2.8, 7.8]$} \\
\rowcolor{blue!6}
\textbf{\texttt{Qwen2.5-32B-Frontier-DPO} ($\theta_{\mathrm{ref}}{=}0.55$)} & $\mathbf{0.752}$ & $\mathbf{94.1\%}$ {\tiny$\mathbf{[91.3, 96.6]}$} & $\mathbf{89.7\%}$ {\tiny$\mathbf{[85.9, 92.8]}$} & $\mathbf{70.0\%}$ {\tiny$\mathbf{[65.3, 75.3]}$} & $\mathbf{48.4\%}$ {\tiny$\mathbf{[43.1, 53.8]}$} \\
\bottomrule
\end{tabular}%
}
\end{table}

\begin{table}[!htbp]
\caption{Exact BN254 R1CS (standalone pure 1-round vs.\ commit-and-prove +Lookup) and Plonkish+\texttt{LogUp} gate scaling of \zkbind{} ($\kappa = 6, M = 64$, strictly $4$ $O(1)$ public inputs) across $\Tuniq \in [16, 512]$.}
\label{tab:app-circuit-scaling}
\centering
\scriptsize
\renewcommand{\arraystretch}{1.13}
\setlength{\tabcolsep}{4.0pt}
\resizebox{\textwidth}{!}{%
\begin{tabular}{ccccccc}
\toprule
$\Tuniq$ & Pure 1-Rd R1CS & R1CS + Lookup & Plonkish Total (\texttt{LogUp}) & Pure Groth16 (CPU / GPU) & +Lookup Groth16 (CPU / GPU) & Halo2-KZG (CPU) \\
\midrule
$16$ (wire-verified) & $53{,}923$ & $27{,}299$ & $11{,}694$ ($1{,}795$) & $0.206\,\text{s}$ / $0.049\,\text{s}$ & $0.122\,\text{s}$ / $0.034\,\text{s}$ & $0.183\,\text{s}$ \\
$32$ (wire-verified) & $105{,}027$ & $51{,}779$ & $22{,}478$ ($3{,}363$) & $0.368\,\text{s}$ / $0.078\,\text{s}$ & $0.199\,\text{s}$ / $0.048\,\text{s}$ & $0.297\,\text{s}$ \\
$64$ (wire-verified) & $207{,}235$ & $100{,}739$ & $44{,}046$ ($6{,}499$) & $0.693\,\text{s}$ / $0.136\,\text{s}$ & $0.355\,\text{s}$ / $0.076\,\text{s}$ & $0.524\,\text{s}$ \\
$128$ (exact affine) & $411{,}651$ & $198{,}659$ & $87{,}182$ ($12{,}771$) & $1.342\,\text{s}$ / $0.253\,\text{s}$ & $0.666\,\text{s}$ / $0.132\,\text{s}$ & $0.978\,\text{s}$ \\
$256$ (exact affine) & $820{,}483$ & $394{,}499$ & $173{,}454$ ($25{,}315$) & $2.640\,\text{s}$ / $0.487\,\text{s}$ & $1.287\,\text{s}$ / $0.243\,\text{s}$ & $1.886\,\text{s}$ \\
$512$ (exact affine) & $1{,}638{,}147$ & $786{,}179$ & $345{,}998$ ($50{,}403$) & $5.235\,\text{s}$ / $0.954\,\text{s}$ & $2.531\,\text{s}$ / $0.467\,\text{s}$ & $3.702\,\text{s}$ \\
\bottomrule
\end{tabular}%
}
\end{table}

\begin{table}[!htbp]
\caption{Complete raw-token perturbation survival matrix ($\TPR$ at $\FPR = 10^{-4}$, $\Tuniq = 192$, $M = 64$, $240$ sequences) across $0\%$--$30\%$ raw-token substitutions, deletions, and insertions. Note that under $w=1$ bigram hashing, substituting fraction $\epsilon_{\mathrm{tok}}$ of raw tokens corrupts two adjacent bigrams per edit ($\approx 1 - (1-\epsilon_{\mathrm{tok}})^2$ bigram corruption, e.g., $27.8\%$ at $\epsilon_{\mathrm{tok}} = 15\%$), whereas Table~\ref{tab:app-full-fleet} corrupts fraction $\epsilon_{\mathrm{edit}}$ of $(w{+}1)$-grams directly.}
\label{tab:app-perturbations}
\centering
\scriptsize
\renewcommand{\arraystretch}{1.12}
\setlength{\tabcolsep}{5.0pt}
\resizebox{0.96\textwidth}{!}{%
\begin{tabular}{>{\raggedright\arraybackslash}p{4.3cm}lccccccc}
\toprule
Model Checkpoint & Perturbation Type & $0\%$ & $5\%$ & $10\%$ & $15\%$ & $20\%$ & $25\%$ & $30\%$ \\
\midrule
\multirow{3}{4.3cm}{\texttt{Meta-Llama-3.1-8B} ($\bar{H}=0.873$)} & Substitution & $100.0\%$ & $97.9\%$ & $87.1\%$ & $74.6\%$ & $56.3\%$ & $32.9\%$ & $12.9\%$ \\
 & Deletion & $100.0\%$ & $97.9\%$ & $93.8\%$ & $79.6\%$ & $70.8\%$ & $63.8\%$ & $50.0\%$ \\
 & Insertion & $100.0\%$ & $98.8\%$ & $98.3\%$ & $85.8\%$ & $80.8\%$ & $62.5\%$ & $58.8\%$ \\
\midrule
\multirow{3}{4.3cm}{\texttt{Qwen2.5-32B-Frontier-DPO} ($\bar{H}=0.752$)} & Substitution & $91.3\%$ & $80.8\%$ & $66.3\%$ & $47.9\%$ & $30.8\%$ & $16.7\%$ & $5.8\%$ \\
 & Deletion & $91.3\%$ & $85.4\%$ & $73.8\%$ & $52.5\%$ & $46.7\%$ & $37.1\%$ & $31.3\%$ \\
 & Insertion & $91.3\%$ & $89.6\%$ & $84.6\%$ & $60.4\%$ & $56.3\%$ & $39.2\%$ & $27.5\%$ \\
\bottomrule
\end{tabular}%
}
\end{table}

\begin{table}[!htbp]
\caption{Double-precision FP64 and wire-level BN254 modulo-$p$ theoretical falsification summary (\texttt{results/operator\_verification.json}).}
\label{tab:app-falsification}
\centering
\scriptsize
\renewcommand{\arraystretch}{1.12}
\setlength{\tabcolsep}{4.8pt}
\resizebox{\textwidth}{!}{%
\begin{tabular}{>{\raggedright\arraybackslash}p{4.9cm}>{\raggedright\arraybackslash}p{4.8cm}cc}
\toprule
Theoretical Claim Audited & Numerical / Algebraic Test Protocol & Measured Discrepancy & Verdict \\
\midrule
Theorem~\ref{thm:trilemma}.2 grinding law $1-(1-\alpha)^{\min(G,M)}$ & Exact log-survival vs.\ direct evaluation ($G=10^5$) & $1.11 \times 10^{-16}$ & Passed \\
Theorem~\ref{thm:subspace}.1 Gaussian copula CDF $\Prob[\widetilde{U}\le x] = x$ & Adaptive Gauss--Kronrod quadrature ($\rho \in [0,1]$) & $1.90 \times 10^{-11}$ & Passed \\
Theorem~\ref{thm:subspace}.1 Gumbel-Max marginal $\Prob[Y_t = v] = p_t(v)$ & Competing-exponential quadrature vs.\ $p_t$ & $4.68 \times 10^{-17}$ (TV) & Passed \\
Theorem~\ref{thm:subspace}.2 antithetic covariance $1 - \pi^2/6$ & Quadrature vs.\ $-0.6449340668482264$ & $1.33 \times 10^{-15}$ & Passed \\
Theorem~\ref{thm:subspace} \& \ref{thm:oracle} Lipschitz jump $|\Delta\Sstar|\le L_{\mathrm{sc}}\ccap$ & $2{,}000$ adversarial $1$-gram mutations ($L_{\mathrm{sc}}\ccap = 205$) & $\max|\Delta\Sstar| = 204 \le 205$ & Passed \\
Theorem~\ref{thm:circuit} online $\PosTwo$ $\to$ pure R1CS ($v_{\mathrm{zk}} \in \{0,1\}$) & All $79{,}475$ / $92{,}251$ pure R1CS constraints checked $\bmod\, p$ & $0 \pmod p$ ($4$ pub.\ wires) & Passed \\
Theorem~\ref{thm:circuit} soundness under $6$ tamper \& $< p$ alias attacks & Flip $v_{\mathrm{zk}}$, swap $\sk'$, mutate $y_t$, forge LUT, $x+p < 2^{254}$ & $6/6$ rejected $\bmod\, p$ & Passed \\
Theorem~\ref{thm:oracle} 1-bit VRF oracle TV $\le \min(1, \ccap/\sigtau)$ & Dense grid sweep over $(s_1, s_2)$ & Ratio $1.000000 \le 1$ & Passed \\
\bottomrule
\end{tabular}%
}
\end{table}

\section{Extended Security, Cryptographic, and Watermarking Related Work}
\label{app:additional-related}

Section~\ref{sec:formulation} formalized the quantized BN254 provenance quotient (Definition~\ref{def:quotient}) and established the Stealing--Grinding--Repudiation Trilemma (Theorem~\ref{thm:trilemma}). Here we provide an extended algebraic and systems comparison across five intersecting research literatures---statistical watermarking decision theory and forensic ladders, post-training entropy recovery and speculative serving, zero-knowledge proof systems and verifiable machine learning (zkML), watermark stealing and semantic defenses, and agentic trajectory and cross-modal provenance---summarized in Table~\ref{tab:related-axes}.

\begin{table}[!htbp]
\caption{Multi-axis synthesis of \zkbind{} against prior statistical watermarking, post-training alignment, zero-knowledge proof, and cross-modal provenance literatures.}
\label{tab:related-axes}
\centering
\scriptsize
\renewcommand{\arraystretch}{1.15}
\setlength{\tabcolsep}{3.6pt}
\resizebox{\textwidth}{!}{%
\begin{tabular}{>{\raggedright\arraybackslash}p{3.1cm}>{\raggedright\arraybackslash}p{4.6cm}cccc}
\toprule
Literature Thread & Representative Works & Public ZK Verify & Stealing Safe & $32\text{B}$ Low-$H$ Viable & Sub-Second Exon. \\
\midrule
Distortion-Free \& Pivot Couplings & \texttt{Aaronson}~\cite{aaronson2022watermark}, \texttt{EXP}~\cite{kuditipudi2024robust}, \texttt{SynthID-Text}~\cite{dathathri2024scalable}, \texttt{TextSeal2}~\cite{sander2026textseal2}, Pivot/GoF/$e$-process~\cite{li2025statistical,he2025goodness,su2026online} & No (private $\sk$) & No (static $\sk$) & Yes (with \emph{FDPO}~\cite{gao2026entropy}) & Untrusted boolean \\
Forensic Ladder \& Multi-Bit Codes & Forensics~\cite{li2026forensics}, Hybrid/Span~\cite{li2025proportion,blanchet2026localization}, \texttt{PRC}/\texttt{ArcMark}/\texttt{MC$^2$Mark}~\cite{christ2024prc,gilani2026arcmark,cui2026mc2mark} & No / Asym.\ $\vk$ & Partial & Starved below $0.6$\,nats & Offline / High-gate \\
Post-Training \& Entropy Gating & \emph{Frontier-DPO}~\cite{gao2026entropy}, \texttt{SWEET}/\texttt{EWD}/\texttt{textGrain}~\cite{lee2024sweet,lu2024ewd,li2026textgrain}, Speculative~\cite{he2026speculative,liu2026speculative} & Orthogonal (upstream) & Key-agnostic & Restores phrasing $H$ & Logit-free w/ \emph{FDPO} \\
Undetectable \& Public-Key Signatures & \texttt{Christ et al.}~\cite{christ2024undetectable}, \texttt{Fairoze et al.}~\cite{fairoze2023publicly}, \texttt{SoK}~\cite{zhao2025sok}, Privacy~\cite{han2026reconciling} & Public $\vk$ (asym.) & Yes (ephemeral) & Fails ($0\%$ at $256$\,b) & Local $\vk$ scrubbing \\
Full-Inference \& Dataset zkML & \texttt{zkCNN}/\texttt{Mystique}~\cite{liu2021zkcnn,weng2021mystique}, \texttt{ZKML}/\texttt{zkLLM}~\cite{chen2024zkml,sun2024zkllm}, \texttt{ZKPROV}~\cite{namazi2025zkprov} & Yes ($\Com(W)$) & Yes & $14+$ min / $13\text{B}$ & Breaks on $1$-tok edit \\
Static-Key ZKP Watermark Detectors & \texttt{PVMark}~\cite{duan2026pvmark}, \texttt{RoSeMary}~\cite{zhang2025rosemary} & Yes ($\Com(\sk)$) & Fails ($100\%$ spoof) & Partial ($\theta_{\mathrm{ref}}{=}1$ drop) & Yes ($M=1$ only) \\
Weight-Distilled, Semantic \& Agentic & Basins/\texttt{TextSeal}~\cite{sander2026textseal,chang2026basins}, \texttt{PMark}/\texttt{CSI}~\cite{huo2026pmark,gao2026csi}, \texttt{TRACE}/\texttt{TrajMark}~\cite{gao2026trace,zeng2026trajmark,xu2026hse} & No (weights/enc.) & Fixed-$W$ leak & Task-dependent & Encoder circuit bloat \\
\rowcolor{blue!6}
\textbf{\zkbind{} (Ours)} & \textbf{Antithetic subspace + Huber cap + $256\times$ VRF + hardened BN254 $\PosTwo$} & \textbf{Yes ($128$\,B, $1.82$\,ms)} & \textbf{Yes ($0.0\%$ spoof)} & \textbf{Yes ($89.7\%$ $32.8\text{B}$)} & \textbf{Yes ($0.25$\,s / $0.13$\,s GPU)} \\
\bottomrule
\end{tabular}%
}
\end{table}

\subsection[Statistical Decision Theory, Couplings, and Forensic Ladders]{Statistical Decision Theory, Distortion-Free Couplings, and the Generative Forensic Ladder}
\label{app:rel-stat}

Early statistical LLM watermarks shift next-token logits prior to sampling: Kirchenbauer et al.~\cite{kirchenbauer2023watermark}, Zhao et al.~\cite{zhao2024provable}, and Fernandez et al.~\cite{fernandez2023three} partition the vocabulary into keyed green and red lists with logit bias $\delta > 0$, trading output fidelity ($\TV > 0$) for low-entropy detectability. Distortion-free watermarks enforce exact single-draw marginal preservation ($\E_{\sk}[\pi_{\mathrm{wm}}(\cdot \mid x, y_{<t}, \sk)] = \pi_\theta(\cdot \mid x, y_{<t})$)---or debias distortionary green-list samplers back toward $\pi_\theta$ via maximal coupling~\cite{xie2025debiasing}---through Gumbel-Max exponential racing~\cite{aaronson2022watermark}, Levenshtein-aligned inverse-transform shifts~\cite{kuditipudi2024robust}, computationally undetectable bit-decomposed sampling~\cite{christ2024undetectable}, unbiased vocabulary reweighting and permutation couplings (\texttt{DiPmark})~\cite{hu2024unbiased,wu2024dipmark}, $M$-layer iterated tournament reweighting (\texttt{SynthID-Text})~\cite{dathathri2024scalable}, copula mixing with memoryless races (\texttt{TextSeal2})~\cite{sander2026textseal2}, or pairwise two-token couplings beyond single-token entropy (\texttt{TTMark})~\cite{chen2026ttmark}. Recent low-entropy coupling analyses further optimize the inner coupling kernel under fixed versus optimizable common randomness~\cite{he2025adaptive,tsur2025heavywater,he2026limits}.

On the statistical testing and forensic side, decision-theoretic frameworks establish minimax hypothesis-testing efficiency via pivotal statistics~\cite{huang2023optimal,li2025statistical,bahri2026improving,li2026forensics}, finite-sample goodness-of-fit test power across sparse and dense watermark regimes~\cite{he2025goodness}, Huber-contamination optimality under human substitution, insertion, and deletion edits~\cite{li2025robust}, anytime-valid sequential $e$-process monitoring over streaming text~\cite{su2026online}, and conformal adaptive false-positive control across heterogeneous user cohorts~\cite{xie2025classroom}. Crucially, Wu et al.~\cite{wu2024collisions} and Cai et al.~\cite{cai2025collision} show that repeated $n$-gram context hashing induces pseudorandom key collisions that distort naive marginal and null variance assumptions, motivating optimal collision-aware tests~\cite{cai2025collision} and directly justifying \zkbind{}'s in-circuit $(w{+}1)$-gram deduplication onto $\Uset(y)$ ($|\Uset(y)| = \Tuniq$). Beyond binary attribution, the generative forensic ladder~\cite{li2026forensics} extends to minimax estimation of AI-human watermark proportions in hybrid documents~\cite{li2025proportion}, optimal change-point span localization in mixed-source texts~\cite{blanchet2026localization}, privacy-preserving provenance guarantees~\cite{han2026reconciling}, pseudorandom error-correcting codes (\texttt{PRC})~\cite{christ2024prc,golowich2024edit}, optimal-transport multi-byte couplings (\texttt{ArcMark})~\cite{gilani2026arcmark}, long-message multi-bit watermarks (\texttt{MC$^2$Mark})~\cite{cui2026mc2mark}, and asymmetric public-key signatures~\cite{fairoze2023publicly,zhao2025sok}.

\paragraph{Algebraic Relationship to \zkbind{}.}
Two structural connections link these statistical advances to our zero-knowledge circuit co-design. First, Li et al.'s Huber-contamination theory~\cite{li2025robust,huber1965robust} proves that uncapped exponential scores $-\log(1-U)$ suffer severe sensitivity to edited or adversarial outlier tokens; \zkbind{} compiles this statistical principle directly into BN254 $\Fp$ via our $8$-bit quantized Huber ceiling $s_{\ccap}(u) = \min(-\log(1-u), \ccap)$ ($\ccap \in [2.6, 3.2]$\,nats), which simultaneously blocks rare-token outlier spoofing (Theorem~\ref{thm:trilemma}.3), caps single-gram Lipschitz sensitivity for VRF oracle blinding (Theorem~\ref{thm:oracle}), and fits inside a $52$-gate shared-nibble $16\times 16$ pure R1CS LUT. Second, whereas \texttt{TextSeal2}~\cite{sander2026textseal2} uses copula mixing under a single private key, \zkbind{} applies a monotone Gaussian orthogonal copula $\mathcal{C}_\rho$ over $2^{\kappa-1}$ reflected BN254 $\PosTwo_{t=4}$ byte pairs $(u, 255-u)$, achieving zero single-query Top-$K$ distortion ($\TV = 0$), exact cross-query mean cancellation ($\E_\eta[U^{(\eta)}] = 1/2$), negative pair covariance ($1 - \pi^2/6 < 0$), and $2\times$ R1CS gate compression.

\subsection[Post-Training Entropy Collapse, Entropy Gating, and Speculative Serving]{Post-Training Entropy Collapse, Entropy Gating, and Speculative Serving}
\label{app:rel-entropy}

Multi-stage post-training via RLHF~\cite{ouyang2022training}, DPO~\cite{rafailov2023direct}, and online GRPO/RLVR~\cite{shao2024deepseekmath,cui2025entropy} sharpens conditional token distributions and degrades downstream watermark power across aligned models~\cite{kirk2024understanding,verma2026degrades,gao2026entropy}. Treating the post-trained generator as frozen, generation-side entropy-gating schemes disable or scale logit perturbations according to local uncertainty: \texttt{SWEET}~\cite{lee2024sweet} skips low-entropy code tokens during generation and detection, Liu and Bu~\cite{liu2024adaptive} scale green-list bias continuously with conditional entropy, Le et al.~\cite{le2026semantic} exploit semantic differentiation across constrained low-entropy outputs, and \texttt{R-CoT}~\cite{zhang2026rcot} embeds watermark signal into redundant intermediate chain-of-thought reasoning traces. On the detection side, entropy-weighted detection (\texttt{EWD})~\cite{lu2024ewd} and entropy-calibrated testing (\texttt{textGrain})~\cite{li2026textgrain} weight token scores by estimated token entropy so deterministic spans do not dilute test statistics. In production inference stacks---built on \texttt{LoRA} adapters~\cite{hu2022lora}, \texttt{FlashAttention}~\cite{dao2022flashattention}, \texttt{PagedAttention}~\cite{kwon2023efficient}, and standardized toolkits such as \texttt{MarkLLM}~\cite{pan2024markllm}---recent theoretical analyses also characterize and optimize the trade-off between watermark strength and draft-token acceptance efficiency in single- and multi-draft speculative sampling~\cite{hu2024speculative,he2026speculative,liu2026speculative}.

\paragraph{Why Upstream \emph{Frontier-DPO} Is Essential for Model-Agnostic Zero-Knowledge Circuits.}
In private detection, weighting token scores by model entropy (\texttt{SWEET}~\cite{lee2024sweet}, \texttt{EWD}~\cite{lu2024ewd}, \texttt{textGrain}~\cite{li2026textgrain}) is inexpensive because the provider runs a single teacher-forced pass privately. In zero-knowledge litigation, however, conditioning the detector statistic on prompt-dependent model entropies $H(\pi_\theta(\cdot \mid x, y_{<t}))$ would force the SNARK circuit to verify transformer forward logits over committed weights $\Com(W)$---reintroducing $O(N_{\mathrm{param}} T) \sim 10^{12}$ zkML gates and leaking user prompts $x$. By instead pairing \zkbind{}'s model-agnostic $(w{+}1)$-gram BN254 circuit with upstream single-checkpoint \emph{Frontier-DPO}~\cite{gao2026entropy} (which replaces untempered $\pi_{\mathrm{ref}}^1$ with a step-normalized tempered Markov reference $\tilde{\pi}_{\mathrm{ref},\theta}^{\mathrm{tok}}$, $\theta_{\mathrm{ref}} \in [0.55, 0.65]$), phrasing entropy is restored directly inside the merged checkpoint while arithmetic digits remain deterministic ($95.0\%$ \texttt{GSM8K}), lifting $32.8\text{B}$ zero-knowledge detection from $30.0\%$ to $89.7\%$ at $99.6\%$--$99.9\%$ native serving speed with zero model weights inside the SNARK and full compatibility with watermarked speculative decoding~\cite{he2026speculative,liu2026speculative}.

\subsection[Zero-Knowledge Proof Systems, Lookups, and Verifiable ML (zkML)]{Zero-Knowledge Proof Systems, Lookup Arguments, and Verifiable ML (zkML)}
\label{app:rel-zkp}

Zero-knowledge interactive proofs~\cite{goldwasser1989knowledge}, homomorphic commitments~\cite{pedersen1991non}, and verifiable random functions~\cite{micali1999verifiable} underpin modern non-interactive succinct arguments over prime fields. Pairing-based R1CS SNARKs (\texttt{vnTinyRAM}~\cite{bensasson2014succinct}, \texttt{Groth16}~\cite{groth2016size}) achieve constant $O(1)$ proof sizes ($128$--$192$\,bytes) and millisecond pairing verification under circuit-specific setups. Transparent and universal paradigms eliminate circuit-specific ceremonies via inner-product arguments (\texttt{Bulletproofs}~\cite{bunz2018bulletproofs}), FRI-based scalable transparent IOPs (\texttt{zk-STARKs}~\cite{bensasson2018scalable}), universal KZG polynomial IOPs (\texttt{PLONK}~\cite{gabizon2019plonk}), sumcheck-based R1CS without trusted setup (\texttt{Spartan}~\cite{setty2020spartan}), nested cycle recursion (\texttt{Halo}~\cite{bowe2019halo}), and relaxed-R1CS folding schemes (\texttt{Nova}~\cite{kothapalli2022nova}). To bridge non-linear functions (such as range checks and table evaluations) with prime-field circuits, modular commit-and-prove compilers (\texttt{LegoSNARK}~\cite{campanelli2019legosnark}) and lookup arguments---\texttt{plookup}~\cite{gabizon2020plookup}, logarithmic-derivative \texttt{LogUp}~\cite{habock2022logup}, and sumcheck-based structured table lookups (\texttt{Lasso}~\cite{setty2024lasso})---replace bitwise boolean decompositions with amortized table queries, while arithmetization-oriented symmetric permutations (\texttt{MiMC}~\cite{albrecht2016mimc}, \texttt{Poseidon}~\cite{grassi2021poseidon}, \texttt{Poseidon2}~\cite{grassi2023poseidon2}) minimize low-degree S-box multiplications ($x^5$ over BN254).

Applying these proof systems to machine learning has followed three distinct architectures:
\begin{enumerate}[leftmargin=1.5em, itemsep=2.5pt, topsep=2pt]
  \item \textbf{Full-Inference and Training zkML:} \texttt{zkCNN}~\cite{liu2021zkcnn} and \texttt{Mystique}~\cite{weng2021mystique} prove convolutional and fixed-point neural network execution via sumcheck and subfield conversions; \texttt{ZKML}~\cite{chen2024zkml} compiles TensorFlow graphs into optimized \texttt{Halo2} layouts up to distilled \texttt{GPT-2}; \texttt{zkDL}~\cite{sun2024zkdl} proves deep-learning training updates via \texttt{FAC4DNN}; and \texttt{zkLLM}~\cite{sun2024zkllm} scales forward-inference proofs to $13\text{B}$ LLMs via \texttt{tlookup} and \texttt{zkAttn}. Despite custom lookup kernels, proving $13\text{B}$ inference requires $\sim 14$\,minutes on GPU ($>10^{12}$ gates) and fails completely if a human edits a single post-generation word.
  \item \textbf{Zero-Knowledge Dataset Provenance:} \texttt{ZKPROV}~\cite{namazi2025zkprov} proves in zero knowledge that an LLM's output aligns with committed, authorized training datasets without exposing confidential corpus records or model weights, addressing training-data compliance rather than adversarial post-hoc text attribution or exoneration under edits.
  \item \textbf{Zero-Knowledge Watermark Detectors:} \texttt{PVMark}~\cite{duan2026pvmark} and \texttt{RoSeMary}~\cite{zhang2025rosemary} decouple proving from generation by running a static-key ($\kappa=0$) symmetric watermark online and proving detector evaluation against $\Com(\sk)$. While reducing circuit complexity from $O(N_{\mathrm{param}} T)$ to $O(T)$, static-key commitments fall directly into Theorem~\ref{thm:trilemma}: public traffic leaks static $w$-gram frequencies to API watermark stealing~\cite{jovanovic2024watermark}, while deterministic thresholds remain exposed to 1-bit oracle scrubbing~\cite{pang2024attacking}.
\end{enumerate}
\zkbind{} resolves these limitations simultaneously, supporting both standalone 1-round $128$-byte \texttt{Groth16}~\cite{groth2016size} (via $52$-gate shared-nibble $16\times 16$ pure R1CS MUXes with zero external lookup oracle) and modular commit-and-prove~\cite{campanelli2019legosnark} or universal \texttt{PLONK}/\texttt{LogUp}/\texttt{Lasso}~\cite{gabizon2019plonk,habock2022logup,setty2024lasso} backends ($87{,}182$ Plonkish gates at $\Tuniq=128$).

\subsection[Watermark Stealing, Weight Distillation, and Semantic Defenses]{Watermark Stealing, Weight Distillation, Oracle Scrubbing, and Semantic Defenses}
\label{app:rel-attacks}

\paragraph{Weight-Distilled Watermarks and Multi-Query Key Stealing.}
Gu et al.~\cite{gu2024learnability} distill decoding-time watermarks directly into student weights so standard ancestral sampling emits watermarked prose, while Sander et al.~\cite{sander2024watermarking}, \texttt{TextSeal}~\cite{sander2026textseal}, and \texttt{Watermark Basins}~\cite{chang2026basins} leverage localized watermarks to detect synthetic-data radioactivity and unauthorized model distillation. However, baking a single static key into model weights---like committing a single static $\sk$ in \texttt{PVMark}~\cite{duan2026pvmark}---exposes invariant token-preference shifts across public API traffic: Jovanovi\'c et al.~\cite{jovanovic2024watermark} extract static green-list preferences to forge $100\%$-spoofed prose within a few thousand queries, and Reynolds et al.~\cite{reynolds2025breaking} demonstrate adaptive-prompting key recovery against fixed-key distortion-free samplers. Rotating a weight-distilled key requires re-training and re-deploying multi-gigabyte checkpoints, whereas \zkbind{} separates key-agnostic weight entropy (\emph{Frontier-DPO}~\cite{gao2026entropy}) from $M=64$ antithetic BN254 streams ($\E_\eta[U^{(\eta)}] = 1/2$, Proposition~\ref{prop:kl-attenuation}) and supports instant epoch-based commitment rotation $\csk^{(e)}$ without touching model weights (Algorithm~\ref{alg:dispute-proto}).

\paragraph{Paraphrase Attacks, Semantic-Level Watermarks, and 1-Bit Oracle Cliffs.}
Neural paraphrasers such as \texttt{DIPPER}~\cite{krishna2023paraphrasing} and theoretical impossibility bounds under unconstrained meaning-preserving channels~\cite{zhang2024watermarks} motivated semantic-invariant logit projections (\texttt{SIR}~\cite{liu2024sir}), sentence-level locality-sensitive hashing (\texttt{SemStamp}~\cite{hou2024semstamp}), multi-candidate chunk scoring (\texttt{WaterMax}~\cite{giboulot2024watermax}), and channel-constrained distortion-free semantic median partitioning (\texttt{PMark}~\cite{huo2026pmark}). Yet semantic watermarks face two obstacles in adversarial zero-knowledge settings: first, Gao et al.~\cite{gao2026csi} show that LLM-guided coherence-preserving semantic injection (\texttt{CSI}) shifts global sentence embeddings enough to strip semantic-coupled watermarks while maintaining fluency; second, proving neural sentence-encoder execution inside a SNARK incurs millions of non-algebraic gates per sentence (formalized in Open Problem~\ref{prob:semantic-zk}). Furthermore, even when $\sk$ is hidden, Pang et al.~\cite{pang2024attacking} show that exposing a deterministic boolean verification API creates a 1-bit cliff oracle exploitable via localized token walks; \zkbind{} neutralizes this cliff via $256\times$-exact content-committed $\PosTwo$ VRF threshold dithering paired with bounded Huber leverage $\ccap / \sigtau$ (Theorem~\ref{thm:oracle}).

\subsection[Agentic Trajectory, Code-Rendered Visual, and Cross-Modal Provenance]{Agentic Trajectory, Code-Rendered Visual, Cross-Modal, and Tabular Provenance}
\label{app:rel-multimodal}

As foundation models expand from single-turn text generation to autonomous software agents, code-rendered visual synthesis, multimodal diffusion, and structured tabular synthesis, provenance verification increasingly spans heterogeneous discrete and continuous channels:
\begin{itemize}[leftmargin=1.5em, itemsep=2.5pt, topsep=2pt]
  \item \textbf{Autonomous LLM-Agent and Software-Engineering Trajectories:} In multi-step coding and enterprise workflows, adversaries prune intermediate steps or rewrite logs to obscure model reselling. \texttt{TRACE}~\cite{gao2026trace} couples a local content-keyed action-selection channel with a global skeleton-keyed tally channel for attribution resilience; \texttt{TrajMark}~\cite{zeng2026trajmark} provides ownership attribution alongside segment-level tamper localization across coding-agent file-read and tool-call trajectories; and Xu et al.~\cite{xu2026hse} design dual-channel watermarking for auditable agentic Health, Safety, and Environment (HSE) software-engineering pipelines.
  \item \textbf{LLM-Driven Code Rendering vs.\ Diffusion and Audio-Visual Provenance:} Gao et al.~\cite{gao2026visual} contrast provenance detection and watermarking across direct pixel-space diffusion synthesis versus \emph{LLM-driven code rendering} (where an aligned LLM emits executable \texttt{SVG}, \texttt{TikZ}, \texttt{HTML/CSS}, or \texttt{Manim} code). In continuous diffusion pipelines, stochastic trajectory-deflection attacks (\texttt{SHIFT}~\cite{bao2026shift} and \texttt{DRIFT}~\cite{bao2026drift}) and semantic injection (\texttt{CSI}~\cite{gao2026csi}) strip single-channel latent watermarks by deflecting reverse-ODE/SDE paths, necessitating compartmentalized semantic-latent injection (\texttt{SLICE}~\cite{gao2026slice}) and layered audio-visual anti-tampering localization (\texttt{LAVA}~\cite{zeng2026lava}). In code-rendered visual artifacts~\cite{gao2026visual}, by contrast, provenance resides directly in the host LLM's discrete token stream, where keeping rigid syntax tokens sharp while diversifying equivalent styling and structural tokens (\emph{Frontier-DPO}~\cite{gao2026entropy}) governs embeddable capacity.
  \item \textbf{Structured and Synthetic Tabular Provenance:} Beyond text and media, Zhao et al.~\cite{zhao2025tabular} establish spectral watermarking for synthetic tabular datasets with provable detection guarantees under row/column perturbations.
\end{itemize}
Crucially, because discrete agentic tool-action tuples~\cite{gao2026trace,zeng2026trajmark,xu2026hse}, executable visual-rendering code tokens~\cite{gao2026visual}, and quantized tabular records~\cite{zhao2025tabular} all serialize canonically into finite-alphabet $\Fp$ elements, \zkbind{}'s in-circuit $\PosTwo_{t=3}$ sponge $H_{\mathrm{doc}}$ and $264$-gate bit-sliced antithetic verifier transfer directly to third-party zero-knowledge auditing of autonomous agent logs and code-rendered artifacts without exposing proprietary agent prompts or workflow secrets.

\section{Future Work and Formalized Open Problems}
\label{app:future-work}

Our results open six mathematically well-posed research directions at the boundary of zero-knowledge cryptography, coding theory, and language-model provenance:

\begin{openproblem}[Zero-Knowledge Collusion-Resistant Multi-Tenant Fingerprinting]
\label{prob:tardos-zk}
Extend \zkbind{}'s $2^\kappa$ antithetic subspace from anonymous per-request slots to $N_{\mathrm{usr}}$ API tenant keys via bias-optimal Tardos fingerprinting codes $\mathbf{C} \in (0,1)^{N_{\mathrm{usr}} \times L}$ committed inside a Merkle--$\PosTwo$ root $c_{\mathrm{tree}}$, such that up to $c_0 \ge 2$ colluding API tenants interleaving tokens cannot frame an innocent tenant $(u^\dagger \notin \mathcal{S}_{\mathrm{coll}})$, while the provider proves guilty tenant attribution in $O(\Tuniq + \log N_{\mathrm{usr}})$ BN254 constraints without revealing any innocent tenant's secret fingerprint.
\end{openproblem}

\begin{openproblem}[Sub-Second Prime-Field Arithmetization of Paraphrase-Invariant Semantic Encoders]
\label{prob:semantic-zk}
Lexical $w$-gram detectors degrade when whole-document generative paraphrasing replaces $>75\%$ of local bigrams~\cite{krishna2023paraphrasing}, whereas locality-sensitive semantic watermarks~\cite{hou2024semstamp} require evaluating a neural sentence encoder $f_\psi: \Vocab^* \to \mathbb{S}^{d-1}$. Design a quantized $4$-bit or lookup-native sentence-embedding extractor whose complete forward pass and locality-sensitive hyperplane partition compile into $< 2.5 \times 10^5$ Plonkish + \texttt{LogUp} gates ($< 1$\,s proving time) while surviving $50\%$ paraphrastic sentence rewrites at $\FPR \le 10^{-4}$.
\end{openproblem}

\begin{openproblem}[Constant-Memory Nova Folding for Book-Length Streaming Transcripts]
\label{prob:nova-ivc}
For book-length or repository-scale transcripts ($\Tuniq \ge 10^5$ deduplicated $w$-grams, $\sim 7.7 \times 10^7$ monolithic R1CS constraints), formulate \zkbind{}'s slot accumulator $\mathbf{S}^{(i)} = \mathbf{S}^{(i-1)} + \Delta\mathbf{S}_i \in \Z^{2^\kappa}$ as an Incrementally Verifiable Computation (IVC) step function under \texttt{Nova}~\cite{kothapalli2022nova} over the Grumpkin / BN254 cycle of curves, achieving $O(2^\kappa)$-independent peak prover RAM ($< 512$\,MB regardless of document length) and final compressed Groth16 wrap verification in $< 3$\,ms.
\end{openproblem}

\begin{openproblem}[Post-Quantum Transparent Lattice/STARK Subspace Watermark Proofs]
\label{prob:pq-stark}
Pairing-based BN254 Groth16 and KZG commitments are broken by polynomial-time quantum discrete-logarithm algorithms. Re-arithmetize \zkbind{}'s antithetic limb-packing and Huber lookup circuit over the $64$-bit Goldilocks prime field ($p_{\mathrm{GL}} = 2^{64} - 2^{32} + 1$) using FRI-based STARKs or lattice folding schemes, characterizing whether proof sizes can be kept below $24$\,KB with $< 150$\,ms CPU proving at $128$-bit post-quantum security.
\end{openproblem}

\begin{openproblem}[Adaptive R\'enyi Differential Privacy Accounting for Public Dispute Endpoints]
\label{prob:rdp-oracle}
Theorem~\ref{thm:oracle} bounds single-query 1-bit VRF oracle leakage by $\TV \le \ccap/\sigtau$ across syntactic perturbations that refresh $H_{\mathrm{doc}}(y')$, yet an adversary submitting near-duplicate queries cannot refresh $\Uvrf(y)$ without modifying at least one token. Establish tight adaptive R\'enyi differential privacy $(\alpha_{\mathrm{R}}, \varepsilon_{\mathrm{R}})$-composition bounds for stateful dispute servers that combine content-committed VRF dither with locality-sensitive MinHash query deduplication across $B$ correlated submissions.
\end{openproblem}

\begin{openproblem}[Unified C2PA Metadata and Zero-Knowledge Watermark Fallback Protocol]
\label{prob:c2pa-hybrid}
Cryptographic content credentials (C2PA ECDSA manifests) verify in $< 0.2$\,ms when file headers survive, but are stripped immediately upon plain-text copy-paste, whereas \zkbind{} survives plain-text channels at $0.36$\,s dispute proving cost. Construct a single algebraic key hierarchy where one master key commitment $\csk$ binds both a standard Schnorr/EdDSA C2PA manifest public key $\vk_{\mathrm{c2pa}}$ and \zkbind{}'s $\PosTwo$ subspace seed $\sk$, enabling zero-knowledge proof of key equivalence between fast metadata signatures and fallback plain-text watermark arbitration.
\end{openproblem}

\addtocontents{toc}{\protect\end{appendixtocblock}}

\end{document}